%% file: jhep1227.tex
\RequirePackage[2022/06/01]{latexrelease}
\documentclass[a4paper,11pt]{article}
\usepackage{jheppub}
\usepackage{comment}
\usepackage{physics}
\usepackage{tikz}

\preprint{\small Report number: RIKEN-iTHEMS-Report-26}
\title{\boldmath Multi-joining Quench via Inhomogeneous State Preparation and Time Evolution}

\author{Chen Bai$^{a,\dagger}$, Akihiro Miyata$^{b,\star}$, Weibo Mao$^{c,\clubsuit}$, Masahiro Nozaki$^{a,d,\spadesuit}$}
\affiliation{$^a$ School of Quantum \& Kavli Institute of Theoretical Sciences,\\ University of Chinese Academy of Sciences, Beijing 100190, China}
\affiliation{$^b$ National Institute of Technology, Maizuru College,\\ Kyoto 625-8511, Japan}
\affiliation{$^c$ Institute of Fundamental Physics and Quantum Technology,\\
\& School of Physical Science and Technology, Ningbo University,\\ Ningbo, Zhejiang 315211, China}
\affiliation{$^d$ RIKEN Interdisciplinary Theoretical and Mathematical Sciences (iTHEMS),\\ Wako, Saitama 351-0198, Japan}

\emailAdd{baichen22@mails.ucas.ac.cn$^\dagger$}
\emailAdd{a.miyata@maizuru-ct.ac.jp$^\star$}
\emailAdd{maoweibo21@mails.ucas.ac.cn$^\clubsuit$}
\emailAdd{mnozaki@ucas.ac.cn$^\spadesuit$}

\abstract{We study the time evolution from a spatially inhomogeneous initial system described by a two-dimensional holographic conformal field theory (CFT), which admits a gravitational description. In a specific parameter regime, the initial system approximately consists of mutually unentangled subregions, and the time evolution can introduce interactions between them. We find that, during this time evolution, the entanglement entropy grows logarithmically in time, as in previous joining quench studies. Unlike in previous studies, it also increases or decreases in time by an amount proportional to the characteristic energy scale of the initial system. Furthermore, we apply an effective model, the line tension picture, to describe this entanglement dynamics. We express the entanglement cost in this picture in terms of the chiral and anti-chiral energy densities. On the gravity side, we express the growth of the black hole interior in terms of these energy densities. With these results, we further clarify the relation among two-dimensional holographic CFTs, their gravity duals, and effective models inspired by quantum circuits.}

\begin{document}
\newtheorem{definition}{Definition}[section]
\newcommand{\be}{\begin{equation}}
\newcommand{\ee}{\end{equation}}
\newcommand{\bea}{\begin{eqnarray}}
\newcommand{\eea}{\end{eqnarray}}
\newcommand{\LE}{\left[}
\newcommand{\R}{\right]}
\newcommand{\nn}{ }
\newcommand{\N}{\mathcal{N}}
\newcommand{\G}{\Gamma}
\newcommand{\vf}{\varphi}
\newcommand{\LL}{\mathcal{L}}
\newcommand{\Op}{\mathcal{O}}
\newcommand{\HH}{\mathcal{H}}
\newcommand{\arctanh}{\text{arctanh}}
\newcommand{\up}{\uparrow}
\newcommand{\down}{\downarrow}
\newcommand{\rd}{\partial}
\newcommand{\de}{\partial}
\newcommand{\ba}{\begin{eqnarray}}
\newcommand{\ea}{\end{eqnarray}}
\newcommand{\db}{\bar{\partial}}
\newcommand{\we}{\wedge}
\newcommand{\ca}{\mathcal}
\newcommand{\lr}{\leftrightarrow}
\newcommand{\f}{\frac}
\newcommand{\s}{\sqrt}
\newcommand{\vp}{\varphi}
\newcommand{\hvp}{\hat{\varphi}}
\newcommand{\tvp}{\tilde{\varphi}}
\newcommand{\tp}{\tilde{\phi}}
\newcommand{\ti}{\tilde}
\newcommand{\ap}{\alpha}
\newcommand{\pr}{\propto}
\newcommand{\mb}{\mathbf}
\newcommand{\ddd}{\cdot\cdot\cdot}
\newcommand{\no}{  \\}
\newcommand{\la}{\langle}
\newcommand{\lb}{\rangle}
\newcommand{\ep}{\frac{\beta}{4}}

 \def\we{\wedge}
 \def\lr{\leftrightarrow}
 \def\f {\frac}
 \def\ti{\tilde}
 \def\ap{\alpha}
 \def\pr{\propto}
 \def\mb{\mathbf}
 \def\ddd{\cdot\cdot\cdot}
 \def\no{  \\}
 \def\la{\langle}
 \def\lb{\rangle}
 \def\ep{\frac{\beta}{4}}
\newcommand{\mcl}{\mathcal}
 \def\g{\gamma}
\def\Tr{\text{tr}}

\maketitle
\flushbottom
\setlength{\emergencystretch}{3em}

\section{Introduction}
\label{sec:intro}
Understanding the nonequilibrium dynamics of isolated quantum many-body systems is a central problem connecting condensed matter physics, quantum information, and quantum gravity. Theoretical studies have addressed the following processes in the unitary evolution of an initially simple pure state: the development of extensive entanglement, the spreading of local information across global degrees of freedom, and the relaxation of reduced density matrices of small subsystems toward thermal equilibrium~\cite{PhysRevA.43.2046,PhysRevE.50.888,2008Natur.452..854R,2011RvMP...83..863P,2016AdPhy..65..239D,2016RPPh...79e6001G}. These processes distinguish quantum many-body systems with signatures of chaos, which rapidly scramble quantum information~\cite{2017PhRvX...7c1016N,2018PhRvX...8b1014N,2018PhRvX...8b1013V,2018PhRvX...8c1058R}, from integrable ones whose dynamics is constrained by extensive conservation laws. Parallel progress in ultracold atoms and trapped-ion platforms has made the real-time growth of entanglement and local thermalization directly accessible in experiments~\cite{2013NatPh...9..640L,2014Natur.511..202J,2015ARCMP...6..201L,2015Natur.528...77I}, further motivating analytically tractable models of far-from-equilibrium quantum dynamics.

 Quantum quenches provide a standard setting for these processes, and {$(1+1)$}-dimensional conformal field theories (2d CFTs) allow exact analytic control of such dynamics~\cite{Calabrese:2016xau}. We denote the uniform CFT Hamiltonian by $H_0$. In a \emph{global quench}, we prepare a spatially uniform short-range entangled state from a conformally invariant boundary state $\ket{B}$~\cite{Cardy:1984bb} by Euclidean evolution $e^{-(\beta/4)H_0}$, where $\beta/4$ is the Euclidean time. We then evolve this state in real time with $H_0$~\cite{Calabrese:2005in,Calabrese2006PRL,Calabrese2007quench,2009JPhA...42X4005C,2014PhRvL.112v0401C}. Following a global quench, the entanglement entropy of a single spatial interval grows linearly in time before saturating to a thermal value predicted by a Gibbs state with inverse temperature {$\beta$}. In integrable theories, this behavior together with quantum revivals is captured by the ballistic propagation of entangled quasiparticle pairs~\cite{Calabrese:2005in,2017PNAS..114.7947A,2018ScPP....4...17A}. In 2d holographic CFTs that admit a 3d gravity dual, by contrast, one cannot explain the time evolution of the entanglement entropy of a subsystem that consists of two intervals by the simple free-streaming quasiparticle description~\cite{Asplund_2015,Mandal:2016cdw}. In 2d holographic CFTs, entanglement dynamics is instead described by an effective membrane or line tension picture~\cite{2017PhRvX...7c1016N,2018arXiv180300089J,Mezei:2018jco,Mezei:2019zyt}.

Complementing global quenches, two classes of \emph{local quench} probe how sudden changes in spatial connectivity or localized excitations generate correlations and how these correlations evolve in time. In \emph{joining and splitting local quenches}, two initially independent systems prepared in their ground states are suddenly coupled at a point, or a single system is cut in two~\cite{Calabrese:2007mtj,Shimaji:2018czt,Caputa:2019avh,KudlerFlam2024Bridging}. Joining produces localized energy pulses and logarithmic entanglement growth governed by light-cone fronts emanating from the joining point. In \emph{local operator quenches}, we insert a local primary operator into the system. The operator creates a localized excitation at the point of insertion. This excitation changes the structure of entanglement over time. The late-time behavior of entanglement reflects properties of the dynamics~\cite{Nozaki:2013wia,Nozaki:2014hna,Nozaki:2014uaa,Caputa:2014vaa,He:2014mwa,2015JHEP...02..171A,Caputa:2015qbk,Nozaki:2015mca,Kusuki:2019avm,Mao:2025hkp,Mao:2025cfl,Mao2024LocalOperator,Bai2026ComplexTime,Zhao2026RelativeRenyi}.

Through the AdS/CFT correspondence and holographic entanglement entropy~\cite{2006PhRvL..96r1602R,2006JHEP...08..045R,Hubeny2007}, quench dynamics in holographic CFTs is realized as dynamical spacetimes on the gravity side~\cite{2014arXiv1409.1231H,DeJonckheere2018Quenches}. Within AdS/BCFT~\cite{Takayanagi:2011zk,Fujita:2011fp}, a global quench from a regulated boundary state is dual to a BTZ black hole terminated by an end-of-the-world (EoW) brane~\cite{Hartman:2013qma,Sully:2020BCFT}. The linear growth of entanglement entropy reflects the growth of the black hole interior as the brane falls behind the horizon, connecting subsystem thermalization to holographic entanglement spreading~\cite{2014PhRvL.112a1601L,2014PhRvD..89f6012L,2015PhRvD..92l6004L,2017JHEP...05..064M,2017JHEP...05..065M} and to maximal chaos and fast scrambling in black holes~\cite{2007JHEP...09..120H,2008JHEP...10..065S,2014JHEP...03..067S,2015PhRvL.115m1603R,2016JHEP...08..106M}. Local quenches likewise illuminate holographic gravitational physics. Local operator quenches correspond to infalling massive particles or shock waves~\cite{Nozaki:2013wia,2015JHEP...02..171A,Roberts_2012}, while joining and splitting quenches are described by moving EoW branes, holographic quantum circuits, and gravitational interactions between localized excitations~\cite{Ugajin:2013xxa,Shimaji:2018czt,Caputa:2019avh}.

Most studies of global quenches assume spatial homogeneity. In this case, the energy density is spatially uniform. The entanglement entropy of an interval does not depend on the position of the interval. The horizon of the BTZ black hole dual to the global quench is spatially uniform. Breaking translation invariance, however, is generic in physical systems, and it can reveal dynamical phenomena absent in uniform CFTs~\cite{Sotiriadis2008Inhomogeneous,Wen2016Bridging,Lin2025Impurities}. A particularly tractable class of inhomogeneous 2d CFTs is defined by spatially modulating the Hamiltonian density~\cite{Liu2025Boundaries,Bernamonti2024Mobius,Fang2025Quasiperiodic,Lapierre2025Nonunitary,Lapierre2026Geometry}. Examples of such modulations are sine-square deformations (SSD) and M\"obius or $q$-M\"obius deformations~\cite{2009PThPh.122..953G,PhysRevB.83.060414,2011PhRvA..83e2118G,2011PhRvB..84k5116S,2011JPhA...44y2001K,PhysRevB.84.165132,2012JPhA...45k5003K,Tada:2014kza,2015JPhA...48E5402I,2016IJMPA..3150170I,2016arXiv160309543O,PhysRevB.93.235119,2018PTEP.2018f1B01T}. Inhomogeneous quenches and spatially deformed Floquet CFTs exhibit curved light cones~\cite{Dubail2017LightCones,Rhyno2026Curved}, energy localization, heating and non-heating phases~\cite{Mo2026ConformalFloquet}, conformal cooling, and spatially structured entanglement patterns~\cite{2016arXiv161104591Z,Wen_2018,2018arXiv180500031W,2019PhRvB..99j4308M,2020PhRvX..10c1036F,2020PhRvB.102t5125H,2021PhRvR...3b3044W,Fan2021,2021arXiv210910923W,2022JHEP...08..221D,2022arXiv221100040W,Goto:2023wai,Goto:2023yxb,Nozaki:2023fkx,Moosavi2024,Bai:2024azk,Das:2025wjo,Bai2026,Lapierre2020Emergent,Lapierre2021Geometric,Lapierre2025Chaos}. These setups correspond to CFTs on curved spacetimes~\cite{Dubail2017Fermi,Caputa2021Geometry,Miyata2024Curved}. In holography, they give rise to non-equilibrating black holes, emergent horizons, and modulated or ``flowery'' black hole horizons~\cite{2019JPhA...52X5401M,deBoer:2023lrd,Bai:2024azk,Goto2025,Jiang:2024hgt,Li:2025rzl,Das:2024lra,Erdmenger2026,Porey2026Holographic,Miyata2026Smooth}.

 In this paper, we propose a method to construct joining local quenches. This method differs from the previous construction. In this method, starting from a conformal boundary state on a circle, we prepare the initial state via Euclidean evolution with a {$q$}-M\"obius Hamiltonian {$H_1$} ({$q\geq2$}). In a certain limit, we can regard this initial state as consisting of {$q$} mutually unentangled subsystems. This amounts to cutting the circle into {$q$} intervals. We expect that a region sufficiently far from the two endpoints of the interval to which it belongs can be approximated by the vacuum state. We then evolve this initial state in real time with an independent inhomogeneous or uniform Hamiltonian $H_2$. With this evolution, we couple these {$q$} subsystems simultaneously. We therefore expect that this method realizes a \emph{multi-joining quench}, in which we simultaneously join $q$ subsystems defined on intervals. In an ordinary joining local quench~\cite{Calabrese:2007mtj,Shimaji:2018czt}, separate subsystems with open boundaries are glued together through slits in the Euclidean path integral. Extending this construction to join {$q\geq2$} subsystems simultaneously on a compact space is technically cumbersome, and the post-join dynamics is fixed to uniform propagation. By contrast, in our method, the system starts from an inhomogeneous Euclidean-regulated boundary state on one circle. We can therefore use a direct conformal map to a flat cylinder and, in holography, a BTZ dual with one EoW brane~\cite{Hartman:2013qma,Sully:2020BCFT}. Since we can choose an inhomogeneous {$H_2$}, the post-join dynamics is not fixed to uniform propagation. Our method builds on recent work: inhomogeneous Euclidean evolution serves as a flexible state-preparation tool~\cite{Nozaki:2023fkx}, a M\"obius quench bridges the joining local quench and inhomogeneous dynamics~\cite{KudlerFlam2024Bridging}, and $q$-M\"obius evolution with $q\geq2$—unlike the $q=1$ case related to the uniform system by a global conformal transformation—partitions the circle into $q$ identical cells whose low-temperature entanglement structure already points toward a multi-joining interpretation~\cite{Bai:2024azk}.

 In this paper, we also use the system described above to investigate how we can explain the growth of the black hole interior in the language of the CFT. So far, the growth of the black hole interior has been expected to be related to the growth of entanglement~\cite{Hartman:2013qma} and to the complexity of the system~\cite{LS2,LS1,LS3,LS4}. However, it has not been fully understood how we can explain this growth in the language of the CFT. In three-dimensional Einstein gravity with a negative cosmological constant, the one-point functions of the chiral and anti-chiral components of the stress tensor determine the metric~\cite{1999AIPC..484..147B}. That is, the geometric quantities of the spacetime should be functions of these one-point functions~\cite{Mao:2025hkp}. Based on this expectation, we write the growth of the black hole interior as a function of these one-point functions. We then study the mechanism of this growth in the language of the CFT.

\paragraph{Summary.}
We realize a \emph{multi-joining quench} in a system on a single circle of circumference $L$, described by a 2d holographic CFT, by evolving a conformal boundary state for Euclidean time $\beta/4$ with $H_1$ and then for real time $t$ with $H_2$~\cite{Calabrese2007quench,Bai:2024azk}. Both {$H_1$} and {$H_2$} are {$q$}-M\"obius Hamiltonians, whose Hamiltonian densities are spatially modulated (see \eqref{eq:inhomogeneous-Hamiltonians} and \eqref{eq:qM-H1}). We work in a specific range of the Euclidean time (for details, see \eqref{eq:AMQ-parameter-region}).

We report the following similarities to and differences from previous studies of joining local quenches~\cite{Calabrese:2007mtj,Shimaji:2018czt,Caputa:2019avh,KudlerFlam2024Bridging}.

\textit{Similarities.}
\begin{itemize}
\item[$\bullet$] Before the time evolution: We call each region between two neighboring points at which the Hamiltonian density of {$H_1$} is smallest a cell (for details, see Section~\ref{sec:initial-state-preparation}).
\begin{itemize}
\item[$-$] The cells are approximately unentangled with one another. For an interval with endpoints well inside distinct cells, the entanglement entropy splits into the contributions of the two subintervals between its endpoints and the edges of the cells that contain them (see \eqref{eq:AMQ-initial-Renyi-different-cells}).
\item[$-$] For an interval well inside one cell, the entanglement entropy approximately equals that of the vacuum state on a circle of circumference {$L/q$}, where {$q\geq2$} is an integer (see \eqref{eq:AMQ-initial-Renyi-same-cell}).
\end{itemize}
\item[$\bullet$] During the time evolution: {$H_2$} couples neighboring cells. The entanglement entropy for endpoints in the interiors of distinct cells grows logarithmically in $t$ in a late-time window (Section~\ref{sec:comparison-local-joining}), and this growth comes from the contributions independent of the details of the CFT (Sections~\ref{sec:entanglement-time-evolution} and~\ref{sec:comparison-local-joining}).
\end{itemize}

\textit{Differences.}
\begin{itemize}
\item[$\bullet$] Before the time evolution: For endpoints in distinct cells, each endpoint contributes a logarithmic term with the coefficient {$c/3$}, whereas the coefficient is {$c/6$} in a joining local quench (Section~\ref{sec:initial-state-preparation})~\cite{2009JPhA...42X4005C}.
\item[$\bullet$] During the time evolution: The entanglement entropy also has a part proportional to {$1/\beta$}, which increases or decreases with {$t$} (Section~\ref{sec:line-tension}). This behavior resembles that of the entanglement entropy after a local quench from a thermal state~\cite{Mezei:2019zyt}.
\end{itemize}

\textit{Physical picture.} We show that the line tension picture~\cite{2018arXiv180300089J,Mezei:2018jco,Goto:2021gve,Bai:2024azk}, which assigns an entanglement cost to a cut through spacetime, reproduces the part proportional to {$1/\beta$} of the entanglement entropy in 2d holographic CFTs. The cost function of this picture, the line tension, gives the entanglement cost per unit time along the cut. We obtain this cost function explicitly as a function of the one-point functions of the chiral and anti-chiral stress tensors (Section~\ref{sec:line-tension}).

\textit{Black hole interior.} The prepared state is dual to a one-sided nonrotating BTZ black hole terminated by a tensionless end-of-the-world brane~\cite{Takayanagi:2011zk,Hartman:2013qma} (Section~\ref{sec:gravity-exterior}). We express the growth of the black hole interior as a time integral of the one-point functions of the chiral and anti-chiral stress tensors (Section~\ref{sec:gravity-interior}). Since we express both the growth of the black hole interior and the cost function in terms of these one-point functions, we can relate the two through these one-point functions as \eqref{eq:gravity-fixed-cut}.

\paragraph{Organization of this paper.}
The paper is organized as follows. In Section~2, we introduce the multi-joining quench protocol, analyze the inhomogeneous initial state (Section~\ref{sec:initial-state-preparation}), compute the real-time evolution of the entanglement entropy (Sections~\ref{sec:entanglement-time-evolution} and~\ref{sec:comparison-local-joining}), compare our protocol with the joining local quench (Section~\ref{sec:comparison-local-joining}), analyze the stress tensor (Section~\ref{sec:stress-tensor}), and develop the line tension picture (Section~\ref{sec:line-tension}). In Section~3, we construct the dual one-sided BTZ black hole geometry and relate its interior geodesic growth and Weyl-rescaled flowery horizon to the CFT stress tensor. In Section~4, we discuss our results and outline future directions. Finally, Appendices~\ref{app:doubling-trick}, \ref{app:torus-ope}, and~\ref{app:gravity-interior-length} provide details on the doubling trick, the torus conformal-block and strip-channel analysis, and the interior geodesic length calculation, respectively.

\section{Multi-joining Quench}
\begingroup
\emergencystretch=6em\relax
\tolerance=10000\relax

In this section, we start from an inhomogeneous initial state, evolve it in time with various Hamiltonians, and investigate the resulting dynamics through the stress tensor and entanglement entropy. In a certain regime, we can regard these dynamics as those induced by a multi-joining quench (see Section~\ref{sec:initial-state-preparation}); we therefore refer to this setup as the multi-joining quench.

We consider a spatially compact system, with circumference $L$, described by a two-dimensional holographic conformal field theory. Throughout this paper, we take the UV cutoff {$\delta_{\mathrm{UV}}$} in the spatial coordinate {$x$} as the unit of length and treat all parameters and variables as dimensionless quantities measured in this unit. We prepare the inhomogeneous initial state from the conformally invariant boundary Cardy state $\ket{B}$ \cite{Cardy:1984bb}, which couples the left- and right-moving Virasoro modes such that $(L_n-\bar{L}_{-n})\ket{B}=0$ for each integer $n$. Here $L_n$ and $\bar L_n$ generate the two Virasoro algebras. The mode gluing and the consistency conditions on the physical boundary states are given in (31) and (36)-(38) of \cite{cardy2008boundaryconformalfieldtheory}. We apply an inhomogeneous Euclidean time evolution $U_{\text{E}}^{(1)}(\tau_1)=e^{-\tau_1H_1}$ to this boundary state as
\begin{equation}\label{eq:Initial-State}
    \ket{\Psi_0}=\mathcal{N}_1U_{\text{E}}^{(1)}(\beta/4)\ket{B},\quad \mathcal{N}_1^{-2}=\bra{B}U_{\text{E}}^{(1)}(\beta/2)\ket{B},
\end{equation}
where $\beta>0$ is a regulator that tames the divergences associated with the non-normalizable state $\ket{B}$ \cite{2009JPhA...42X4005C}. We do not assume that {$\beta$} is small compared with {$L$}; we specify the regime of {$\beta$} in Section~\ref{sec:initial-state-preparation}. The Hamiltonian {$H_1$}, along with a second Hamiltonian {$H_2$} used later for the Lorentzian time evolution, is spatially inhomogeneous, and we define them as
\begin{equation}\label{eq:inhomogeneous-Hamiltonians}
    H_i=\int_0^L\frac{\dd x}{2\pi}f_i(x)[T(x)+\bar T(x)]+\mathrm{const}.
\end{equation}
Here, $T(x)$ and $\bar T(x)$ are the holomorphic and anti-holomorphic components of the stress tensor, respectively. The real envelope functions $f_i(x)$ are smooth and $L$-periodic, satisfying $f_1(x)>0$ and $f_2(x)\geq 0$. An additive constant in $H_1$ cancels against $\mathcal N_1$, and an additive constant in $H_2$ contributes only a phase to the Lorentzian state. We omit these constants.
 We then evolve the initial state \eqref{eq:Initial-State} in Lorentzian time with {$U^{(2)}(t)=e^{-itH_2}$} and obtain the state at time {$t$} as
\begin{equation}\label{eq:Evolved-State}
    \ket{\Psi(t)}=e^{-itH_2}\ket{\Psi_0}.
\end{equation}
The corresponding density matrix is given by
\begin{equation}\label{eq:Evolved-Density}
    \rho(t)=\ket{\Psi(t)}\bra{\Psi(t)}.
\end{equation}
We define the uniform CFT Hamiltonian $H_0$ as $H_i$ with $f_i=1$. When $H_1=H_2=H_0$, the density matrix \eqref{eq:Evolved-Density} reduces to that of the standard global quench protocol \cite{2009JPhA...42X4005C}. This protocol has been extensively studied to analytically describe thermalization in closed quantum systems \cite{2009JPhA...42X4005C,2014PhRvL.112v0401C,Calabrese:2016xau} as well as the linear growth of the wormhole \cite{Hartman:2013qma}.

 We now introduce the primary quantities of interest in this work: the expectation values of the stress tensor and the entanglement entropy. We define the former as
\begin{equation}\label{eq:Def-T-Exp}
    \langle T(t,x) \rangle:=\bra{\Psi(t)}T(x)\ket{\Psi(t)},\quad\langle \bar{T}(t,x) \rangle:=\bra{\Psi(t)}\bar{T}(x)\ket{\Psi(t)}.
\end{equation}
To define the latter, we partition the total system into a subsystem $A$ and its complement $\overline{A}$. We trace out the complement and define the reduced density matrix for $A$ as
\begin{equation}\label{eq:Def-RDM}
    \rho_A(t)=\Tr_{\overline{A}}\left[\rho(t)\right].
\end{equation}
We then define the entanglement entropy, namely the von Neumann entropy of $\rho_A(t)$, as
\begin{equation}\label{eq:Def-vNE}
    S_A(t)=-\Tr_{A}\left[\rho_A(t)\ln \rho_A(t)\right].
\end{equation}
It characterizes the bipartite quantum correlations between $A$ and $\overline{A}$. We also define the $n$-th R\'enyi entanglement entropy as
\begin{equation}\label{eq:Def-Renyi}
S_A^{(n)}(t)=\frac{1}{1-n}\ln\Tr_{A}\left[\rho_A(t)^n\right].
\end{equation}
Since we can express $\Tr_{A}\left[\rho_A(t)^n\right]$ in \eqref{eq:Def-Renyi} as a path integral for integer $n\geq2$, we first compute \eqref{eq:Def-Renyi} for integer $n$ and then obtain \eqref{eq:Def-vNE} by analytically continuing the result in $n$ and taking the limit $n\to1$.
In 2d CFTs, we can analytically compute \eqref{eq:Def-Renyi} for integer $n$ using the \textit{twist-operator formalism} \cite{Cardy:2007mb,2004JSMTE..06..002C,2009JPhA...42X4005C}, which expresses the path integral as a correlation function of twist operators in the $n$-copy theory. We apply the Wick rotation $\tau_2=it$ to \eqref{eq:Evolved-State} and define the ket and bra at Euclidean time $\tau_2$ as
\begin{equation}\label{eq:Euclidean-ket-bra}
    \ket{\Psi(\tau_2)}=e^{-\tau_2H_2}\ket{\Psi_0},\quad
    \bra{\Psi(\tau_2)}=\bra{\Psi_0}e^{\tau_2H_2}.
\end{equation}
 We stress that, for real {$\tau_2\neq0$}, {$\langle\Psi(\tau_2)|$} is the continuation of {$\langle\Psi(t)|$} and not the Hermitian conjugate of {$|\Psi(\tau_2)\rangle$}. We then define the Euclidean density matrix as {$\rho(\tau_2)=|\Psi(\tau_2)\rangle\langle\Psi(\tau_2)|$} and the Euclidean version of \eqref{eq:Def-RDM} as {$\rho_{A;\mathrm E}(\tau_2)=\mathrm{tr}_{\overline A}[\rho(\tau_2)]$}. For a subsystem $A=[X_2,X_1]$ with $0<X_2<X_1<L$, the Euclidean $n$-th R\'enyi entanglement entropy is given by
\begin{equation}\label{eq:Def-Renyi-Twi}
    S_{A;\mathrm{E}}^{(n)}(\tau_2)=\frac{1}{1-n}\ln\left[\bra{\Psi(\tau_2)}\sigma_n(X_1)\overline{\sigma}_n(X_2)\ket{\Psi(\tau_2)}\right],
\end{equation}
where $c$ is the central charge of one copy and the twist and anti-twist operators $\sigma_n,\overline{\sigma}_n$ are primaries with conformal dimensions $\left(\frac{c(n^2-1)}{24n},\frac{c(n^2-1)}{24n}\right)$.
In \eqref{eq:Def-Renyi-Twi}, the bra and ket each denote the tensor product of their $n$ replica copies. We normalize the twist operators in UV-cutoff units and suppress the common additive constant in the R\'enyi entanglement entropy.

\subsection{Inhomogeneous Initial State Preparation}
\label{sec:initial-state-preparation}
For the multi-joining quench, we choose the envelope function
$f_1(x)$ to be the $q$-M\"obius deformation
\cite{2016arXiv160309543O,Bai:2024azk}, which we define as
\begin{equation}\label{eq:qM-H1}
 f_1(x)=1-\tanh(2\theta_1)\cos\left(\frac{2q\pi x}{L}\right),\quad \theta_1\in\mathbb{R},\quad q\in\mathbb{Z}_{>0},\quad x\sim x+L.
\end{equation}
With this choice, we recover the uniform Hamiltonian $H_0$ from $H_1$ at $\theta_1=0$, and we obtain the $q$-sine-square-deformed (SSD) and $q$-cosine-square-deformed Hamiltonians in the limits $\theta_1\to\infty$ and $\theta_1\to-\infty$, respectively \cite{2012JPhA...45k5003K,Goto:2023wai}. We can express \eqref{eq:Initial-State} as a Euclidean path integral. As $f_1(x)$ is strictly positive for finite $\theta_1$, we can show that the geometry of this path integral is conformally equivalent to a flat cylinder. At $\tau_1=-\beta/4$, we impose the boundary condition $B$ that corresponds to the boundary state $\ket{B}$. We then evolve $\ket{B}$ in the Euclidean time $\tau_1$ generated by $H_1$ up to $\tau_1=0$ and obtain $\ket{\Psi_0}$ there, up to the normalization $\mathcal{N}_1$.
\begin{figure}
 \centering
 \includegraphics[width=0.85\linewidth]{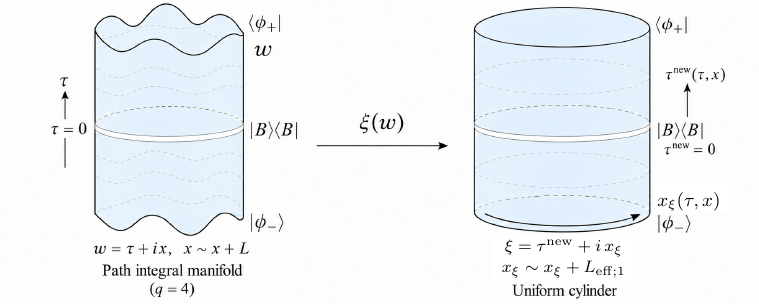}
 \caption[Uniformization of the $q$-M\"obius Euclidean preparation geometry]{Uniformization of the $q$-M\"obius Euclidean preparation geometry. We uniformize the $q$-M\"obius Euclidean preparation geometry for $\rho(0)$ ($q=4$, left) into a cylinder of circumference $L_{\mathrm{eff};1}$ with coordinates $(\tau^{\mathrm{new}},x_\xi)$ (right). We place $\lvert B\rangle\langle B\rvert$ on the spatial circle at $\tau=\tau^{\mathrm{new}}=0$ and evolve $\lvert B\rangle$ and $\langle B\rvert$ in Euclidean time by $\beta/4$ to the upper and lower open boundaries, respectively. Fixing the field configurations $\varphi_\pm$ on these boundaries, we obtain the matrix elements $\langle\varphi_+\rvert\rho(0)\lvert\varphi_-\rangle$ of $\rho(0)=\mathcal{N}_1^2U_{\mathrm{E}}^{(1)}(\beta/4)\lvert B\rangle\langle B\rvert U_{\mathrm{E}}^{(1)}(\beta/4)$ as the product of the two amplitudes. We relate the coordinates in this figure to those in the main text as {$\tau^{\mathrm{new}}=\tau_\xi+\beta/4$} in the upper half ({$-\beta/4\le\tau_\xi\le0$}), and {$\tau^{\mathrm{new}}=\tau_\xi-\beta/4$} in the lower half ({$0\le\tau_\xi\le\beta/4$}).}
 \label{fig:Cylinder_Schematic}
\end{figure}

To demonstrate this equivalence (for a schematic, see Fig.~\ref{fig:Cylinder_Schematic}), we write the non-uniform metric of the geometry of the Euclidean path integral that prepares $\ket{\Psi_0}$ as
\begin{equation}\label{eq:preparation-metric}
 \dd s_{\mathrm E}^{2}
 =f_1(x)^2\dd\tau_1^2+\dd x^2.
\end{equation}
The factor $f_1(x)$ multiplying the energy density in \eqref{eq:inhomogeneous-Hamiltonians} sets the local Euclidean proper-time increment at fixed $x$ to $f_1(x)\dd\tau_1$~\cite{Caputa2021Geometry}.
 Since {$f_1(x)>0$} for finite {$\theta_1$}, we can introduce the conformal coordinates as
\begin{equation}\label{eq:preparation-xi}
\xi=\tau_\xi+i x_\xi(x),\quad
 \bar{\xi}=\tau_\xi-i x_\xi(x).
\end{equation}
  We define the corresponding Euclidean time and spatial coordinate as
\begin{equation}\label{eq:preparation-real-coordinates}
 \tau_\xi=\tau_1,\quad
 x_\xi(x)=\int_0^x\frac{\dd y}{f_1(y)}.
\end{equation}
In these coordinates, we can write the metric as
\begin{equation}\label{eq:preparation-conformal-cylinder}
 \dd s_{\mathrm E}^{2}
 =f_1(x)^2\left(\dd\tau_\xi^2+\dd x_\xi^2\right),
 \quad
 x_\xi(x+L)=x_\xi(x)+L_{\mathrm{eff};1},
\end{equation}
where we define the effective circumference as
\begin{equation}\label{eq:preparation-effective-length}
 L_{\mathrm{eff};1}
 =\int_0^L\frac{\dd x}{f_1(x)}
 =L\cosh(2\theta_1).
\end{equation}
 We therefore find that this geometry is conformally equivalent to a flat cylinder of circumference {$L_{\mathrm{eff};1}$}. We next introduce the reference coordinates {$w=\tau_0+ix$} and {$\bar w=\tau_0-ix$}, where {$\tau_0$} denotes the Euclidean time generated by {$H_0$}. The coordinates {$(\tau_0,x)$} coincide with {$(\tau_1,x)$} in \eqref{eq:preparation-metric} only at {$\tau_0=\tau_1=0$}. In terms of the reference coordinates {$w$} and {$\bar w$}, we write a holomorphic complex map explicitly as
\begin{equation}\label{eq:qM-uniformizing-map}
\begin{aligned}
&\xi(w)=
\frac{L_{\mathrm{eff};1}}{2q\pi}
\ln\left[
\frac{
\cosh\theta_1e^{\frac{2q\pi w}{L}}-\sinh\theta_1
}{
\cosh\theta_1-\sinh\theta_1e^{\frac{2q\pi w}{L}}
}
\right],\\
&\bar{\xi}(\bar w)=
\frac{L_{\mathrm{eff};1}}{2q\pi}
\ln\left[
\frac{
\cosh\theta_1e^{\frac{2q\pi\bar w}{L}}-\sinh\theta_1
}{
\cosh\theta_1-\sinh\theta_1e^{\frac{2q\pi\bar w}{L}}
}
\right].
\end{aligned}
\end{equation}
We define the logarithms continuously along the spatial circle, starting from the condition $\xi(0)=\bar{\xi}(0)=0$. We obtain the corresponding derivatives as
\begin{equation}\label{eq:qM-uniformizing-jacobian}
\frac{\dd\xi}{\dd w}
=
\frac{1}{
1-\tanh(2\theta_1)\cosh(2q\pi w/L)
},
\quad
\frac{\dd\bar{\xi}}{\dd \bar w}
=
\frac{1}{
1-\tanh(2\theta_1)\cosh(2q\pi\bar w/L)
}.
\end{equation}
Setting $w=ix$ and $\bar w=-ix$, we therefore obtain $\xi(ix)=ix_\xi(x)$ and $\bar{\xi}(-ix)=-ix_\xi(x)$, which is consistent with \eqref{eq:preparation-xi} evaluated at $\tau_1=0$ \cite{Bai:2024azk}. Using this equivalence, we reduce the investigation of the inhomogeneous initial state to the study of a uniform Euclidean path integral on a cylinder.

At $\tau_2=0$, we insert the twist and anti-twist operators in \eqref{eq:Def-Renyi-Twi} at $\tau_1=0$. There, we note that the spatial transformation that we obtain from \eqref{eq:preparation-xi} is the restriction of the holomorphic complex map \eqref{eq:qM-uniformizing-map}. Using \eqref{eq:qM-uniformizing-map} and the doubling trick \cite{Polchinski:1998rq}, we can evaluate $K$-point functions of local primary operators in the state $\ket{\Psi_0}$, including the conformal transformation factors, in terms of chiral $2K$-point conformal blocks on a torus with periods $\beta$ and $iL_{\mathrm{eff};1}$.
For a local primary operator $O(\xi,\bar{\xi})$ with conformal dimensions $(h,\bar h)$, we define its mirror position by reflection across $\tau_\xi=\beta/4$ as
\begin{equation}\label{eq:mirror-coordinate}
 \xi_{\mathrm I}
 =\frac{\beta}{2}-\bar{\xi}
 =\frac{\beta}{2}-\tau_\xi+i x_\xi.
\end{equation}
We denote by $O^{\mathrm I}_{\bar h}(\xi_{\mathrm I})$ the
holomorphic image of its anti-holomorphic component, with the
identification prescribed by the boundary condition $B$.
Within the chiral conformal-block representation, we therefore replace each local insertion as
\begin{equation}\label{eq:mirror-operator}
 O(\xi,\bar{\xi})
 \longmapsto
 O_h(\xi)O^{\mathrm I}_{\bar h}(\xi_{\mathrm I}),
\end{equation}
where $O_h$ denotes the holomorphic component of $O$. The required combination of conformal blocks is determined by the CFT data and $\ket{B}$. We provide details of the doubling trick in Appendix~\ref{app:doubling-trick}.
By employing the twist-operator formalism and the doubling trick, we can express the Euclidean $n$-th R\'enyi entanglement entropy \eqref{eq:Def-Renyi-Twi} at $\tau_2=0$ in terms of a chiral four-point function on a torus as
\begin{equation}
\begin{split}
 S_{A;\mathrm{E}}^{(n)}(0)
 &=\frac{1}{1-n}\ln\left[
 \bra{\Psi_0}\sigma_n(X_1)
 \overline{\sigma}_n(X_2)\ket{\Psi_0}
 \right]\\
 &=\frac{1}{1-n}\ln\left[
 \frac{
 \left\langle
 \sigma_n(\xi_1)
 \overline{\sigma}_n(\xi_2)
 \sigma_n^{\mathrm I}(\xi_{\mathrm I,1})
 \overline{\sigma}_n^{\mathrm I}(\xi_{\mathrm I,2})
 \right\rangle^{\mathrm{ch}}_{B^{\otimes n}}
 }{
 [f_1(X_1)f_1(X_2)]^{\frac{c(n^2-1)}{12n}}
 }
 \right],
\end{split}
\end{equation}
where we write the insertion points of the operators at $\tau_1=0$ and their mirror positions as
\begin{equation}
 \xi_j=\xi(iX_j)=ix_\xi(X_j),
 ~\xi_{\mathrm I,j}
 =\frac{\beta}{2}-\bar\xi(-iX_j)
 =\frac{\beta}{2}+ix_\xi(X_j),
 ~j=1,2.
\end{equation}
 In the second line, {$\sigma_n(\xi_1)$} and {$\overline{\sigma}_n(\xi_2)$} denote the holomorphic components of the twist and anti-twist operators, and {$\sigma_n^{\mathrm I}(\xi_{\mathrm I,1})$} and {$\overline{\sigma}_n^{\mathrm I}(\xi_{\mathrm I,2})$} denote the holomorphic images of their anti-holomorphic components, which we define via \eqref{eq:mirror-operator}. Each of these four operators has conformal dimension {$c(n^2-1)/(24n)$}. We denote by the angle brackets the chiral four-point function evaluated with the replicated boundary condition {$B^{\otimes n}$} on the torus with periods {$\beta$} and {$iL_{\mathrm{eff};1}$}. Finally, we evaluate the expectation value in the first line in the {$n$}-copy theory, as in \eqref{eq:Def-Renyi-Twi}.

       We evaluate the entanglement entropy {$S_A(0)$} of the state {$|\Psi_0\rangle$} holographically, using the Ryu–Takayanagi (RT) formula \cite{2006PhRvL..96r1602R}. We assume that Newton's constant {$G_N$} is small compared with the AdS radius, which corresponds to {$c\gg1$}. At fixed AdS radius $R_{\mathrm{AdS}}$, we see from the Brown--Henneaux relation {$c=3R_{\mathrm{AdS}}/(2G_N)$}~\cite{2006PhRvL..96r1602R} that the large-$c$ limit corresponds to taking the three-dimensional Newton constant $G_N$ to zero. In this semiclassical limit of bulk quantum gravity, we retain the $O(c)$ contribution to the entanglement entropy. We choose a conformal boundary condition {$B$} with vanishing boundary entropy, corresponding to a tensionless EoW brane. This calculation applies within the regime {$\beta\ll L_{\mathrm{eff};1}$}. We also assume that, for the Euclidean path integral that prepares {$|\Psi_0\rangle$}, the dominant saddle of the dual gravity theory is a BTZ geometry terminated by an end-of-the-world brane \cite{Hartman:2013qma,Sully:2020BCFT}. Using the Brown--Henneaux relation to write {$c/6=R_{\mathrm{AdS}}/(4G_N)$}, we express the entanglement entropy $S_A(0)$ in Ryu--Takayanagi form as $1/(4G_N)$ times the length of the shortest admissible configuration of spacelike geodesics on the time-symmetric slice ~\cite{2006PhRvL..96r1602R}. Recall that we take the UV cutoff in the original spatial coordinate {$x$} as the unit of length. We obtain the corresponding cutoffs at the two endpoints in the uniformized coordinates {$(\xi,\bar\xi)$} as
\begin{equation}\label{eq:initial-transformed-cutoffs}
\delta_{\xi,j}
=\frac{1}{f_1(X_j)},
~j=1,2.
\end{equation}
  At $t=0$, we define the uniformized endpoint distance $d_\xi$ as the shorter of the two distances between the endpoints measured along the circle in $x_\xi$,
\begin{equation}\label{eq:initial-optical-separation}
d_\xi
=\min\left\{
x_\xi(X_1)-x_\xi(X_2),
~L_{\mathrm{eff};1}-x_\xi(X_1)+x_\xi(X_2)
\right\}.
\end{equation}
By incorporating both spatial intervals, we guarantee that the result respects the symmetry {$S_A(0)=S_{\overline A}(0)$}.

We consider the connected configuration, which consists of a geodesic connecting the two endpoints, and the disconnected configuration, which comprises two geodesics terminating on the end-of-the-world brane. We evaluate their respective contributions as
\begin{equation}\label{eq:initial-holographic-channels}
\begin{aligned}
S_A^{\mathrm{con}}(0)
&=
\frac{c}{3}\ln\left[
\frac{\beta\sqrt{f_1(X_1)f_1(X_2)}}{\pi}
\sinh\left(\frac{\pi d_\xi}{\beta}\right)
\right],\\
S_A^{\mathrm{dis}}(0)
&=
\frac{c}{3}\ln\left[
\frac{\beta\sqrt{f_1(X_1)f_1(X_2)}}{\pi}
\right].
\end{aligned}
\end{equation}
We obtain the disconnected expression by summing the two endpoint contributions {$c\ln[\beta/(\pi\delta_{\xi,j})]/6$}. For a general boundary state, the disconnected expression acquires an additional contribution, which is called the boundary entropy \cite{Sully:2020BCFT}. We ignore an additive constant that depends on the definition of the UV cutoff and is common to the two expressions. Holographically, we obtain {$S_A(0)$} from the configuration with the minimal total length of geodesics as
\begin{equation}\label{eq:initial-holographic-entropy}
S_A(0)\approx
\min\left\{
S_A^{\mathrm{con}}(0),
~S_A^{\mathrm{dis}}(0)
\right\}.
\end{equation}
We find that the transition between the two configurations satisfies
\begin{equation}\label{eq:initial-holographic-transition}
\sinh\left(\frac{\pi d_\xi}{\beta}\right)=1.
\end{equation}

             In this paper, we consider the case {$\theta_1>0$}. For {$q\geq2$}, the envelope {$f_1(x)$} has {$q$} minima on the circle. In the limit {$\theta_1\to\infty$}, {$f_1(x)$} vanishes at these minima, and the preparation geometry with the metric \eqref{eq:preparation-metric} pinches there. At finite {$\theta_1$}, by contrast, {$f_1(x)>0$} at these minima, so that they are regular points of the connected preparation geometry. We write these minima as
\begin{equation}\label{eq:AMQ-joining-points}
x_m=\frac{mL}{q},\quad m\in\mathbb Z.
\end{equation}
       Since {$x\sim x+L$}, {$x_{m+q}$} and {$x_m$} denote the same point. We call the spatial interval {$[x_m,x_{m+1})$} a cell and {$(x_m,x_{m+1})$} its interior. In this way, we divide the complete circle into {$q$} cells of length {$L/q$}. When we take a full cell as the subsystem {$A$}, its two endpoints lie at the boundaries {$x_m$} and {$x_{m+1}$} of the cell. The cell midpoint is {$\frac{x_m+x_{m+1}}{2}$} modulo {$L$}.

We formulate the explicit interval formulas for {$\theta_1>0$}. To study intervals with endpoints inside the cells, we consider the regime
\begin{equation}\label{eq:AMQ-parameter-region}
\cosh(2\theta_1)\gg1,\quad
\frac{L}{q}\ll\beta\ll\frac{L_{\mathrm{eff};1}}{q}.
\end{equation}
The condition {$\cosh(2\theta_1)\gg1$} ensures that the window {$L/q\ll\beta\ll L_{\mathrm{eff};1}/q$} in \eqref{eq:AMQ-parameter-region} exists, since {$L_{\mathrm{eff};1}=L\cosh(2\theta_1)$}; we also use this condition to approximate the envelope away from the points {$x_m$}. Since $f_1(x)$ has period $L/q$, we obtain from \eqref{eq:preparation-real-coordinates} and \eqref{eq:preparation-effective-length} the length in $x_\xi$ of any interval of length $L/q$ as
\begin{equation}\label{eq:AMQ-optical-cell-period}
x_\xi \left(x+\frac{L}{q}\right)-x_\xi(x)
=\frac{L_{\mathrm{eff};1}}{q}.
\end{equation}
 Each cell thus has the length {$L_{\mathrm{eff};1}/q$} in {$x_\xi$}. The upper bound in \eqref{eq:AMQ-parameter-region} makes this length much larger than {$\beta$}, so that neighboring cells are separated by a distance in {$x_\xi$} exceeding {$\beta$}. To evaluate \eqref{eq:initial-holographic-channels} explicitly, we use the approximation {$f_1(X_j)\approx2\sin^2(q\pi X_j/L)$}, which holds for {$\cosh(2\theta_1)\gg1$} when we restrict the endpoints as
\begin{equation}\label{eq:AMQ-endpoint-region}
\left|\sin\left(\frac{q\pi X_j}{L}\right)\right|\gg e^{-2\theta_1},
\quad j=1,2.
\end{equation}
       We choose the interval {$A=[X_2,X_1]$} with {$x_m<X_2<X_1<x_{m+1}$}. The absolute sine on the interval is bounded below by its smaller endpoint value. The approximation for $f_1$ therefore holds throughout the interval. We find from \eqref{eq:AMQ-optical-cell-period} that {$x_\xi(X_1)-x_\xi(X_2)<L_{\mathrm{eff};1}/q\leq L_{\mathrm{eff};1}/2$}. For endpoints residing in the interior of the same cell, we integrate the differential element {$\mathrm{d}x_\xi=\mathrm{d}x/f_1(x)$} and obtain
\begin{equation}\label{eq:AMQ-same-cell-distance}
d_\xi=x_\xi(X_1)-x_\xi(X_2)\approx\frac{L}{2q\pi}
\frac{\sin[q\pi(X_1-X_2)/L]}
{\sin(q\pi X_1/L)\sin(q\pi X_2/L)}.
\end{equation}
We consider {$\pi d_\xi/\beta\ll1$}, which by \eqref{eq:AMQ-same-cell-distance} becomes
\begin{equation}\label{eq:AMQ-same-cell-condition}
\frac{L}{2q\beta}
\left|\frac{\sin[q\pi(X_1-X_2)/L]}
{\sin(q\pi X_1/L)\sin(q\pi X_2/L)}\right|\ll1.
\end{equation}
    We also require $\delta_{\xi,j}\ll d_\xi$ at both endpoints. Expanding $\sinh(\pi d_\xi/\beta)$ to first order in \eqref{eq:initial-holographic-channels} gives $S_A(0)\approx(c/3)\ln[d_\xi\sqrt{f_1(X_1)f_1(X_2)}]$. In this case, {$d_\xi=x_\xi(X_1)-x_\xi(X_2)$} and the connected configuration gives the minimum in \eqref{eq:initial-holographic-entropy}, so that, from \eqref{eq:initial-holographic-channels}, we obtain {$S_A(0)$} as
\begin{equation}\label{eq:AMQ-initial-Renyi-same-cell}
S_A(0)\approx\frac{c}{3}\ln\left[
\frac{L}{q\pi}\sin\left(\frac{q\pi(X_1-X_2)}{L}\right)\right].
\end{equation}
We thus recover the entanglement entropy of a single interval in the vacuum state on a circle of circumference $L/q$. The lower bound in \eqref{eq:AMQ-parameter-region} ensures \eqref{eq:AMQ-same-cell-condition} unless the endpoints are close to the points {$x_m$}, and thus sustains vacuum-like correlations within each cell.

For endpoints residing in distinct cells, the subsystems $A$ and $\overline A$ both enclose some of the points {$x_m$}. To see how much length in $x_\xi$ comes from such a point, integrate \eqref{eq:preparation-real-coordinates} from $x_m$ through a distance $0<s\le L/(2q)$ on either side. The result is
\begin{equation}\label{eq:cell-edge-optical-distance}
\int_{0}^{s}\frac{\dd y}{f_1(x_m+y)}
=\frac{L_{\mathrm{eff};1}}{q\pi}
\arctan \left[e^{2\theta_1}\tan \left(\frac{q\pi s}{L}\right)\right],
\end{equation}
with the value at $s=L/(2q)$ defined by continuity. The interval on each side extends either to the cell midpoint or to an endpoint satisfying \eqref{eq:AMQ-endpoint-region}. In both cases the arctangent approaches $\pi/2$. In each of {$A$} and {$\overline A$}, at least one point {$x_m$} thus contributes a length asymptotic to $L_{\mathrm{eff};1}/q$ in {$x_\xi$}. Under the hierarchies \eqref{eq:AMQ-parameter-region} and \eqref{eq:AMQ-endpoint-region}, the lengths of both intervals in {$x_\xi$} exceed {$\beta$}. The disconnected configuration then gives the minimum in \eqref{eq:initial-holographic-entropy}, and from \eqref{eq:initial-holographic-channels}, we obtain $S_A(0)$ as
\begin{equation}\label{eq:AMQ-initial-Renyi-different-cells}
S_A(0)\approx\frac{c}{3}\ln\left[
\frac{2\beta}{\pi}\left|\sin\left(\frac{q\pi X_1}{L}\right)
\sin\left(\frac{q\pi X_2}{L}\right)\right|\right].
\end{equation}
 The two logarithmic terms {$\ln|\sin(q\pi X_1/L)|$} and {$\ln|\sin(q\pi X_2/L)|$} in \eqref{eq:AMQ-initial-Renyi-different-cells} exhibit decoupled dependence on the endpoints, and \eqref{eq:AMQ-initial-Renyi-different-cells} does not contain any term proportional to {$x_\xi(X_1)-x_\xi(X_2)$}.

      For each endpoint {$X_j$}, let {$s_j$} be the distance along {$A$} from {$X_j$} to the first cell boundary encountered. We see from \eqref{eq:AMQ-joining-points} that $|\sin(q\pi X_j/L)|=\sin(q\pi s_j/L)$ for $0<s_j<L/q$. In the disconnected configuration in \eqref{eq:initial-holographic-channels}, each endpoint contributes $(c/6)\ln[\beta f_1(X_j)/\pi]$. Using $1-\tanh(2\theta_1)=2/(e^{4\theta_1}+1)$, we obtain
\begin{equation}
\begin{aligned}
f_1(X_j)&=2\sin^2(q\pi s_j/L)+\frac{2\cos(2q\pi s_j/L)}{e^{4\theta_1}+1}\\
&=2\sin^2(q\pi s_j/L)\left[1+O \left(\frac{e^{-4\theta_1}}{\sin^2(q\pi s_j/L)}\right)\right].
\end{aligned}
\end{equation}
The relative correction is small by \eqref{eq:AMQ-endpoint-region}. Taking the logarithm adds a correction of the same order to $\ln f_1(X_j)$. Thus the coefficient of $\ln\sin(q\pi s_j/L)$ in each endpoint contribution is $c/3$.

For comparison, before an ordinary join, consider the ground state on an interval of length $L/q$ with identical conformal boundary conditions at its ends. For an interval of length $s_j$ adjacent to one end, with both $s_j$ and $L/q-s_j$ much larger than the UV cutoff, the coefficient of the same logarithm is $c/6$ by (39) of \cite{2009JPhA...42X4005C}. In that case the sine enters to the first power through the distance to the boundary in the conformal map. Here it enters squared through the local cutoff in the uniformized spatial coordinate. We take the cutoff to be small compared with the length scales of the problem; otherwise, the results strongly depend on the details of the UV regularization. We therefore require the transformed cutoff {$\delta_{\xi,j}$} in \eqref{eq:initial-transformed-cutoffs} to remain parametrically smaller than {$\beta$} at each endpoint, which reads
\begin{equation}\label{eq:AMQ-local-UV-condition}
1\ll\beta f_1(X_j),\quad j=1,2.
\end{equation}
By requiring \eqref{eq:AMQ-local-UV-condition} for endpoints at any position on the circle, we obtain the strictest condition at the minima {$x_m$} of {$f_1$}, where {$f_1(x_m)=1-\tanh(2\theta_1)$}, as
\begin{equation}\label{eq:AMQ-uniform-UV-condition}
1\ll\beta[1-\tanh(2\theta_1)]\approx2\beta e^{-4\theta_1},
\end{equation}
where we have used $\cosh(2\theta_1)\gg1$ in \eqref{eq:AMQ-parameter-region} for the last approximation. Combining \eqref{eq:AMQ-uniform-UV-condition} with the bounds on {$\beta$} in \eqref{eq:AMQ-parameter-region}, we obtain the parameter window as the hierarchy
\begin{equation}\label{eq:AMQ-controlled-window}
\max\left\{\frac{L}{q},\frac{1}{1-\tanh(2\theta_1)}\right\}
\ll\beta\ll\frac{L_{\mathrm{eff};1}}{q}.
\end{equation}
 For the UV bound {$1/[1-\tanh(2\theta_1)]\ll\beta$} to be compatible with the upper bound, that is, for the window \eqref{eq:AMQ-controlled-window} to exist, we need the scaling constraint {$e^{2\theta_1}\ll L/q$}. For endpoints satisfying \eqref{eq:AMQ-endpoint-region}, the local condition \eqref{eq:AMQ-local-UV-condition} reduces to $1\ll2\beta\sin^2(q\pi X_j/L)$. We summarize the results that we have obtained so far. Within the established endpoint regimes, an interval with endpoints confined to the interior of a single cell reproduces the entanglement entropy of a single interval in the vacuum state on a circle of circumference {$L/q$}, governed by \eqref{eq:AMQ-initial-Renyi-same-cell}. For endpoints occupying distinct cell interiors, \eqref{eq:AMQ-initial-Renyi-different-cells} yields a sum of decoupled contributions localized to the two endpoints. These behaviors of the entanglement entropy show that the cells are approximately unentangled with one another. This entanglement structure is similar to that of the initial states of joining local quenches \cite{Calabrese:2007mtj,Shimaji:2018czt,Caputa:2019avh,KudlerFlam2024Bridging}, in which systems that are not entangled with one another are joined. Note that we obtain the coefficient $c/3$ for the logarithm in each endpoint contribution in \eqref{eq:AMQ-initial-Renyi-different-cells}, whereas the corresponding coefficient before an ordinary join is $c/6$, which is half of ours. Starting from this initial state, we can regard a time evolution in which the cells are coupled with one another as a multi-joining quench.

  We next take a full cell as the subsystem {$A$}, which the results summarized above do not cover, since its endpoints lie at the points {$x_m$}. For the interval {$A=[x_m,x_{m+1})$}, the endpoints lie at {$X_2=x_m$} and {$X_1=x_{m+1}$}. These endpoints do not satisfy \eqref{eq:AMQ-endpoint-region}, so that we cannot use the approximation {$f_1(X_j)\approx2\sin^2(q\pi X_j/L)$}. Evaluating the exact envelope at these positions, we obtain {$f_1(X_1)=f_1(X_2)=1-\tanh(2\theta_1)$}, and we obtain from \eqref{eq:AMQ-optical-cell-period} {$d_\xi=L_{\mathrm{eff};1}/q$}. We find from \eqref{eq:AMQ-optical-cell-period} that the lengths of {$A$} and {$\overline A$} in {$x_\xi$} are $L_{\mathrm{eff};1}/q$ and $(q-1)L_{\mathrm{eff};1}/q$, respectively. When the disconnected configuration gives the minimum in \eqref{eq:initial-holographic-entropy}, which is the case under the upper bound in \eqref{eq:AMQ-parameter-region}, we obtain {$S_A(0)$} from \eqref{eq:initial-holographic-channels} as
\begin{equation}
 S_A(0)\approx\frac{c}{3}\ln \left[\frac{\beta[1-\tanh(2\theta_1)]}{\pi}\right].
\end{equation}
For $e^{-4\theta_1}\ll1$, the identity $1-\tanh(2\theta_1)=2e^{-4\theta_1}/(1+e^{-4\theta_1})$ gives
\begin{equation}\label{eq:full-cell-initial-large-deformation}
S_A(0)\approx\frac{c}{3}\ln\frac{2\beta}{\pi}-\frac{4c}{3}\theta_1,
\end{equation}
 where we have used {$\cosh(2\theta_1)\gg1$} in \eqref{eq:AMQ-parameter-region} for the last approximation, as in \eqref{eq:AMQ-uniform-UV-condition}, and we find from the last expression that {$S_A(0)$} decreases linearly in {$\theta_1$} at fixed {$\beta$}. The term omitted in this expansion is $-(c/3)\ln(1+e^{-4\theta_1})=O(ce^{-4\theta_1})$. This linear dependence holds within the window \eqref{eq:AMQ-controlled-window}. At these endpoints, the local condition \eqref{eq:AMQ-local-UV-condition} reads {$1\ll\beta[1-\tanh(2\theta_1)]$}, which is the condition \eqref{eq:AMQ-uniform-UV-condition}.

\begingroup

\subsection[Entanglement Entropy and Time Evolution]{Entanglement Entropy and Time Evolution}
\label{sec:entanglement-time-evolution}

 We study the evolution of the entanglement structure established above, keeping {$q\geq2$} and {$\theta_1>0$} finite. The cells are bounded by {$x_m=mL/q$}. We first allow a general smooth, {$L$}-periodic evolution envelope {$f_2(x)\geq0$}. For {$A=[X_2,X_1]$}, with {$0<X_1-X_2<L$}, where we let the coordinate {$x$} run over the real line and {$x$} and {$x+L$} denote the same point of the circle, the expectation value in \eqref{eq:Def-Renyi-Twi} is that of {$e^{\tau_2H_2}\sigma_n(X_1)\overline{\sigma}_n(X_2)e^{-\tau_2H_2}$} in the state {$|\Psi_0\rangle$}, and we set {$\tau_2=it$}. Here, the state is understood as {$\ket{\Psi_0}^{\otimes n}$} in the replica expression, and {$H_2$} denotes the sum of the generators on the replicas. Under this evolution, we denote by {$\xi_j(t)$} and {$\bar\xi_j(t)$} the positions of the holomorphic and anti-holomorphic components of the operator inserted at {$X_j$}, in the coordinates {$\xi$} and {$\bar\xi$} in \eqref{eq:preparation-xi}, respectively. From the Ward identity \cite{Polchinski:1998rq} and the uniformized spatial coordinate {$x_\xi(x)$} in \eqref{eq:preparation-real-coordinates}, we obtain the equations for these positions as
\begin{equation}\label{eq:ee-general-flow}
\begin{aligned}
\partial_t\xi_j(t)
&=i\frac{f_2 \left(x_\xi^{-1}[-i\xi_j(t)]\right)}
{f_1 \left(x_\xi^{-1}[-i\xi_j(t)]\right)},
&\xi_j(0)&=ix_\xi(X_j),\\
\partial_t\bar\xi_j(t)
&=i\frac{f_2 \left(x_\xi^{-1}[i\bar\xi_j(t)]\right)}
{f_1 \left(x_\xi^{-1}[i\bar\xi_j(t)]\right)},
&\bar\xi_j(0)&=-ix_\xi(X_j).
\end{aligned}
\end{equation}
 Here {$x_\xi^{-1}$} is the inverse of {$x_\xi(x)$} in \eqref{eq:preparation-real-coordinates}, which is strictly increasing on the real line. Let {$\Phi_t(x)$} solve {$\partial_t\Phi_t(x)=f_2(\Phi_t(x))$} with {$\Phi_0(x)=x$}. Under evolution with $H_2$, the holomorphic and anti-holomorphic components of the operator initially inserted at $X_j$ move to $\Phi_t(X_j)$ and $\Phi_{-t}(X_j)$ in the spatial coordinate $x$, with velocities $+f_2(\Phi_t(X_j))$ and $-f_2(\Phi_{-t}(X_j))$, respectively. Applying the uniformized spatial coordinate $x_\xi(x)$ gives $\xi_j(t)=i x_\xi(\Phi_t(X_j))$ and $\bar\xi_j(t)=-i x_\xi(\Phi_{-t}(X_j))$, which solve \eqref{eq:ee-general-flow}. Uniqueness of this smooth evolution preserves the order of the operator positions, so the positivity and spacelike-separation conditions \eqref{eq:torus-time-jacobians} and \eqref{eq:torus-time-spacelike} hold for general $f_2$ at every finite time. The latter states that the differences $-i[\xi_1(t)-\xi_2(t)]$ and $i[\bar\xi_1(t)-\bar\xi_2(t)]$ between the endpoints in the chiral coordinates lie in $(0,L_{\mathrm{eff};1})$.

 We evaluate the entanglement entropy {{$S_A(t)$}} holographically: as in Section~\ref{sec:initial-state-preparation}, we use the RT formula at Euclidean time {{$\tau_2$}}, that is, for the {{$n\to1$}} limit of \eqref{eq:Def-Renyi-Twi}, and then analytically continue the result to real time by {{$\tau_2=it$}}. For this purpose, we assume that the dominant preparation saddle of three-dimensional Einstein gravity is nonrotating BTZ terminated by a single tensionless end-of-the-world brane \cite{Hartman:2013qma,Sully:2020BCFT}. Since the spatial direction is compact, {$x_\xi\sim x_\xi+L_{\mathrm{eff};1}$} in \eqref{eq:preparation-conformal-cylinder}, a geodesic that connects the two endpoints can wind around it. We label such geodesics by the winding number $k\in\mathbb Z$. From the regulated BTZ geodesic lengths, we obtain
\begin{equation}\label{eq:ee-holographic-candidates}
\begin{aligned}
S_A^{\mathrm{con},(k)}(t)
={}&\frac c6\ln\Bigg[
\frac{\beta^2}
{\pi^2
\sqrt{\prod_{j=1}^{2}\partial_{X_j}\xi_j\partial_{X_j}\bar\xi_j}}
\\[-1mm]
&\hspace{12mm}\times
\sinh \left(
\frac{\pi[-i(\xi_1-\xi_2)+kL_{\mathrm{eff};1}]}{\beta}
\right)
\sinh \left(
\frac{\pi[i(\bar\xi_1-\bar\xi_2)+kL_{\mathrm{eff};1}]}{\beta}
\right)
\Bigg],\\
S_A^{\mathrm{dis}}(t)
={}&\frac c6\ln\left[
\frac{\beta^2\prod_{j=1}^{2}
\cosh \left(\frac{-i\pi(\xi_j+\bar\xi_j)}{\beta}\right)}
{\pi^2
\sqrt{\prod_{j=1}^{2}\partial_{X_j}\xi_j\partial_{X_j}\bar\xi_j}}
\right].
\end{aligned}
\end{equation}
In $S_A^{\mathrm{con},(k)}(t)$, for a given $k$, the two hyperbolic-sine factors contain $-i(\xi_1-\xi_2)+kL_{\mathrm{eff};1}$ and $i(\bar\xi_1-\bar\xi_2)+kL_{\mathrm{eff};1}$, respectively. All coordinates in this expression are evaluated at $t$. Since the uniformized spatial coordinate $x_\xi(x)$ and the operator position $\Phi_{\pm t}(x)$ in \eqref{eq:ee-general-flow} are strictly increasing in $x$, the derivatives $-i \partial_{X_j}\xi_j(t)$ and $i \partial_{X_j}\bar\xi_j(t)$ are positive, so the square roots in \eqref{eq:ee-holographic-candidates} are real and positive (see \eqref{eq:torus-time-jacobians}). Here, $\sqrt{\partial_{X_j}\xi_j \partial_{X_j}\bar\xi_j}$ is the UV cutoff at the endpoint $X_j$ in the uniformized coordinates, which reduces to $\delta_{\xi,j}$ in \eqref{eq:initial-transformed-cutoffs} at $t=0$. The disconnected surface consists of two normal geodesics ending on the brane. In this geometry, the bulk region between a geodesic and the boundary interval can also include a portion of the brane in its boundary \cite{Takayanagi:2011zk,Sully:2020BCFT}. Since the state is pure on the CFT side, both the geodesic that connects the two endpoints on the side of {$A$} ({$k=0$}) and that on the side of {$\overline A$} ({$k=-1$}) are allowed on the gravity side, without an additional horizon term. Since $-i(\xi_1-\xi_2)$ and $i(\bar\xi_1-\bar\xi_2)$ lie in $(0,L_{\mathrm{eff};1})$, monotonicity of $|\sinh|$ makes every geodesic with $k\geq1$ longer than that with $k=0$ and every geodesic with $k\leq-2$ longer than that with $k=-1$. By using the RT formula we thus obtain
\begin{equation}\label{eq:ee-holographic-entropy}
S_A(t)\approx\min\left\{
S_A^{\mathrm{con},(0)}(t),
S_A^{\mathrm{con},(-1)}(t),
S_A^{\mathrm{dis}}(t)
\right\}.
\end{equation}
Replacing $-i(\xi_1-\xi_2)$ and $i(\bar\xi_1-\bar\xi_2)$ by $L_{\mathrm{eff};1}+i(\xi_1-\xi_2)$ and $L_{\mathrm{eff};1}-i(\bar\xi_1-\bar\xi_2)$, respectively, exchanges $A$ with $\overline A$ and leaves the minimum in \eqref{eq:ee-holographic-entropy} unchanged. Thus $S_A(t)=S_{\overline A}(t)$.
 At {$t=0$}, the result reproduces \eqref{eq:initial-holographic-entropy}. We can apply \eqref{eq:ee-general-flow}–\eqref{eq:ee-holographic-entropy} to the three interval choices in Fig.~\ref{fig:ee-interval-geometries}: (i) a full cell {$X_2=x_m$}, {$X_1=x_{m+1}$}, (ii) an interior interval {$x_m<X_2<X_1<x_{m+1}$}, and (iii) an interval whose endpoints lie in different cell interiors. We classify the intervals by the cells in which the endpoints lie at {$t=0$}, whereas we evaluate the entropy candidates in \eqref{eq:ee-holographic-candidates} at the positions {$\xi_j(t)$} and {$\bar\xi_j(t)$} at time {$t$}. For a full cell, the initial separation in {$x_\xi$} is {$L_{\mathrm{eff};1}/q$}, and the initial cutoff condition is \eqref{eq:AMQ-uniform-UV-condition}.

\begin{figure}[tb]
\centering
\includegraphics[width=.86\linewidth]{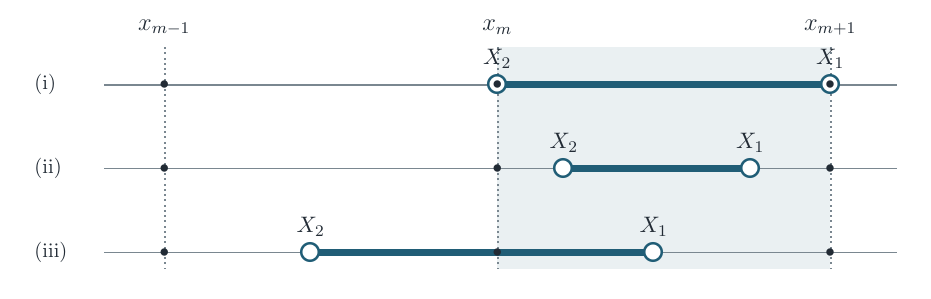}

\caption{Positions of the subsystem $A=[X_2,X_1]$ at $t=0$. Each row shows the same portion of the spatial circle unwrapped along increasing $x$. Filled dots mark the joining points $x_m$. Consecutive joining points bound a cell of length $L/q$, and shading marks the cell between $x_m$ and $x_{m+1}$. The thick segment represents $A$, with open circles at its endpoints. In (i) the endpoints coincide with consecutive joining points, so $A$ is a full cell. In (ii) both endpoints lie inside one cell. In (iii) the endpoints lie inside distinct cells. The example shows adjacent cells. An interval spanning more distant cells contains additional joining points.}
\label{fig:ee-interval-geometries}
\end{figure}

We take the finite $q$-M\"obius evolution envelope with the same $q$ and cosine factor $\cos(2q\pi x/L)$ as $f_1$,
\begin{equation}\label{eq:torus-time-envelope}
f_2(x)=1-\tanh(2\theta_2)\cos\left(\frac{2q\pi x}{L}\right),\quad
 L_{\mathrm{eff};2}=L\cosh(2\theta_2),\quad
 P=\frac{L_{\mathrm{eff};2}}{q}.
\end{equation}
Here $P$ is the time for $\Phi_{\pm t}(X_j)$ to cross a full cell. As stated below \eqref{eq:ee-general-flow}, the positions of the holomorphic and anti-holomorphic components of the operators inserted at $X_1$ and $X_2$ move in the coordinate $x$ with the velocities $+f_2$ and $-f_2$, respectively. The time that they take to travel between two points therefore follows directly from $f_2$. For finite $\theta_2$, $f_2(x_m)>0$, so that the time evolution with $H_2$ couples the neighboring cells at the points $x_m$ and can generate entanglement between them. We therefore call $x_m$ the joining points. We consider the strictly decoupled $q$-SSD evolution in Section~\ref{sec:strict-qssd-control} to support our setup as a multi-joining quench protocol.
For later use, we express $F_\pm(x)$ and their derivatives $F_\pm'(x)$ as
\begin{equation}\label{eq:crossing-chiral-map}
F_\pm(x)=x_\xi(\Phi_{\pm t}(x)),\quad
 F_\pm'(x)=\frac{f_2(\Phi_{\pm t}(x))}{f_2(x)f_1(\Phi_{\pm t}(x))}>0,
\end{equation}
where $\Phi_{\pm t}(x)=u^{-1}[u(x)\pm t]$, $u(x)=\int_0^x\mathrm{d}y/f_2(y)$, and the inverse is taken continuously on the real line. Thus $\xi_j=iF_+(X_j)$ and $\bar\xi_j=-iF_-(X_j)$. We call the derivatives $F_\pm'(x)$ the Jacobians of the maps $F_\pm$. Each $F_\pm$ maps a translation by $L/q$ to one by $L_{\mathrm{eff};1}/q$.
When $\theta_2=\theta_1$, the inhomogeneous evolution becomes uniform in the $x_\xi$ coordinate, so the chiral maps \eqref{eq:crossing-chiral-map} reduce to $F_\pm(X_j)=x_\xi(X_j)\pm t$ with $F_\pm'(X_j)=1/f_1(X_j)$ (see \eqref{eq:torus-time-matched}). Substituting this into \eqref{eq:ee-holographic-entropy}, we obtain
\begin{equation}\label{eq:ee-matched-entropy}
\begin{aligned}
S_A(t)\approx{}&\frac c3\ln\left[
\frac{\beta\sqrt{f_1(X_1)f_1(X_2)}}{\pi}
\right]+\min\left\{
\frac c3\ln\sinh\left(\frac{\pi d_\xi}{\beta}\right),
\frac c3\ln\cosh\left(\frac{2\pi t}{\beta}\right)
\right\},
\end{aligned}
\end{equation}
where $d_\xi$ is the shorter separation in $x_\xi$ defined in \eqref{eq:initial-optical-separation}. If $\sinh(\pi d_\xi/\beta)\leq1$, this entanglement entropy is constant. Otherwise, it increases while the disconnected candidate gives the minimum,
\begin{equation}\label{eq:ee-matched-growth-window}
0<t<\frac{\beta}{2\pi}\operatorname{arccosh}\left[
\sinh\left(\frac{\pi d_\xi}{\beta}\right)
\right],
\quad
\frac{\dd S_A^{\mathrm{dis}}}{\dd t}
=\frac{2\pi c}{3\beta}\tanh\left(\frac{2\pi t}{\beta}\right)>0,
\end{equation}
and becomes constant when $t$ reaches the upper bound in \eqref{eq:ee-matched-growth-window}. In particular, for $d_\xi\gg\beta$ and $\beta\ll t\ll d_\xi/2$, the time-dependent part is $2\pi ct/(3\beta)$ up to a constant and exponentially small corrections. This is one example of the $1/\beta$ contribution discussed below.

\subsection{Comparison with Joining Local Quench}
\label{sec:comparison-local-joining}
We now compare our multi-joining quench with the joining local quench at $t=0$ and during the subsequent evolution, using the three subsystem choices in Fig.~\ref{fig:ee-interval-geometries}. In the joining local quench, two independent half-line vacuum states are joined at $x=0$ and evolve under the uniform Hamiltonian at unit velocity~\cite{Calabrese:2007mtj,Shimaji:2018czt}. Specifically, we examine the initial entanglement features and dynamics for three comparisons between subsystems in holographic CFTs: (i) a full cell and a full half-line, (ii) an interval within a cell and an interval of the same size far from $x=0$, and (iii) intervals each containing a joining point. In addition, since the joining local quench exhibits logarithmic growth in time, we investigate whether the multi-joining quench exhibits similar logarithmic growth and, if so, whether the underlying mechanisms differ.

\subsubsection{Joining Local Quench}
We first review the joining local quench setup and the holographic entanglement entropy for its three subsystems introduced above: (i) the right half-line $[0,\infty)$, (ii) a finite interval $[a,b]$ ($0<a<b$) on the right half-line, and (iii) a finite interval $[-a,b]$ ($0<a\le b$) containing the joining point $x=0$. In this protocol, two independent half-lines ($x<0$ and $x>0$) are prepared in their ground states, joined at $x=0$ with a Euclidean time regulator $\alpha>0$, and subsequently evolved in real time under the uniform Hamiltonian $H_0$ on the infinite line~\cite{Calabrese:2007mtj,Shimaji:2018czt}. Here $\alpha$ denotes the Euclidean regulator $\epsilon$ of~\cite{Calabrese:2007mtj} and, like $\beta$, sets a Euclidean state-preparation scale. In a holographic CFT, this quench is dual to a portion of $\mathrm{AdS}_3$ terminated by a moving tensionless EoW brane~\cite{Shimaji:2018czt}. As in our multi-joining quench, we set the boundary entropy to zero (by zero tension) and retain the UV-cutoff convention of Section~\ref{sec:initial-state-preparation}. Similarly, using the RT formula, we evaluate the entanglement entropy of a finite interval $A$ by comparing two geodesic configurations: a connected geodesic joining the two endpoints of $A$, and a disconnected configuration of two geodesics extending from the endpoints to the EoW brane orthogonally. Minimizing over these two candidates gives
\begin{equation}\label{eq:local-join-rt}
S_A^{\mathrm{join}}(t)\approx\min\left\{S_A^{\mathrm{join,con}}(t), S_A^{\mathrm{join,dis}}(t)\right\},
\end{equation}
where $S_A^{\mathrm{join,con}}(t)$ and $S_A^{\mathrm{join,dis}}(t)$ denote the connected and disconnected contributions, respectively. Unlike \eqref{eq:ee-holographic-entropy} on the finite circle, no complementary winding geodesic enters on the infinite line. For the semi-infinite half-line $[0,\infty)$, which has only one finite endpoint at $x=0$, only a single geodesic terminating orthogonally on the EoW brane contributes.

For case~(i), we consider the right half-line $A=[0,\infty)$. Before we join the two half-lines, they are in a product state, so the entanglement between them vanishes in the ideal limit, $\alpha\to 0$. At finite $\alpha$, the regularized initial state acquires a contribution localized near $x=0$. It is therefore convenient to examine the entropy change from $t=0$, which is given by~\cite{Calabrese:2007mtj,Shimaji:2018czt}
\begin{equation}\label{eq:local-halfline-growth}
S^{\mathrm{join}}_{[0,\infty)}(t)-S^{\mathrm{join}}_{[0,\infty)}(0)
=\frac{c}{6}\ln\left(1+\frac{t^2}{\alpha^2}\right)
\approx\frac{c}{3}\ln\frac{t}{\alpha},\quad t\gg\alpha.
\end{equation}
Here we use the same UV cutoff and normalization at $t=0$ and at time $t$. Physically, joining the two half-lines at $x=0$ creates excitations that propagate outward at unit velocity along $x=-t$ and $x=t$. Because the right-moving excitation remains inside $[0,\infty)$ while its left-moving partner remains in $(-\infty,0)$ for all $t>0$ and the subsystem is infinitely large, the entanglement between the two half-lines grows logarithmically as $(c/3)\ln(t/\alpha)$ without saturation.

For case~(ii), we consider a finite interval $A=[a,b]$ on the right half-line with $\max\{1,\alpha\}\ll a<b$ and $b-a\gg1$. In the sharp-joining limit $|t-a|,|t-b|\gg\max\{1,\alpha\}$, minimizing the connected and disconnected candidates in \eqref{eq:local-join-rt} using (5.7)--(5.9) of~\cite{Shimaji:2018czt} gives
\begin{equation}\label{eq:local-inside-evolution}
S^{\mathrm{join}}_{[a,b]}(t)\approx\frac{c}{6}
\begin{cases}
\min\{2\ln(b-a), \ln(4ab)\}, & 0\le t<a,\\[2pt]
\displaystyle\ln\left[
\frac{2(t-a)}{\alpha}\min\{(b-a)(b-t), 2b(t+a)\}\right],
& a<t<b,\\[2pt]
2\ln(b-a), & t>b.
\end{cases}
\end{equation}
At $t=0$, the connected contribution is $(c/3)\ln(b-a)$, whereas the disconnected contribution $(c/6)\ln(4ab)$ reflects the physical boundary at $x=0$. During the subsequent uniform evolution, the dynamics is governed by the right-moving excitation propagating from $x=0$ along $x=t$. For $0\le t<a$, this excitation has not yet reached the nearer endpoint $a$, so the reduced density matrix of $[a,b]$ and its entanglement entropy remain unchanged. For $a<t<b$, the right-moving excitation passes through $[a,b]$ and alters $S^{\mathrm{join}}_{[a,b]}(t)$. In particular, when the interval is far from the joining point ($b-a\ll a$), the connected candidate gives the minimum at all times, reducing to $(c/3)\ln(b-a)$ for $0\le t<a$ and yielding $(c/6)\ln[2(b-a)(t-a)(b-t)/\alpha]$ for $a<t<b$. For $t>b$, the excitation has passed the farther endpoint $b$ and left the interval, and $S^{\mathrm{join}}_{[a,b]}(t)$ returns to the full-line vacuum value $(c/3)\ln(b-a)$.

For case~(iii), we consider a finite interval $A=[-a,b]$ containing the joining point $x=0$, taking $a\le b$ by reflection symmetry if necessary. In the sharp-joining limit $\max\{1,\alpha\}\ll a\le b$ and $|t-a|,|t-b|\gg\max\{1,\alpha\}$, minimizing the connected and disconnected candidates in \eqref{eq:local-join-rt} using (5.7)--(5.9) of~\cite{Shimaji:2018czt} yields
\begin{equation}\label{eq:crossing-usual-local-entropy}
S^{\mathrm{join}}_{[-a,b]}(t)\approx\frac{c}{6}
\begin{cases}
\ln(4ab), & 0\le t<a,\\[2pt]
\displaystyle\ln\left[
\frac{2(t+a)}{\alpha}\min\{(a+b)(b-t), 2b(t-a)\}\right],
& a<t<b,\\[2pt]
2\ln(a+b), & t>b.
\end{cases}
\end{equation}
At $t=0$, the disconnected candidate gives the minimum, yielding $(c/6)\ln(4ab)$, which is the sum of the two half-line vacuum contributions on $[-a,0]$ and $[0,b]$ reflecting the initial product state nature. During time evolution, the left- and right-moving excitations emitted from $x=0$ reach $-a$ and $b$ at $t=a$ and $t=b$, respectively. For $0\le t<a$, both excitations remain inside $[-a,b]$, so $S^{\mathrm{join}}_{[-a,b]}(t)$ stays constant at $(c/6)\ln(4ab)$. For $a<t<b$, the left-moving excitation has crossed $-a$ into the complement while the right-moving excitation is still inside $[-a,b]$. Equating the two arguments in the minimum of \eqref{eq:crossing-usual-local-entropy} shows that the disconnected candidate gives the minimum up to $t=\frac{b(b+3a)}{a+3b}$, after which the connected candidate takes over. In particular, for an asymmetric interval with $a\ll b$, the window $a\ll t\ll b$ lies before this transition, and the disconnected candidate yields $(c/3)\ln t$ up to a time-independent constant. For $t>b$, the right-moving excitation has also crossed $b$ into the complement, and $S^{\mathrm{join}}_{[-a,b]}(t)$ relaxes to the full-line vacuum value $(c/3)\ln(a+b)$. When $a=b$, the two excitations reach the endpoints simultaneously at $t=a$, so the intermediate regime $a<t<b$ in \eqref{eq:crossing-usual-local-entropy} vanishes and no logarithmic growth occurs. For $|t-a|\gg\alpha$, both the early-time ($t<a$) and late-time ($t>a$) values equal $(c/3)\ln(2a)$.

\subsubsection{Multi-joining Quench: Case (i)}
We now turn to our multi-joining quench, starting with a finite full cell $[x_m,x_{m+1})$ and comparing it with the infinite half-line $[0,\infty)$ to study the entanglement of one initially approximately independent region with the rest of the system. For case~(i), we take a full cell $A=[x_m,x_{m+1})$ to measure $S_A(t)$. This compares a full cell $[x_m,x_{m+1})$ with a full half-line $[0,\infty)$ in the joining local quench, rather than intervals of equal spatial length: a cell is finite with two neighboring joining points, whereas a half-line is infinite with one, and a finite interval $[0,L/q]$ in the local quench would have an ordinary endpoint at $L/q$. Under \eqref{eq:AMQ-controlled-window}, the initial full-cell entanglement entropy in our multi-joining quench is
\begin{equation}\label{eq:comparison-full-cell-initial}
S_{[x_m,x_{m+1})}(0)\approx
\frac{c}{3}\ln\left[\frac{\beta[1-\tanh(2\theta_1)]}{\pi}\right].
\end{equation}
Here we use the exact endpoint value $f_1(x_m)=1-\tanh(2\theta_1)$ and require $1\ll\beta f_1(x_m)$, because \eqref{eq:AMQ-endpoint-region} does not apply at $x_m$. During time evolution at finite $\theta_2$, $H_2$ couples the cell to its complement through both endpoints, making the full-cell entanglement entropy time dependent. Solving \eqref{eq:ee-general-flow} for its endpoints gives, for $0\le t<P/2$,
\begin{equation}\label{eq:full-cell-finite-evolution}
\begin{aligned}
S_{[x_m,x_{m+1})}(t)\approx{}&\frac{c}{3}\ln\Bigg[
\frac{\beta[1-\tanh(2\theta_1)]}{\pi}
\left\{\cos^2\frac{\pi t}{P}
+e^{4(\theta_1-\theta_2)}\sin^2\frac{\pi t}{P}\right\}\Bigg]
\\
&+\min\Bigg\{\frac{c}{3}\ln\sinh\frac{\pi L_{\mathrm{eff};1}}{q\beta}, 
\frac{c}{3}\ln\cosh\left[\frac{2L_{\mathrm{eff};1}}{q\beta}
\arctan\left(e^{2(\theta_1-\theta_2)}\tan\frac{\pi t}{P}\right)\right]\Bigg\}.
\end{aligned}
\end{equation}
In this time interval, the arctangent lies in $[0,\pi/2)$, and we require $\sqrt{F_+'(X_j)F_-'(X_j)}\ll\beta$ for $j=1,2$, where the square root is the transformed UV cutoff in \eqref{eq:ee-holographic-candidates}. At $\theta_2=\theta_1$, \eqref{eq:full-cell-finite-evolution} reduces to \eqref{eq:ee-matched-entropy} with $d_\xi=L_{\mathrm{eff};1}/q$ and exhibits linear growth proportional to $1/\beta$ for $\beta\ll t\ll L_{\mathrm{eff};1}/(2q)$, followed by saturation. For $\theta_2>\theta_1$ and $t\ll P$, the factor in braces is $1+O((t/P)^2)$, which does not produce the positive $\ln t$ contribution obtained below for endpoints in cell interiors. Thus, unlike the logarithmic growth \eqref{eq:local-halfline-growth} for a full half-line in the joining local quench, a full cell in our multi-joining quench does not display the same $\ln t$ scaling.

\subsubsection{Multi-joining Quench: Case (ii)}
For case~(ii), we consider an interval $A=[x_m+a,x_m+b]$ inside one cell, with $0<a<b<L/q$, which contains no joining point and corresponds to $[a,b]$ in the joining local quench. At $t=0$, the endpoint conditions \eqref{eq:AMQ-endpoint-region} and \eqref{eq:AMQ-same-cell-condition} give
\begin{equation}\label{eq:comparison-inside-initial}
S_A(0)\approx\frac{c}{3}\ln\left[\frac{L}{q\pi}\sin\frac{q\pi(b-a)}{L}\right].
\end{equation}
This is the vacuum entanglement entropy on a circle of circumference $L/q$. In contrast, $S^{\mathrm{join}}_{[a,b]}(0)$ in \eqref{eq:local-inside-evolution} is the minimum of the full-line vacuum term $(c/3)\ln(b-a)$ and the boundary-dependent term $(c/6)\ln(4ab)$. When $b-a\ll\min\{a,L/q\}$, both \eqref{eq:comparison-inside-initial} and the initial value of \eqref{eq:local-inside-evolution} reduce to the full-line vacuum value $(c/3)\ln(b-a)$. To describe the real-time evolution, we follow the four chiral positions $\Phi_{\pm t}(x_m+a)$ and $\Phi_{\pm t}(x_m+b)$ of the holomorphic ($+t$) and anti-holomorphic ($-t$) components of the two endpoint operators. Because $\Phi_{-t}(x_m+a)$ and $\Phi_t(x_m+b)$ move outward toward the joining points $x_m$ and $x_{m+1}$, we define $t_{\min}$ as the first time at which either of these two positions reaches a joining point,
\begin{equation}\label{eq:ee-characteristic-arrival}
t_{\min}=\min\left\{
\int_{x_m}^{x_m+a}\frac{\dd x}{f_2(x)}, 
\int_{x_m+b}^{x_{m+1}}\frac{\dd x}{f_2(x)}
\right\}.
\end{equation}
For $0<t<t_{\min}$, all four positions $\Phi_{\pm t}(x_m+a)$ and $\Phi_{\pm t}(x_m+b)$ remain inside $(x_m,x_{m+1})$. Unlike the joining local quench, where $S^{\mathrm{join}}_{[a,b]}(t)$ remains constant for $0\le t<a$ before the right-moving excitation arrives, this condition alone does not keep $S_A(t)$ constant in our protocol. As $H_2$ acts throughout the nonuniform initial state, both $F_\pm(X_j)$ and $F_\pm'(X_j)$ in \eqref{eq:ee-holographic-candidates} can vary with $t$. For $\theta_2=\theta_1$, the connected candidate selected at $t=0$ remains minimal and \eqref{eq:ee-matched-entropy} stays constant. For $\theta_2\neq\theta_1$, however, $S_A(t)$ can increase or decrease during the evolution. Furthermore, $t_{\min}$ only marks the first arrival at a joining point and does not by itself determine the subsequent behavior of $S_A(t)$: according to \eqref{eq:ee-holographic-candidates} and \eqref{eq:ee-holographic-entropy}, whenever the evolved coordinate differences $\Delta F_\pm(t)=F_\pm(X_1)-F_\pm(X_2)$ satisfy $\pi\Delta F_\pm(t)/\beta\ll 1$ and $\Delta F_\pm(t)\ll L_{\mathrm{eff};1}/q$, the connected candidate $S_A^{\mathrm{con},(0)}(t)$ remains minimal and reduces to the vacuum value \eqref{eq:comparison-inside-initial} upon expanding the hyperbolic sines. By contrast, whenever $\pi\Delta F_\pm(t)/\beta\gtrsim 1$ or other candidates compete in \eqref{eq:ee-holographic-entropy}, the candidates retain nontrivial dependence on $\beta$. In the stronger regime $\pi\Delta F_\pm(t)/\beta\gg 1$, $S_A^{\mathrm{con},(0)}(t)$ in \eqref{eq:ee-holographic-candidates} contains the contribution $\frac{\pi c}{6\beta}\sum_{\sigma=\pm}\Delta F_\sigma(t)$, which contributes to $S_A(t)$ when this candidate gives the minimum in \eqref{eq:ee-holographic-entropy}. Moreover, shifting $t$ by one period $P$ shifts $F_\pm(X_j)$ by $\pm L_{\mathrm{eff};1}/q$ while leaving the differences $F_\pm(X_1)-F_\pm(X_2)$ and the Jacobians $F_\pm'(X_j)$ unchanged by \eqref{eq:torus-time-envelope} and \eqref{eq:crossing-chiral-map}. Consequently, $S_A(t)$ exhibits periodic recurrences with period $P$ whenever the connected candidate $S_A^{\mathrm{con},(0)}(t)$ in \eqref{eq:ee-holographic-candidates} remains minimal. These features differ from the joining local quench in \eqref{eq:local-inside-evolution}, where the entanglement entropy changes only while the right-moving excitation from $x=0$ passes through $[a,b]$ ($a<t<b$) and then relaxes permanently to the vacuum value for $t>b$ without recurring.

\subsubsection{Multi-joining Quench: Case (iii)}
For case~(iii), we consider an interval $A=[x_m-a,x_m+b]$ containing the joining point $x_m$, with $0<a\le b<L/(2q)$, $\ell=a+b$, and $1\ll\ell\ll L/q$. At $t=0$, the separation $d_\xi=x_\xi(x_m+b)-x_\xi(x_m-a)$ in the uniformized coordinate $x_\xi$ across $x_m$ is
\begin{equation}\label{eq:crossing-optical-distance}
d_\xi
= \frac{L_{\mathrm{eff};1}}{q\pi}\left[
  \arctan \left(e^{2\theta_1}\tan\frac{q\pi a}{L}\right)
  + \arctan \left(e^{2\theta_1}\tan\frac{q\pi b}{L}\right)
\right].
\end{equation}
Evaluating \eqref{eq:ee-holographic-candidates} and \eqref{eq:ee-holographic-entropy} at $t=0$ yields
\begin{equation}\label{eq:crossing-initial-entropy}
S_A(0)
\approx \frac{c}{3}\ln \left[
  \frac{\beta\sqrt{f_1(x_m+b) f_1(x_m-a)}}{\pi}
  \min\left\{\sinh\frac{\pi d_\xi}{\beta}, 1\right\}
\right].
\end{equation}
Unlike the joining local quench, where the two half-lines are disentangled at $t=0$ and $S^{\mathrm{join}}_{[-a,b]}(0)\approx (c/6)\ln(2a)+(c/6)\ln(2b)$ in \eqref{eq:crossing-usual-local-entropy} is always given by the disconnected geodesic, the initial entanglement structure across $x_m$ in our multi-joining quench depends on how close the endpoints lie to $x_m$. When both $x_m-a$ and $x_m+b$ lie in the endpoint region \eqref{eq:AMQ-endpoint-region}, we have $d_\xi\gg\beta$, so the disconnected candidate gives the minimum in \eqref{eq:crossing-initial-entropy}, yielding
\begin{equation}
S_A(0) \approx \frac{c}{6}\ln\frac{\beta f_1(x_m-a)}{\pi} + \frac{c}{6}\ln\frac{\beta f_1(x_m+b)}{\pi}.
\end{equation}
This sum reproduces the factorized form in \eqref{eq:AMQ-initial-Renyi-different-cells}, showing that adjacent cells are almost disentangled on this scale, analogous to the two half-lines in the joining local quench. As discussed in Section~\ref{sec:initial-state-preparation}, in this regime each endpoint at distance $s=a$ or $b$ from $x_m$ contributes $(c/3)\ln\sin(q\pi s/L)$ up to a term independent of $s$, whereas the joining local quench contributes $(c/6)\ln(2s)$ in \eqref{eq:crossing-usual-local-entropy}. For $s\ll L/q$, the coefficients of $\ln s$ are therefore $c/3$ and $c/6$, respectively. By contrast, when both endpoints lie very close to $x_m$ such that $e^{2\theta_1}q\pi\ell/L\ll 1$, \eqref{eq:crossing-optical-distance} expands as
\begin{equation}\label{eq:crossing-inner-core-distance}
d_\xi = \frac{\ell}{f_1(x_m)}\left[1+O \left(\left(e^{2\theta_1}\frac{q\pi\ell}{L}\right)^2\right)\right].
\end{equation}
If we further require $\pi d_\xi/\beta\ll 1$ and $\ell\gg 1$, so that $1\ll\ell\ll\beta f_1(x_m)/\pi$, then the connected candidate gives the minimum in \eqref{eq:crossing-initial-entropy} and $S_A(0)$ reduces to the vacuum value $(c/3)\ln(a+b)$. This result shows that our initial state still retains short-range vacuum entanglement across $x_m$ on scales $\ell\ll\beta f_1(x_m)/\pi$, unlike the joining local quench. Comparing this value with $S^{\mathrm{join}}_{[-a,b]}(0)\approx (c/6)\ln(4ab)$ yields $S_A(0)-S^{\mathrm{join}}_{[-a,b]}(0)\approx (c/6)\ln[(a+b)^2/(4ab)]$. Since $(a+b)^2-4ab=(a-b)^2>0$, the initial entanglement entropy of the multi-joining quench is strictly larger than the joining local quench value whenever the interval is asymmetric ($a\neq b$). When $a=b$, both quenches give the same value $(c/3)\ln(2a)$, but they do so through different underlying entanglement structures, namely the connected geodesic in the multi-joining quench versus the disconnected geodesic in the joining local quench.

We now examine the real-time evolution of $A=[x_m-a,x_m+b]$ in the short-interval regime where the chiral maps $F_\pm$ from \eqref{eq:crossing-chiral-map} satisfy
\begin{equation}\label{eq:crossing-short-validity}
F_\pm'(X_j) \ll F_\pm(X_1)-F_\pm(X_2) \ll \frac{\beta}{\pi}, \quad j=1,2,
\end{equation}
with $X_1=x_m+b$ and $X_2=x_m-a$. Under \eqref{eq:crossing-short-validity}, the connected candidate in \eqref{eq:ee-holographic-candidates} and \eqref{eq:ee-holographic-entropy} gives the minimum. When evaluating $S_A(t)-S_A(0)$, we assume that \eqref{eq:crossing-short-validity} and the derivative bounds on $F_\pm$ given in Appendix~\ref{app:torus-ope-time-limits} hold at both $0$ and $t$, so that the higher-order terms in the short-interval expansion \eqref{eq:crossing-short-chiral-expansion} remain negligible. For a short interval of length $\ell$ centered at $x=(X_1+X_2)/2$, each chiral map $F=F_\pm$ obeys the Taylor expansions
\begin{equation}\label{eq:crossing-short-chiral-expansion}
\begin{aligned}
    &\ln\frac{F(X_1)-F(X_2)}{\ell\sqrt{F'(X_1)F'(X_2)}} = -\frac{\ell^2}{12}\{F,x\} + O(\ell^4), \\
    &\ln\frac{\sinh[\pi(F(X_1)-F(X_2))/\beta]}{\pi(F(X_1)-F(X_2))/\beta} = \frac{\pi^2\ell^2}{6\beta^2}F'(x)^2 + O(\ell^4),
\end{aligned}
\end{equation}
where $\{F,x\}=F'''/F'-(3/2)(F''/F')^2$ is the Schwarzian derivative (see \eqref{eq:app-stress-transformation}). In the nonrotating BTZ preparation saddle, the stress-tensor one-point functions in the uniformized coordinates take the constant value $\langle T(\xi)\rangle_{BB}=\langle\bar T(\bar\xi)\rangle_{BB}\approx c\pi^2/(6\beta^2)$ (see \eqref{eq:app-stress-onepoint}, \eqref{eq:app-open-limit}, and Section~\ref{sec:stress-tensor}). Transforming them to the coordinate $x$ via \eqref{eq:app-stress-transformation} with $-i\xi=F_+$ and $i\bar\xi=F_-$ gives the holographic energy density
\begin{equation}\label{eq:stress-energy-density}
\varepsilon(t,x)
= \frac{\langle T(t,x)\rangle + \langle \bar{T}(t,x)\rangle}{2\pi}
\approx \frac{c\pi}{12\beta^2}\sum_{\sigma=\pm}F_\sigma'(x)^2 - \frac{c}{24\pi}\sum_{\sigma=\pm}\{F_\sigma,x\}.
\end{equation}
Combining the two chiral contributions in \eqref{eq:crossing-short-chiral-expansion} identifies the quadratic term as $(\pi\ell^2/3)\varepsilon(t,x)$. Moreover, because both $f_1$ and $f_2$ are symmetric under reflection about $x_m$, reflection interchanges the two chiralities and yields $F_+(2x_m-x)=2x_\xi(x_m)-F_-(x)$; hence $\varepsilon(t,2x_m-x)=\varepsilon(t,x)$ and $\partial_x\varepsilon(t,x_m)=0$. Evaluating $\varepsilon(t,x)$ at the interval midpoint $x=x_m+(b-a)/2$ therefore differs from $\varepsilon(t,x_m)$ only at $O(\ell^2)$. After multiplying by $\ell^2$, this difference enters only at $O(c\ell^4)$ even when $a\neq b$. We thus obtain
\begin{equation}\label{eq:crossing-short-interval-entropy}
S_A(t) \approx \frac{c}{3}\ln\ell + \frac{\pi\ell^2}{3}\varepsilon(t,x_m) + O(c\ell^4).
\end{equation} As $F_\pm$ are compositions of $q$-M\"obius maps, their Schwarzian derivatives satisfy
\begin{equation}\label{eq:crossing-schwarzian-identity}
\{F_\pm,x\} = 2\pi^2 q^2\left[\frac{1}{L^2} - \frac{F_\pm'(x)^2}{L_{\mathrm{eff};1}^2}\right].
\end{equation}
Substituting \eqref{eq:crossing-schwarzian-identity} into \eqref{eq:stress-energy-density} at $t=0$ and $x=x_m$, where $F_\pm'(x_m)=1/f_1(x_m)$, yields the strictly positive prefactor
\begin{equation}\label{eq:crossing-positive-prefactor}
\varepsilon(0,x_m) + \frac{c\pi q^2}{6L^2}
\approx \frac{c\pi}{6f_1(x_m)^2}\left(\frac{1}{\beta^2} + \frac{q^2}{L_{\mathrm{eff};1}^2}\right) > 0.
\end{equation}
Using the uniformized evolution coordinate $u(x)$ defined by
\begin{equation}\label{eq:crossing-optical-tangent}
\tan\frac{\pi u(x)}{P} = e^{2\theta_2}\tan\frac{q\pi x}{L},
\end{equation}
we find that the chiral Jacobians at $x=x_m$ evolve as
\begin{equation}\label{eq:crossing-joining-jacobian}
f_1(x_m)F_\pm'(x_m) = \left[\cos^2\frac{\pi t}{P} + e^{4(\theta_1-\theta_2)}\sin^2\frac{\pi t}{P}\right]^{-1}.
\end{equation}
Combining \eqref{eq:crossing-short-interval-entropy}--\eqref{eq:crossing-joining-jacobian} gives the short-interval entropy change
\begin{equation}\label{eq:crossing-short-entropy-change}
\begin{aligned}
    S_A(t)-S_A(0)
\approx& \frac{\pi\ell^2}{3}\left[\varepsilon(0,x_m)+\frac{c\pi q^2}{6L^2}\right]
\left\{\frac{1}{\left[\cos^2(\pi t/P)+e^{4(\theta_1-\theta_2)}\sin^2(\pi t/P)\right]^2}-1\right\} \\
&+ O(c\ell^4).
\end{aligned}
\end{equation}
With $\Delta E_A(t)=\int_A \dd x\,[\varepsilon(t,x)-\varepsilon(0,x)]$ denoting the change of the $H_0$ energy in $A$, we identify the first-law-like relation $S_A(t)-S_A(0)\approx(\pi\ell/3)\Delta E_A(t)$ in \eqref{eq:crossing-short-entropy-change}~\cite{Bhattacharya2013EntanglementThermodynamics}. This follows by subtracting \eqref{eq:crossing-short-interval-entropy} at $0$ and $t$ under the short-interval conditions \eqref{eq:crossing-short-validity} imposed above. 

For $0<t<P/2$, the factor in braces is negative when $\theta_2<\theta_1$ and positive when $\theta_2>\theta_1$, so $S_A(t)$ decreases for $\theta_2<\theta_1$ and increases for $\theta_2>\theta_1$. The magnitude $|S_A(t)-S_A(0)|$ in \eqref{eq:crossing-short-entropy-change} is proportional to the $\beta$-dependent prefactor $\varepsilon(0,x_m)+c\pi q^2/(6L^2)$ in \eqref{eq:crossing-positive-prefactor}. When $\beta\ll L_{\mathrm{eff};1}/q$, the $1/\beta^2$ term dominates over the finite-size term $q^2/L_{\mathrm{eff};1}^2$, so $\varepsilon(0,x_m)+c\pi q^2/(6L^2)\approx c\pi/[6\beta^2 f_1(x_m)^2]$. A smaller $\beta$ therefore yields a larger initial energy density $\varepsilon(0,x_m)$ and a larger $|S_A(t)-S_A(0)|$ at fixed $t$ and $\ell$. This behavior contrasts with the joining local quench \eqref{eq:crossing-usual-local-entropy}, which starts from two half-line vacuum states whose initial energy density vanishes away from $x=0$ in the sharp-joining limit. For uniform evolution ($\theta_2=0<\theta_1$) and a symmetric interval $a=b$, the rescaling of this nonzero $\beta$-dependent energy density causes $S_A(t)$ to decrease immediately for small $t>0$, while $S^{\mathrm{join}}_{[-a,a]}(t)$ remains constant at $(c/3)\ln(2a)$ throughout $0\le t<a$ until the excitations emitted from $x=0$ reach the endpoints. Note that $\ell\ll L/q$ alone does not ensure that the short-interval condition \eqref{eq:crossing-short-validity} continues to hold at all later times. When the evolution leaves this regime, any logarithmic growth for case~(iii) is governed separately by the time windows \eqref{eq:ee-finite-log-dominance-window}--\eqref{eq:ee-short-crossing-log-window} derived next.

\subsubsection{Logarithmic Growth in Multi-joining Quench}
We now examine whether logarithmic growth in time appears in our multi-joining quench and whether its mechanism differs from that of the joining local quench. As we show below, this logarithmic-growth regime arises when the interval endpoints lie in the interiors of distinct cells, such as case~(iii), while cases~(i) and~(ii) do not exhibit it. Under the inhomogeneous evolution \eqref{eq:torus-time-envelope}, the evolved holomorphic and anti-holomorphic operator positions $\Phi_t(x)$ and $\Phi_{-t}(x)$ from \eqref{eq:ee-general-flow} satisfy
\begin{equation}\label{eq:ee-finite-cot-flow}
\cot\frac{q\pi\Phi_{\pm t}(x)}{L}
= \frac{\cot(q\pi x/L)\cos(\pi t/P) \mp e^{2\theta_2}\sin(\pi t/P)}{\cos(\pi t/P) \pm e^{-2\theta_2}\cot(q\pi x/L)\sin(\pi t/P)}.
\end{equation}
Consider an interval $A=[X_2,X_1]$ with endpoints in the interiors of distinct cells, $X_j\in(x_{m_j},x_{m_j+1})$ with $j=1,2$ and $m_1\not\equiv m_2\pmod{q}$. Since the chiral Jacobians $F_\pm'(X_j)$ enter $S_A(t)$ in \eqref{eq:ee-holographic-candidates} logarithmically, a power-law decay of $F_\pm'(X_j)$ in time produces a term proportional to $\ln t$ in the Jacobian contribution. To isolate this regime, we focus on times well before the revival scale $t\ll P/\pi$, where $\cos(\pi t/P)\approx 1$ and $\sin(\pi t/P)\approx \pi t/P$ in \eqref{eq:ee-finite-cot-flow}. At the same time, we take $t$ large enough that the $t$-dependent term $e^{2\theta_2}\pi t/P=q\pi[1+\tanh(2\theta_2)]t/L$ in the numerator of \eqref{eq:ee-finite-cot-flow} dominates over both the initial positions $|\cot(q\pi X_j/L)|$ and the state-preparation scale $e^{2\theta_1}$ in $x_\xi'$, driving $\Phi_{\pm t}(X_j)$ close to the joining points. This defines the intermediate time window
\begin{equation}\label{eq:ee-finite-log-window}
\frac{L}{q\pi[1+\tanh(2\theta_2)]}
\max\left\{e^{2\theta_1}, \left|\cot\frac{q\pi X_1}{L}\right|, \left|\cot\frac{q\pi X_2}{L}\right|\right\}
\ll t \ll \frac{P}{\pi}.
\end{equation}
This window is nonempty provided its lower bound is much smaller than $P/\pi$. Equivalently, using $\cosh(2\theta_2)[1+\tanh(2\theta_2)]=e^{2\theta_2}$, the parameters must satisfy
\begin{equation}
e^{2\theta_2}
\gg \max\left\{e^{2\theta_1}, \left|\cot\frac{q\pi X_1}{L}\right|, \left|\cot\frac{q\pi X_2}{L}\right|\right\}.
\end{equation}
Within \eqref{eq:ee-finite-log-window}, expanding \eqref{eq:ee-finite-cot-flow} shows that all four chiral Jacobians decay as $t^{-2}$,
\begin{equation}\label{eq:ee-finite-log-jacobians}
F_\pm'(X_j)
\approx \frac{L^2\csc^2(q\pi X_j/L)}{q^2\pi^2[1+\tanh(2\theta_2)]^2[1-\tanh(2\theta_1)]t^2},
\quad j=1,2.
\end{equation}
As a result, the Jacobian contribution to $S_A(t)$ in \eqref{eq:ee-holographic-candidates} grows logarithmically with coefficient $2c/3$,
\begin{equation}\label{eq:ee-finite-log-jacobian-contribution}
-\frac{c}{12}\ln\prod_{j=1}^2\left[F_+'(X_j)F_-'(X_j)\right]
\approx \frac{2c}{3}\ln\frac{qt}{L} + \text{const.}
\end{equation}

In addition to this Jacobian term, \eqref{eq:ee-holographic-candidates} and \eqref{eq:ee-holographic-entropy} contain a $\beta$-dependent geodesic contribution. Within \eqref{eq:ee-finite-log-window}, the evolved positions $\Phi_t(X_j)$ and $\Phi_{-t}(X_j)$ approach the joining points $x_{m_j+1}$ and $x_{m_j}$, so their uniformized coordinates $F_\pm(X_j)=x_\xi(\Phi_{\pm t}(X_j))$ approach $x_\xi(x_{m_j+1})=(m_j+1)L_{\mathrm{eff};1}/q$ and $x_\xi(x_{m_j})=m_j L_{\mathrm{eff};1}/q$ as
\begin{equation}\label{eq:ee-finite-log-position-approach}
\begin{aligned}
    &F_+(X_j) \approx \frac{(m_j+1)L_{\mathrm{eff};1}}{q} - \frac{LL_{\mathrm{eff};1}e^{2\theta_1}}{q^2\pi^2[1+\tanh(2\theta_2)]t},\\
    &F_-(X_j) \approx \frac{m_j L_{\mathrm{eff};1}}{q} + \frac{LL_{\mathrm{eff};1}e^{2\theta_1}}{q^2\pi^2[1+\tanh(2\theta_2)]t}.
\end{aligned}
\end{equation}
As the two endpoints lie in distinct cells, the absolute values of the $\sinh$ and $\cosh$ arguments in \eqref{eq:ee-holographic-candidates} remain of order $\pi L_{\mathrm{eff};1}/(q\beta)\gg 1$ within \eqref{eq:ee-finite-log-window} under \eqref{eq:AMQ-parameter-region}. Using $|\sinh u|\approx\cosh u\approx e^{|u|}/2$ for $|u|\gg 1$, $S_A(t)$ reduces to
\begin{equation}\label{eq:ee-finite-log-correlator}
\begin{aligned}
S_A(t) \approx& \frac{c}{3}\ln\frac{\beta}{2\pi}
- \frac{c}{12}\ln\prod_{j=1}^2\left[F_+'(X_j)F_-'(X_j)\right]+ \frac{\pi c}{6\beta}\min\Bigg\{
  \sum_{\sigma=\pm}\left[F_\sigma(X_1)-F_\sigma(X_2)\right], \\
&2L_{\mathrm{eff};1}-\sum_{\sigma=\pm}\left[F_\sigma(X_1)-F_\sigma(X_2)\right], 
  \sum_{j=1}^2\left[F_+(X_j)-F_-(X_j)\right]
\Bigg\}.
\end{aligned}
\end{equation}
Substituting \eqref{eq:ee-finite-log-position-approach} into \eqref{eq:ee-finite-log-correlator} shows that the leading $1/t$ corrections cancel in the two connected candidates $S_A^{\mathrm{con},(0)}(t)$ and $S_A^{\mathrm{con},(-1)}(t)$. In contrast, the disconnected candidate acquires a time-dependent contribution $-(2c/3)LL_{\mathrm{eff};1}e^{2\theta_1}/\{q^2\pi\beta[1+\tanh(2\theta_2)]t\}$. Because of the large factor $L_{\mathrm{eff};1}/(q\beta)\gg 1$, this $1/t$ geodesic term can still vary rapidly inside \eqref{eq:ee-finite-log-window} and obscure the logarithmic scaling when the disconnected candidate gives the minimum. Measuring the logarithmic growth rate via $t \partial_t S_A(t)$, this term contributes $(2c/3)LL_{\mathrm{eff};1}e^{2\theta_1}/\{q^2\pi\beta[1+\tanh(2\theta_2)]t\}$, compared with the constant $2c/3$ from the Jacobian term \eqref{eq:ee-finite-log-jacobian-contribution}.\footnote{As the logarithmic term \eqref{eq:ee-finite-log-jacobian-contribution} arises purely from the conformal transformation (Jacobian) factors of the twist operators in \eqref{eq:torus-time-exact-replica}, it depends on the theory only through the central charge $c$ and is independent of other microscopic details of the CFT.} For the Jacobian term to govern $S_A(t)$, so that both the $1/t$ geodesic contribution to $S_A(t)$ and its contribution to $t\partial_t S_A(t)$ are negligible compared with $2c/3$, we require $t\gg 2LL_{\mathrm{eff};1}e^{2\theta_1}/\{q^2\pi\beta[1+\tanh(2\theta_2)]\}$. Combining this bound with \eqref{eq:ee-finite-log-window} restricts $t$ to
\begin{equation}\label{eq:ee-finite-log-dominance-window}
\frac{L}{q\pi[1+\tanh(2\theta_2)]}
\max\left\{e^{2\theta_1}, \left|\cot\frac{q\pi X_1}{L}\right|, \left|\cot\frac{q\pi X_2}{L}\right|, \frac{2L_{\mathrm{eff};1}e^{2\theta_1}}{q\beta}\right\}
\ll t \ll \frac{P}{\pi},
\end{equation}
where $t \partial_t S_A(t)\approx 2c/3$ and $S_A(t)\approx (2c/3)\ln(qt/L)+\text{const.}$ For this time window, which is narrower than \eqref{eq:ee-finite-log-window}, to be nonempty, the parameters must satisfy
\begin{equation}
e^{2\theta_2}
\gg \max\left\{e^{2\theta_1}, \left|\cot\frac{q\pi X_1}{L}\right|, \left|\cot\frac{q\pi X_2}{L}\right|, \frac{2L_{\mathrm{eff};1}e^{2\theta_1}}{q\beta}\right\},
\end{equation}
whose last entry requires $e^{2(\theta_2-\theta_1)}\gg 2L_{\mathrm{eff};1}/(q\beta)\gg 1$ under \eqref{eq:AMQ-parameter-region}. Note that $\theta_2>\theta_1$ alone is not sufficient. For the case~(iii) interval $A=[x_m-a,x_m+b]$ with $0<a\le b\ll L/q$ where $|\cot(q\pi X_2/L)|\approx L/(q\pi a)\ge |\cot(q\pi X_1/L)|$ and $\beta\ll L_{\mathrm{eff};1}/q$, \eqref{eq:ee-finite-log-dominance-window} reduces to
\begin{equation}\label{eq:ee-short-crossing-log-window}
\max\left\{
  \frac{L^2}{q^2\pi^2[1+\tanh(2\theta_2)]a}, 
  \frac{2LL_{\mathrm{eff};1}e^{2\theta_1}}{q^2\pi\beta[1+\tanh(2\theta_2)]}
\right\}
\ll t \ll \frac{P}{\pi},
\end{equation}
which requires $e^{2\theta_2}\gg\max\{L/(q\pi a), 2L_{\mathrm{eff};1}e^{2\theta_1}/(q\beta)\}$ to be nonempty. Case~(iii) therefore provides the comparison of logarithmic growth between the two quenches.

This logarithmic growth in case~(iii) differs from the joining local quench behavior in \eqref{eq:crossing-usual-local-entropy} in three ways. First, its coefficient is $2c/3$ rather than $c/3$, because all four chiral Jacobians $F_\pm'(X_1)$ and $F_\pm'(X_2)$ scale as $t^{-2}$. Second, unlike the $(c/3)\ln t$ regime in \eqref{eq:crossing-usual-local-entropy}, which occurs during $a\ll t\ll b$ and vanishes when $a=b$, the window \eqref{eq:ee-short-crossing-log-window} starts much later than $a$ (since $L^2/(q^2\pi^2 a)\gg a$) and persists even for the symmetric interval $a=b$. Third, the underlying physical mechanisms are different. In the joining local quench, logarithmic growth arises from the uniform propagation of excitations emitted from $x=0$ across the interval endpoints. In our multi-joining quench within the window \eqref{eq:ee-short-crossing-log-window}, logarithmic growth arises instead from the inhomogeneous time evolution driving the holomorphic and anti-holomorphic operator positions $\Phi_t(X_j)$ and $\Phi_{-t}(X_j)$ toward the joining points, which makes the derivatives $F_\pm'(X_j)$ decay as $t^{-2}$.

By contrast, neither case~(i) nor case~(ii) exhibits this logarithmic-growth regime in the multi-joining quench. In case~(i), although the joining local quench exhibits $(c/3)\ln(t/\alpha)$ growth in \eqref{eq:local-halfline-growth}, both endpoints of the full cell $[x_m,x_{m+1})$ sit at joining points rather than in cell interiors, so the expansion in \eqref{eq:ee-finite-log-window} does not apply. In case~(ii), both endpoints lie inside the same cell ($m_1=m_2=m$). Although the single-endpoint Jacobian asymptotics \eqref{eq:ee-finite-log-window}--\eqref{eq:ee-finite-log-jacobian-contribution} still apply, \eqref{eq:ee-finite-log-correlator} fails. Indeed, the chiral maps $F_\pm$ satisfy
\begin{equation}
\frac{L_{\mathrm{eff};1}}{q\pi}\frac{\sin\bigl[q\pi(F_\pm(X_1)-F_\pm(X_2))/L_{\mathrm{eff};1}\bigr]}{\sqrt{F_\pm'(X_1)F_\pm'(X_2)}}
= \frac{L}{q\pi}\sin\frac{q\pi(X_1-X_2)}{L}.
\end{equation}
Within the window \eqref{eq:ee-finite-log-dominance-window}, the differences $\Delta F_\pm=F_\pm(X_1)-F_\pm(X_2)$ shrink and satisfy $\pi\Delta F_\pm/\beta\ll 1$ and $q\pi\Delta F_\pm/L_{\mathrm{eff};1}\ll 1$. Expanding both $\sinh(\pi\Delta F_\pm/\beta)$ in $S_A^{\mathrm{con},(0)}(t)$ and the sine in the identity above, we find that the Jacobian logarithm \eqref{eq:ee-finite-log-jacobian-contribution} cancels and $S_A^{\mathrm{con},(0)}(t)$ reduces to the vacuum value \eqref{eq:comparison-inside-initial}. Since $S_A^{\mathrm{con},(-1)}(t)$ and $S_A^{\mathrm{dis}}(t)$ carry $O(cL_{\mathrm{eff};1}/(q\beta))\gg c$ contributions, $S_A(t)$ is given by \eqref{eq:comparison-inside-initial} in this window. Outside \eqref{eq:ee-finite-log-dominance-window}, the growth, decrease, and periodic recurrences discussed in case~(ii) above remain unaffected.

\subsubsection[q-SSD limit: Further Evidence on Multi-joining Quench]{$q$-SSD limit: Further Evidence on Multi-joining Quench}
\label{sec:strict-qssd-control}
We keep the initial state fixed and take $\theta_2\to+\infty$ at fixed $t$, $\theta_1$, and $\beta$. This strict limit gives $f_2(x)=2\sin^2(q\pi x/L)$, with $f_2(x_m)=f_2'(x_m)=0$. In this limit, $H_2$ is the sum of $q$ identical SSD Hamiltonians, each acting independently on a cell of length $L/q$. Each SSD Hamiltonian has the same vacuum as the uniform CFT with periodic boundary conditions on a circle of circumference $L/q$, and its time evolution acts trivially on this vacuum up to an overall phase~\cite{Bai:2024azk}. In the multi-joining quench regime \eqref{eq:AMQ-controlled-window}, the initial state contains $q$ equivalent intervals of length $L/q$, with short-range entanglement between cells as described by \eqref{eq:AMQ-initial-Renyi-different-cells}. As $H_2$ introduces no coupling between neighboring cells, we expect the independent unitary evolution to preserve the entanglement entropy of each full cell with its complement.

We can verify this from \eqref{eq:ee-general-flow}--\eqref{eq:ee-holographic-entropy}. For a full cell with endpoints $X_2=x_m$ and $X_1=x_{m+1}$, the vanishing condition $f_2(x_m)=0$ implies that \eqref{eq:ee-general-flow} is solved by the constant positions $\xi_j(t)=ix_\xi(X_j)$ and $\bar\xi_j(t)=-ix_\xi(X_j)$. Differentiating \eqref{eq:ee-general-flow} with respect to $X_j$ gives $\partial_t\partial_{X_j}\xi_j(t)=(f_2'-f_2f_1'/f_1)\big|_{x=X_j}\partial_{X_j}\xi_j(t)$, while the equation for $\partial_{X_j}\bar\xi_j(t)$ has the opposite sign, where the prefactor vanishes because $f_2(x_m)=f_2'(x_m)=0$. Hence both the endpoint positions and their derivatives $\partial_{X_j}\xi_j(t)$ and $\partial_{X_j}\bar\xi_j(t)$ remain time independent, so all three candidates in \eqref{eq:ee-holographic-candidates} stay fixed at their $t=0$ values. Minimizing via \eqref{eq:ee-holographic-entropy} then confirms
\begin{equation}\label{eq:ee-ssd-cell-invariance}
S_{[x_m,x_{m+1})}(t)\approx S_{[x_m,x_{m+1})}(0).
\end{equation}
The constant entanglement entropy of each cell under $H_2$ in this strictly decoupled limit supports the interpretation of our large finite-$\theta_2$ protocol as a multi-joining quench. In contrast, every finite $\theta_2$ considered above has $f_2(x_m)>0$ and permits interactions across all joining points.

\par\endgroup

\subsection{Time Evolution of the Stress Tensor}
\label{sec:stress-tensor}
 In this subsection, we study the time evolution of the one-point functions of the stress tensor, {$\langle T(t,x)\rangle$} and {$\langle\bar T(t,x)\rangle$} in \eqref{eq:Def-T-Exp}. In the coordinates {$\xi$} and {$\bar\xi$} in \eqref{eq:preparation-xi}, the one-point functions of {$T$} and {$\bar T$} in the initial state take the same constant value. The one-point functions \eqref{eq:Def-T-Exp} in the coordinate {$x$} follow from this value by conformal transformations along the characteristics of velocities {$+f_2$} and {$-f_2$} for {$T$} and {$\bar T$}, respectively. We first express this constant value in terms of the partition function {$Z_{BB}=\langle B|e^{-\beta H_\xi/2}|B\rangle$} on the annulus \eqref{eq:app-annulus-domain}. Here, {$H_\xi$} generates translations in {$\tau_\xi$}, with the Casimir energy specified in \eqref{eq:app-cylinder-normalization}, and we denote by {$\langle\cdots\rangle_{BB}$} the expectation value on this annulus normalized by {$Z_{BB}$}, as defined in \eqref{eq:app-normalized-correlator}. By the doubling trick used in Section~\ref{sec:initial-state-preparation} (see \eqref{eq:app-stress-gluing} and \eqref{eq:app-doubled-stress}), {$T$} and {$\bar T$} form a single holomorphic stress tensor on the torus obtained by doubling the annulus~\cite{cardy2008boundaryconformalfieldtheory}. In the absence of other insertions its one-point function is constant, so that {$\langle T(\xi)\rangle_{BB}=\langle\bar T(\bar\xi)\rangle_{BB}$}. Differentiating {$\ln Z_{BB}$} at fixed {$B$} and {$L_{\mathrm{eff};1}$}, we obtain \eqref{eq:app-stress-onepoint} as
\begin{equation}\label{eq:stress-onepoint-BB}
 \langle T(\xi)\rangle_{BB}=\langle\bar T(\bar\xi)\rangle_{BB}
 =-\frac{2\pi}{L_{\mathrm{eff};1}}\partial_\beta\ln Z_{BB}.
\end{equation}
  In the nonrotating BTZ preparation saddle assumed in Sections~\ref{sec:entanglement-time-evolution} and~\ref{sec:comparison-local-joining}, which we use in the regime {$\beta\ll L_{\mathrm{eff};1}$} as in Section~\ref{sec:initial-state-preparation}, we have {$\ln Z_{BB}\approx\pi cL_{\mathrm{eff};1}/(12\beta)$} up to a term independent of {$\beta$}~\cite{Hartman:2013qma,cardy2008boundaryconformalfieldtheory}. From \eqref{eq:stress-onepoint-BB}, we then obtain {$\langle T(\xi)\rangle_{BB}=\langle\bar T(\bar\xi)\rangle_{BB}\approx c\pi^2/(6\beta^2)$}.

 Let {$\Phi_t(x)$} be the {$H_2$} characteristic flow defined by {$\partial_t\Phi_t(x)=f_2(\Phi_t(x))$} and {$\Phi_0(x)=x$}, where we let the coordinate {$x$} run over the real line as in Sections~\ref{sec:entanglement-time-evolution} and~\ref{sec:comparison-local-joining}. With {$X_j$} replaced by {$x$}, we obtain from \eqref{eq:ee-general-flow}
\begin{equation}\label{eq:stress-characteristic-coordinates}
 \xi(t,x)=i x_\xi(\Phi_t(x)),\quad
 \bar\xi(t,x)=-i x_\xi(\Phi_{-t}(x)).
\end{equation}
In the reference coordinate $w=ix$ at $\tau_0=0$, $\partial_w=-i\partial_x$. The Schwarzian derivative, defined in \eqref{eq:app-stress-transformation}, therefore obeys $\{\xi,w\}=-\{-i\xi,x\}$. The same sign follows from $\bar w=-ix$ for the anti-holomorphic component. Using the transformation law in \eqref{eq:app-stress-transformation}~\cite{cardy2008boundaryconformalfieldtheory}, we obtain
\begin{equation}\label{eq:stress-flow-pullback}
\begin{aligned}
 \langle T(t,x)\rangle
 &=\big[\partial_x(-i\xi)\big]^2\langle T(\xi)\rangle_{BB}
       -\frac{c}{12}\{-i\xi,x\},\\
 \langle\bar T(t,x)\rangle
 &=\big[\partial_x(i\bar\xi)\big]^2\langle\bar T(\bar\xi)\rangle_{BB}
       -\frac{c}{12}\{i\bar\xi,x\}.
\end{aligned}
\end{equation}
    For a smooth evolution envelope, the same formula follows from the Virasoro transformation law for orientation-preserving diffeomorphisms of the circle~\cite{Moosavi2024}. It also holds at zeros of {$f_2$}, since the finite-time flow remains a smooth diffeomorphism.

       For the {$q$}-M\"obius envelopes {$f_i(x)=1-\tanh(2\theta_i)\cos(2q\pi x/L)$}, {$i=1,2$}, in \eqref{eq:qM-H1} and \eqref{eq:torus-time-envelope} at finite {$\theta_i$}, we define the spatial coordinate {$u$} by {$u(x)=\int_0^x\mathrm{d}y/f_2(y)$}. Since {$u(\Phi_{\pm t}(x))=u(x)\pm t$}, differentiation gives {$\partial_x\Phi_{\pm t}(x)=f_2(\Phi_{\pm t}(x))/f_2(x)$}. Differentiating {$x_\xi'=1/f_1$}, we obtain
\begin{equation}\label{eq:stress-schwarzian-prep}
 \{x_\xi,x\}
 =-\frac{f_1''}{f_1}+\frac{(f_1')^2}{2 f_1^2}
 =2\pi^2 q^2\left[\frac1{L^2}
       -\frac1{L_{\mathrm{eff};1}^2 f_1(x)^2}\right].
\end{equation}
Since $u'=1/f_2$, we obtain $\{u,x\}$ from \eqref{eq:stress-schwarzian-prep} by replacing $f_1$ and $L_{\mathrm{eff};1}$ with $f_2$ and $L_{\mathrm{eff};2}$. Applying the Schwarzian chain rule to $x_\xi\circ\Phi_t$ and to $u\circ\Phi_t=u+t$, we then obtain
\begin{equation}
\begin{aligned}
 \{-i\xi,x\}
 &=\big[\partial_x\Phi_t(x)\big]^2
     \left.\big(\{x_\xi,y\}-\{u,y\}\big)\right|_{y=\Phi_t(x)}
       +\{u,x\}\\
 &=2\pi^2q^2\left[\frac{1}{L^2}
    -\frac{[\partial_x(-i\xi)]^2}{L_{\mathrm{eff};1}^2}\right].
\end{aligned}
\end{equation}
Replacing $t$ by $-t$ gives the result for $i\bar\xi$. Inserting these expressions into \eqref{eq:stress-flow-pullback}, we obtain the exact one-point functions in the coordinate {$x$} as
\begin{equation}\label{eq:stress-original-lapse}
\begin{aligned}
 \langle T(t,x)\rangle
 &=\left(\langle T(\xi)\rangle_{BB}
       +\frac{c\pi^2q^2}{6L_{\mathrm{eff};1}^2}\right)
 \left[\frac{f_2(\Phi_t(x))}{f_2(x)f_1(\Phi_t(x))}\right]^2
       -\frac{c\pi^2q^2}{6L^2},\\
 \langle\bar T(t,x)\rangle
 &=\left(\langle\bar T(\bar\xi)\rangle_{BB}
       +\frac{c\pi^2q^2}{6L_{\mathrm{eff};1}^2}\right)
 \left[\frac{f_2(\Phi_{-t}(x))}{f_2(x)f_1(\Phi_{-t}(x))}\right]^2
       -\frac{c\pi^2q^2}{6L^2}.
\end{aligned}
\end{equation}
In the coordinate $u$, let $T_u$ and $\bar T_u$ denote the chiral stress tensors at position $u$. Applying \eqref{eq:app-stress-transformation} to the change $x\mapsto u(x)$ and using $\{u,x\}$, we obtain
\begin{equation}\label{eq:stress-optical-final}
 \langle T_u(t,u(x))\rangle
 =f_2(x)^2\left[\langle T(t,x)\rangle+\frac{c\pi^2q^2}{6L^2}\right]
 -\frac{c\pi^2q^2}{6L_{\mathrm{eff};2}^2},
\end{equation}
with the same relation for $\bar T_u$. Substituting \eqref{eq:stress-original-lapse} into \eqref{eq:stress-optical-final}, we find that $\langle T_u(t,u(x))\rangle$ and $\langle\bar T_u(t,u(x))\rangle$ depend on $x$ only through $f_2/f_1$ at $\Phi_t(x)$ and $\Phi_{-t}(x)$, respectively. The terms proportional to $q^2$ in \eqref{eq:stress-original-lapse} and \eqref{eq:stress-optical-final} come from the conformal anomaly.

    To write {$f_2/f_1$} at {$\Phi_{\pm t}(x)$} explicitly, we note that the integral defining {$u$} gives {$\tan(q\pi u(x)/L_{\mathrm{eff};2})=e^{2\theta_2}\tan(q\pi x/L)$}, with {$u(0)=0$} and the branch fixed by continuity. Expressing {$f_2/f_1$} in this coordinate and using {$u(\Phi_{\pm t}(x))=u(x)\pm t$}, we obtain
\begin{equation}\label{eq:stress-envelope-ratio}
 \frac{f_2(\Phi_{\pm t}(x))}{f_1(\Phi_{\pm t}(x))}
 =\frac{\cosh(2\theta_1)}{\cosh(2\theta_2)}
 \left[
 \cosh(2\theta_1-2\theta_2)
 -\sinh(2\theta_1-2\theta_2)
 \cos \left(\frac{2\pi[u(x)\pm t]}{P}\right)
 \right]^{-1}.
\end{equation}
        Each of the one-point functions in \eqref{eq:stress-original-lapse} is thus a periodic function of {$t$} with period {$L_{\mathrm{eff};2}/q$}. At {$t=0$}, the squared factors in \eqref{eq:stress-original-lapse} reduce to {$1/f_1(x)^2$}, in agreement with \eqref{eq:app-original-stress}. In the BTZ saddle, the coefficient {$\langle T(\xi)\rangle_{BB}+c\pi^2q^2/(6L_{\mathrm{eff};1}^2)$} of {$1/f_1(x)^2$} is positive, so that {$\langle T(0,x)\rangle$} and {$\langle\bar T(0,x)\rangle$} reach their maxima where {$f_1(x)$} reaches its minima, namely, at the joining points {$x_m=mL/q$} for {$\theta_1>0$}. The initial energy density of {$H_0$}, which is proportional to the sum of these one-point functions (see \eqref{eq:stress-energy-density}), therefore also reaches its maxima at {$x_m$}. For $f_2=1$, we have $\Phi_{\pm t}(x)=x\pm t$, and we obtain $\langle T(t,x)\rangle=\langle T(0,x+t)\rangle$ and $\langle\bar T(t,x)\rangle=\langle\bar T(0,x-t)\rangle$ from \eqref{eq:stress-original-lapse}. For $\theta_2=\theta_1$, the one-point functions in \eqref{eq:stress-original-lapse} stay fixed and those of $T_u$ and $\bar T_u$ equal the constant value in \eqref{eq:stress-onepoint-BB}. In the uniform limit $\theta_1=\theta_2=0$, we obtain $\langle T(t,x)\rangle=\langle\bar T(t,x)\rangle\approx c\pi^2/(6\beta^2)$ in the BTZ saddle.

 We note that, whereas {$\varepsilon(t,x)$} depends on {$t$} in general, {$\langle H_2\rangle$} does not, since {$H_2$} commutes with the time-evolution operator {$U^{(2)}(t)=e^{-itH_2}$}. At a joining point {$x_m=mL/q$} and at the center of the adjacent cell, we have {$\langle T(t,x)\rangle=\langle\bar T(t,x)\rangle$} at all times. Indeed, {$u(x_m)=mL_{\mathrm{eff};2}/q$} and {$u((x_m+x_{m+1})/2)=(m+1/2)L_{\mathrm{eff};2}/q$}. At either position the cosine in \eqref{eq:stress-envelope-ratio} has the same value for {$+t$} and {$-t$}. At {$t=L_{\mathrm{eff};2}/(2q)$}, its value is the negative of its value at {$t=0$}. Using \eqref{eq:stress-original-lapse} and subtracting the constant Schwarzian contribution from the energy density, we obtain, in the BTZ saddle,
\begin{equation}\label{eq:stress-half-period-ratio}
 \frac{\varepsilon(P/2,x)+c\pi q^2/(6L^2)}
      {\varepsilon(0,x)+c\pi q^2/(6L^2)}
 =\begin{cases}
 e^{8(\theta_2-\theta_1)}, & x=x_m,\\
 e^{8(\theta_1-\theta_2)}, & x=\frac{x_m+x_{m+1}}{2}.
 \end{cases}
\end{equation}
   Since the denominator in \eqref{eq:stress-half-period-ratio} is positive in the BTZ saddle, over the first half-period the energy density decreases at the joining point and increases at the center when {$\theta_2<\theta_1$}. The two trends reverse when $\theta_2>\theta_1$. In Fig.~\ref{fig:amq-stress-time}, we show {$\varepsilon(t,x)$} in \eqref{eq:stress-energy-density} itself. For the parameters in panels~(a) and~(b), the center energy density stays negative throughout the cycle. The energy densities at the joining point and the center both return to their initial values after {$L_{\mathrm{eff};2}/q$}.

\begin{figure}[tb]
\centering
\includegraphics[width=\textwidth]{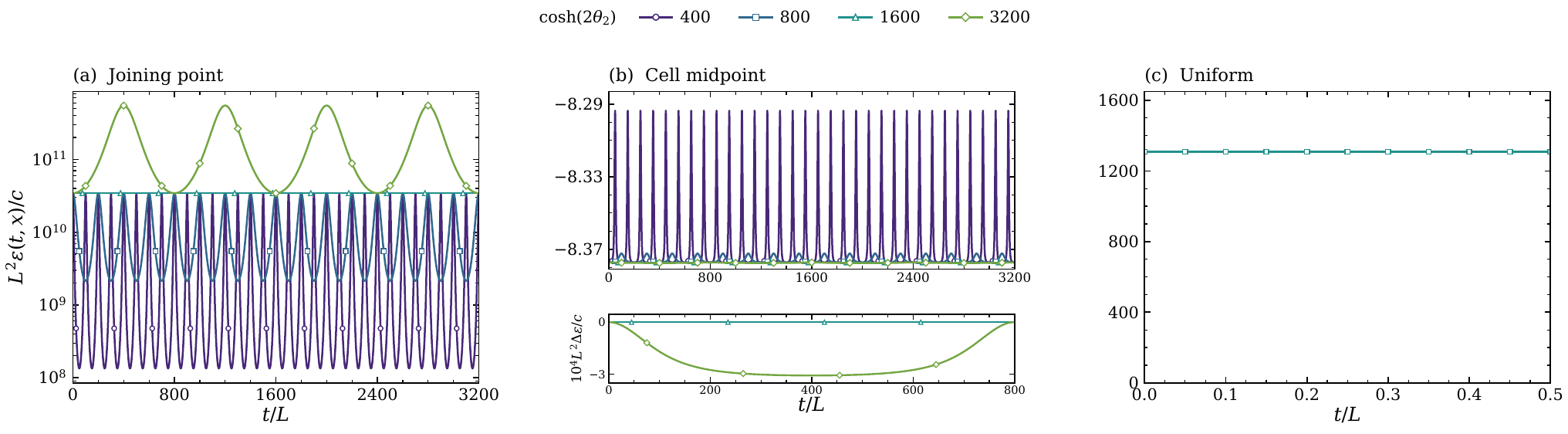}
\caption[Time dependence of the energy density in the BTZ saddle]{Time dependence of the energy density \eqref{eq:stress-energy-density} in the BTZ saddle. In (a), we show the time dependence of the energy density at the joining point {$x=L/4$} and use a logarithmic vertical scale. In (b), we show the time dependence of the energy density at the cell center {$x=L/8$} on a linear scale. In the upper plot of (b), the curves with {$\cosh(2\theta_2)=1600$} and {$3200$} overlap. To distinguish them, we show {$10^4L^2\Delta\varepsilon/c$} for these two values of {$\theta_2$} in the lower plot of (b) over {$0\leq t/L\leq800$}, where {$\Delta\varepsilon=\varepsilon(t,L/8)-\varepsilon(0,L/8)$} is the change of the energy density from its initial value. In (a) and (b), we use {$L=10^9$} in cutoff units, {$q=4$}, {$\beta/L=20$}, and {$\cosh(2\theta_1)=1600$}. In these panels, we indicate {$\cosh(2\theta_2)=400,800,1600,3200$}, with {$\theta_2\geq0$}, by the colors and markers. We show the curves in (a) and in the upper plot of (b) over {$0\leq t/L\leq3200$}. In (c), we use the uniform benchmark $L=10^4$, $\beta/L=0.02$, and $\theta_1=\theta_2=0$. In this case, we have $L^2\varepsilon/c\approx\pi/[6(\beta/L)^2]$, independent of position and time.}
\label{fig:amq-stress-time}
\end{figure}

\subsection{Line Tension Picture}
\label{sec:line-tension}
In this section, we introduce an effective description for the entanglement dynamics in 2d holographic CFTs, the so-called line tension picture. In the line tension picture, we describe entanglement growth after a quench by minimizing a functional over curves through spacetime. It originated from the minimal-cut description of random unitary circuits~\cite{2017PhRvX...7c1016N}. \cite{2018arXiv180300089J} proposed that a membrane with an orientation-dependent tension describes coarse-grained entanglement dynamics in chaotic systems. \cite{Mezei:2018jco} derived this prescription from holographic extremal surfaces for large regions and long times. In one spatial dimension, the membrane reduces to a curve. \cite{Bai:2024azk} used such curves to study the operator entanglement of $q$-M\"obius evolution on a circle.

 Here we apply the line tension picture to the entanglement entropy of a single interval during the time evolution that we considered in Sections~\ref{sec:entanglement-time-evolution} and~\ref{sec:comparison-local-joining}. We use the holographic setting of Sections~\ref{sec:entanglement-time-evolution} and~\ref{sec:comparison-local-joining} with a tensionless brane and vanishing boundary entropy. We work in the regime \eqref{eq:AMQ-parameter-region}. We label the points on the initial slice by the coordinate {$x_\xi$} in \eqref{eq:preparation-real-coordinates}, which is determined by the envelope {$f_1$} of {$H_1$} through {$\mathrm{d}x_\xi=\mathrm{d}x/f_1(x)$}. At time {$t$}, we trace the two characteristics of {$H_2$} with velocities {$\pm f_2(x)$} back to that slice. This yields {$\xi(t,x)$} and {$\bar\xi(t,x)$} in \eqref{eq:stress-characteristic-coordinates}. The real time and position on the flat cylinder of circumference {$L_{\mathrm{eff};1}$} in Section~\ref{sec:initial-state-preparation} are
\begin{equation}\label{eq:line-real-preparation-coordinates}
t_\xi(t,x)=-\frac{i}{2}(\xi+\bar\xi),\quad
x_\xi(t,x)=-\frac{i}{2}(\xi-\bar\xi).
\end{equation}

 At {$t=0$}, these give {$t_\xi=0$} and the initial position {$x_\xi(x)$}. We consider a piecewise smooth curve {$\gamma$} on this cylinder as a cut through spacetime. We denote the entanglement cost of this cut by {$S_{\mathrm{line}}[\gamma]$} and call it the line cost. Consider two neighboring points on one of these curves. The part of the curve between them is timelike, lightlike, or spacelike according as {$|\dd x_\xi|$} is smaller than, equal to, or greater than {$|\dd t_\xi|$}. We refer to the timelike and lightlike cases as causal. On a segment with {$\mathrm{d}t_\xi\ne0$}, the slope of {$\gamma$} is {$v_\xi=\mathrm{d}x_\xi/\mathrm{d}t_\xi$}. The line tension {$\mathcal T(v_\xi)$} gives the entanglement cost per unit {$t_\xi$} along this segment. We therefore write the entanglement cost of an infinitesimal part of this segment, along which {$t_\xi$} changes by {$\mathrm{d}t_\xi$}, as {$\mathrm{d}S_{\mathrm{line}}=\mathcal T(v_\xi)|\mathrm{d}t_\xi|$}. In the scaling limit of a two-dimensional holographic CFT, the thermal entropy density in the coordinates {$(t_\xi,x_\xi)$} is {$s_{\mathrm{th}}=\pi c/(3\beta)$}. The line tension and its integral along $\gamma$ are~\cite{Goto:2021gve,Bai:2024azk}
\begin{equation}\label{eq:line-functional-max}
\begin{aligned}
 \mathcal T(v_\xi)&=
 \begin{cases}
 s_{\mathrm{th}}, & |v_\xi|\leq1,\\
 s_{\mathrm{th}}|v_\xi|, & |v_\xi|>1,
 \end{cases}\\[3pt]
 S_{\mathrm{line}}[\gamma]
 &=s_{\mathrm{th}}\int_\gamma\max\{|\dd t_\xi|,|\dd x_\xi|\}
 =\frac{\pi c}{6\beta}\int_\gamma\left(|\dd\xi|+|\dd\bar\xi|\right).
\end{aligned}
\end{equation}
For {$\dd t_\xi=0$}, the integrand is {$s_{\mathrm{th}}|\dd x_\xi|$} by continuity. The last equality follows from {$|\dd t_\xi+\dd x_\xi|+|\dd t_\xi-\dd x_\xi|=2\max\{|\dd t_\xi|,|\dd x_\xi|\}$}.

      For an interval {$A=[X_2,X_1]$}, we minimize {$S_{\mathrm{line}}[\gamma]$} over two kinds of cuts {$\gamma$}. A cut of the first kind is a curve that connects the two endpoints of {$A$} on the side of {$A$} or on the side of {$\overline{A}$}. A cut of the second kind consists of two curves from the two endpoints of {$A$} to the initial slice. In this application, we consider only the two kinds of cuts specified above. To evaluate their costs, we fix the two endpoints of a curve and its winding around the circle. For a curve connecting the endpoints of {$A$}, we allow only the two windings on the side of {$A$} or on the side of {$\overline A$}, without additional turns around the circle. We denote by {$\Delta t_\xi$} and {$\Delta x_\xi$} the time and spatial displacements between these endpoints. Here, we let {$x_\xi$} run over the real line, so that {$\Delta x_\xi$} includes the winding. The first integral in \eqref{eq:line-functional-max} is bounded below by both $|\Delta t_\xi|$ and $|\Delta x_\xi|$. A straight segment between these endpoints attains the larger of these two bounds. The minimum of $S_{\mathrm{line}}[\gamma]$ over curves with these endpoints and this winding is therefore $s_{\mathrm{th}}\max\{|\Delta t_\xi|,|\Delta x_\xi|\}$.

For example, we consider the two endpoints of $A$ at the same $t_\xi\geq0$, with $0<\Delta x_\xi<L_{\mathrm{eff};1}$ along the interval. A cut of the first kind can run along the interval or its complement. For a cut of the second kind, each of the two curves has {$|\Delta t_\xi|=t_\xi$}, wherever it ends on the initial slice. By the lower bound {$|\Delta t_\xi|$} on the first integral in \eqref{eq:line-functional-max}, the line cost of each curve is at least {$s_{\mathrm{th}}t_\xi$}. A segment at fixed {$x_\xi$} attains this bound. The minimum line cost is therefore
\begin{equation}
\min_{\gamma} S_{\mathrm{line}}[\gamma]
=s_{\mathrm{th}}\min \left\{
\Delta x_\xi,\ L_{\mathrm{eff};1}-\Delta x_\xi,\ 2t_\xi
\right\}.
\label{eq:line-equal-time-minimum}
\end{equation}
 The third entry in \eqref{eq:line-equal-time-minimum} grows with $t_\xi$ and equals the smaller of the first two entries at $t_\xi=\min\{\Delta x_\xi,L_{\mathrm{eff};1}-\Delta x_\xi\}/2$. For a general evolution envelope $f_2(x)$, the two endpoints of $A$ at the same time $t$ can have different values of $t_\xi$. We therefore express the line cost in the coordinates {$(t,x)$}. We recall that {$\xi(t,x)$} and {$\bar\xi(t,x)$} in \eqref{eq:stress-characteristic-coordinates} are the coordinates in \eqref{eq:ee-general-flow} with the initial position {$X_j$} replaced by {$x$}. They are imaginary for real {$t$} and {$x$}, and {$\xi_j(t)=\xi(t,X_j)$} and {$\bar\xi_j(t)=\bar\xi(t,X_j)$}. The initial slice obeys {$\xi+\bar\xi=0$}. We find from \eqref{eq:stress-characteristic-coordinates} that {$\xi(t,x)$} and {$\bar\xi(t,x)$} are constant along the characteristics of {$H_2$} with velocities {$-f_2(x)$} and {$f_2(x)$}, respectively. We therefore obtain
\begin{equation}
\partial_t\xi(t,x)=f_2(x)\partial_x\xi(t,x),
 \quad
\partial_t\bar\xi(t,x)=-f_2(x)\partial_x\bar\xi(t,x).
\label{eq:line-characteristics}
\end{equation}
    We find from \eqref{eq:torus-time-jacobians}, with {$X_j$} replaced by {$x$}, that the spatial derivatives obey {$\partial_x\xi/i>0$} and {$\partial_x\bar\xi/(-i)>0$}. We obtain from \eqref{eq:line-characteristics} the differentials along {$\gamma$} as {$\mathrm{d}\xi=\partial_x\xi [\mathrm{d}x+f_2(x)\mathrm{d}t]$} and {$\mathrm{d}\bar\xi=\partial_x\bar\xi [\mathrm{d}x-f_2(x)\mathrm{d}t]$}. Since {$\partial_x\xi/i$} and {$\partial_x\bar\xi/(-i)$} are positive, the absolute values of these differentials are {$|\mathrm{d}\xi|=(\partial_x\xi/i) |\mathrm{d}x+f_2(x)\mathrm{d}t|$} and {$|\mathrm{d}\bar\xi|=[\partial_x\bar\xi/(-i)] |\mathrm{d}x-f_2(x)\mathrm{d}t|$}. Substituting them into the last integral in \eqref{eq:line-functional-max}, we obtain the line cost in the coordinates {$(t,x)$} as
\begin{equation}
S_{\mathrm{line}}[\gamma]
=
\frac{\pi c}{6\beta}
\int_\gamma
\left[
\frac{\partial_x\xi(t,x)}{i}
\left|\dd x+f_2(x)\dd t\right|
+
\frac{\partial_x\bar\xi(t,x)}{-i}
\left|\dd x-f_2(x)\dd t\right|
\right].
\label{eq:line-functional-original}
\end{equation}
 We find from \eqref{eq:stress-characteristic-coordinates} that the two coefficients are {$\partial_x[x_\xi(\Phi_t(x))]$} and {$\partial_x[x_\xi(\Phi_{-t}(x))]$}. They depend on both {$f_1$} and {$f_2$}. At {$t=0$}, both coefficients equal {$1/f_1(x)$}. On a segment with {$\mathrm{d}x=f_2(x)\mathrm{d}t$}, the second term in \eqref{eq:line-functional-original} vanishes. On a segment with {$\mathrm{d}x=-f_2(x)\mathrm{d}t$}, the first term vanishes.

For the $q$-M\"obius envelopes in \eqref{eq:qM-H1} and \eqref{eq:torus-time-envelope} with finite $\theta_1$ and $\theta_2$, the two coefficients in \eqref{eq:line-functional-original} are $F_\pm'(x)$ by \eqref{eq:crossing-chiral-map} and \eqref{eq:stress-characteristic-coordinates}. Along a curve with {$\dd x/\dd t=\pm f_2(x)$}, we have {$\dd x_\xi=\pm\dd t_\xi$} and {$\dd t_\xi=f_2(x)F_\pm'(x)\dd t$} by \eqref{eq:line-real-preparation-coordinates} and \eqref{eq:line-characteristics}. Thus $v_\xi=\pm1$ on these two lightlike curves. We denote the entanglement cost per unit $t$ along each curve by {$\mathcal T_\pm(t,x)$}. Converting from $t_\xi$ to $t$ in \eqref{eq:line-functional-max}, we obtain
\begin{equation}\label{eq:gravity-directional-cost}
 \mathcal T_\pm(t,x)
 =\mathcal T(\pm1)\left.\frac{\dd t_\xi}{\dd t}\right|_{\dd x/\dd t=\pm f_2(x)}
 =s_{\mathrm{th}} f_2(x)F_\pm'(x).
\end{equation}
Although {$\mathcal T(+1)=\mathcal T(-1)$}, the factors $F_+'(x)$ and $F_-'(x)$ can differ. Substituting \eqref{eq:gravity-directional-cost} into \eqref{eq:line-functional-original} gives the contribution from any displacement along $\gamma$,
\begin{equation}\label{eq:line-lab-stress}
 \dd S_{\mathrm{line}}=
 \frac{\mathcal T_+(t,x)|\dd x+f_2(x)\dd t|+
       \mathcal T_-(t,x)|\dd x-f_2(x)\dd t|}{2f_2(x)}.
\end{equation}
 We can now use \eqref{eq:stress-original-lapse} to express each entanglement cost in terms of the corresponding stress-tensor one-point function. For the curve with {$\mathrm{d}x/\mathrm{d}t=+f_2(x)$}, we find
\begin{equation}\label{eq:gravity-cost-stress}
 \left[\frac{\mathcal T_+(t,x)}{s_{\mathrm{th}} f_2(x)}\right]^2
 =\frac{\langle T(t,x)\rangle+c\pi^2 q^2/(6L^2)}
 {\langle T(\xi)\rangle_{BB}+c\pi^2 q^2/(6L_{\mathrm{eff};1}^2)}.
\end{equation}
For {$\mathcal T_-$} the numerator contains {$\langle\bar T(t,x)\rangle$} and the denominator contains {$\langle\bar T(\bar\xi)\rangle_{BB}$}. Since $F_\pm'(x)>0$, we take the positive square roots. For $f_1=f_2=1$, we have {$\mathcal T_+=\mathcal T_-=s_{\mathrm{th}}$} and recover \eqref{eq:line-functional-max}.

       We now minimize {$S_{\mathrm{line}}[\gamma]$} over the two kinds of cuts without assuming that the two endpoints of {$A$} have the same {$t_\xi$}. We first consider the cuts of the first kind on the side of {$A$}. For each of them, we have $\int|\dd\xi|\geq|\int\dd\xi|$ and $\int|\dd\bar\xi|\geq|\int\dd\bar\xi|$. For all these cuts, we can write the right-hand sides as {$-i(\xi_1-\xi_2)$} and {$i(\bar\xi_1-\bar\xi_2)$}, which are positive by \eqref{eq:torus-time-spacelike}. For the interval $A$ at time $t$, equality holds in both inequalities, since $\partial_x\xi/i>0$ and $\partial_x\bar\xi/(-i)>0$ along it. Using \eqref{eq:line-functional-max}, we therefore obtain the minimum over these cuts as $\frac{\pi c}{6\beta}\left[-i(\xi_1-\xi_2)+i(\bar\xi_1-\bar\xi_2)\right]$. In the same way, equality holds for $\overline{A}$ at time $t$ among the cuts of the first kind on the side of {$\overline{A}$}. Since the spatial circle has circumference $L_{\mathrm{eff};1}$ in the coordinate {$x_\xi$}, we obtain the minimum over these cuts as $\frac{\pi c}{6\beta}\left[2L_{\mathrm{eff};1}+i(\xi_1-\xi_2)-i(\bar\xi_1-\bar\xi_2)\right]$. We next consider the cuts of the second kind. For the curve from the endpoint $X_j$ to the initial slice, we have
\begin{equation}
\int\left(|\dd\xi|+|\dd\bar\xi|\right)
\geq
\left|\int\dd(\xi+\bar\xi)\right|.
\end{equation}
 Since $\xi+\bar\xi=0$ on the initial slice, we can write the right-hand side as $|\xi_j+\bar\xi_j|$ wherever the curve ends on this slice. Using \eqref{eq:line-functional-max}, we thus bound the line cost of this curve from below by {$\frac{\pi c}{6\beta}|\xi_j+\bar\xi_j|$}. We find that a curve at fixed $x_\xi$ attains this bound. Summing over the two curves, $j=1,2$, we obtain the minimum over the cuts of the second kind as $\frac{\pi c}{6\beta}\sum_{j=1}^{2}|\xi_j+\bar\xi_j|$. For $t\geq0$, we have $|\xi_j+\bar\xi_j|=-i(\xi_j+\bar\xi_j)$ by \eqref{eq:stress-characteristic-coordinates}. We thus obtain the minimum of $S_{\mathrm{line}}[\gamma]$ over the two kinds of cuts as the smallest of these three minima. The first two of these minima correspond to the connected geodesics with $k=0$ and $k=-1$ in \eqref{eq:ee-holographic-entropy}. The third corresponds to the disconnected surface.     

We now compare the three minima obtained above with the three candidates in \eqref{eq:ee-holographic-candidates}. For the two connected candidates, we require the differences in $-i\xi$ and $i\bar\xi$ between the endpoints along $A$ and {$\overline A$} to be much larger than $\beta$. For the disconnected candidate, we require $2t_\xi(t,X_j)\gg\beta$ at each endpoint. When these conditions hold, i.e.,
\begin{equation}
\begin{gathered}
-i(\xi_1-\xi_2)\gg\beta,
 \quad
i(\bar\xi_1-\bar\xi_2)\gg\beta,\\
L_{\mathrm{eff};1}+i(\xi_1-\xi_2)\gg\beta,
 \quad
L_{\mathrm{eff};1}-i(\bar\xi_1-\bar\xi_2)\gg\beta,\\
-i(\xi_j+\bar\xi_j)\gg\beta,
 \quad j=1,2,
\end{gathered}
\label{eq:line-validity}
\end{equation}
         we can approximate the candidates in \eqref{eq:ee-holographic-candidates} by using {$\ln\sinh z\approx z-\ln2$} and {$\ln\cosh z\approx z-\ln2$} for {$z\gg1$}. Using \eqref{eq:ee-holographic-entropy}, we then obtain {$S_A(t)\approx S_A^{\mathrm{line}}(t)$} up to the terms common to the three candidates, where we write the line tension estimate {$S_A^{\mathrm{line}}(t)$} as
\begin{equation}
\begin{aligned}
S_A^{\mathrm{line}}(t)
={}&\frac{\pi c}{6\beta}\min\Bigg\{
-i(\xi_1-\xi_2)+i(\bar\xi_1-\bar\xi_2),\\
&2L_{\mathrm{eff};1}+i(\xi_1-\xi_2)-i(\bar\xi_1-\bar\xi_2),
\ \sum_{j=1}^2\left[-i(\xi_j+\bar\xi_j)\right]
\Bigg\}.
\end{aligned}
\label{eq:line-entropy}
\end{equation}

     The right-hand side of \eqref{eq:line-entropy} is the smallest of the three minima obtained above, that is, the minimum of {$S_{\mathrm{line}}[\gamma]$} over the two kinds of cuts. The line tension picture therefore gives only the part of {$S_A(t)$} proportional to {$-i(\xi_1-\xi_2)$}, {$i(\bar\xi_1-\bar\xi_2)$}, and {$-i(\xi_j+\bar\xi_j)$}. The hierarchy in \eqref{eq:AMQ-parameter-region} alone does not ensure the inequalities in \eqref{eq:line-validity}. Using {$\sqrt{\partial_{X_j}\xi_j\partial_{X_j}\bar\xi_j}=\sqrt{F_+'(X_j)F_-'(X_j)}$} for the transformed cutoff at {$X_j$}, we find
\begin{equation}\tag{\theequation a}\label{eq:line-endpoint-difference}
\begin{aligned}
\frac{S_A(t)-S_A^{\mathrm{line}}(t)}{c}
&=\frac{1}{3}\ln\frac{\beta}{2\pi}
-\frac{1}{12}\sum_{j=1}^2\ln \left[F_+'(X_j)F_-'(X_j)\right]
+O \left(e^{-2\pi\Delta_{\min}/\beta}\right),
\end{aligned}
\end{equation}
 where {$\Delta_{\min}$} is the smallest of the six lengths in \eqref{eq:line-validity} (see Appendix~\ref{app:gravity-interior-length}). The first term is independent of {$t$}. The second term depends on {$t$} through the endpoint Jacobians {$F_+'(X_j)F_-'(X_j)$}. In particular, the inequalities in the last line of \eqref{eq:line-validity} fail at {$t=0$}.

  We show in Fig.~\ref{fig:amq-line-comparison} the entanglement entropy {$S_A(t)$} in \eqref{eq:ee-holographic-entropy} for two choices of the interval {$A$} during the time evolution in Sections~\ref{sec:entanglement-time-evolution} and~\ref{sec:comparison-local-joining} and for a uniform global quench ({$\theta_1=\theta_2=0$}). In panels~(a) and~(c), we compare {$S_A(t)$} with the line tension estimate {$S_A^{\mathrm{line}}(t)$} in \eqref{eq:line-entropy}. In panel~(a), the interval contains the joining point at {$x=L/4$}. The growth and subsequent time dependence depend on $\theta_2$. The inset shows the early-time growth. For each displayed value of $\theta_2$, we mark in the inset the first time at which the candidate that gives the minimum in \eqref{eq:ee-holographic-entropy} changes. We obtain each of these times by solving $S_A^{\mathrm{dis}}(t)=\min\{S_A^{\mathrm{con},(0)}(t),S_A^{\mathrm{con},(-1)}(t)\}$ and checking which candidate gives the minimum on both sides of the solution. In panel~(c), we show {$S_A(t)$} for the uniform global quench. It grows and then saturates. We have $F_\pm'(X_j)=1$ at both endpoints. The line tension estimate reproduces this growth and saturation except at early times, when the inequalities in the last line of \eqref{eq:line-validity} fail. The common additive term in the holographic entanglement entropy is absent from $S_A^{\mathrm{line}}(t)$. Thus the curves in (c) differ by $(1/3)\ln[\beta/(2\pi)]$ up to the exponential corrections in \eqref{eq:line-endpoint-difference}. At early times $2t_\xi(t,X_j)=2t$ is small compared with $\beta$, so the last condition in \eqref{eq:line-validity} fails. At $t=0$, {$\ln\cosh 0=0$} in the disconnected candidate of \eqref{eq:ee-holographic-candidates}. Hence $S_A(0)/c=(1/3)\ln(\beta/\pi)$ and $S_A^{\mathrm{line}}(0)=0$. To the same accuracy, the initial difference exceeds the difference between the two saturation values by {$(\ln 2)/3$}.

In panel~(b), we consider an interval contained in a single cell. We use this interval to test whether the regime in \eqref{eq:AMQ-parameter-region} suffices for the approximation in \eqref{eq:line-entropy}. 
   For {$X_2=L/16$} and {$X_1=3L/16$} at {$q=4$}, {$-i(\xi_1-\xi_2)$} and {$i(\bar\xi_1-\bar\xi_2)$} at {$t=0$} are equal, and from {$x_\xi(x)$} in \eqref{eq:preparation-real-coordinates}, we obtain them as
\begin{equation}\label{eq:line-cell-initial-separation}
-i(\xi_1-\xi_2)\big|_{t=0}
=
i(\bar\xi_1-\bar\xi_2)\big|_{t=0}
=d_\xi=
\frac{2L_{\mathrm{eff};1}}{q\pi}
\arctan\left(e^{-2\theta_1}\right).
\end{equation}
For the parameters in panel~(b), {$d_\xi$} is approximately {$0.07958L$}, while {$\beta=20L$}. It is therefore much smaller than {$\beta$}.
 The candidate {$S_A^{\mathrm{con},(0)}(t)$} gives the minimum in \eqref{eq:ee-holographic-entropy} at {$t=0$}, where it equals {$S_A^{\mathrm{con}}(0)$} in \eqref{eq:initial-holographic-channels}.
Substituting \eqref{eq:line-cell-initial-separation} for $d_\xi$ and
$f_1(X_1)=f_1(X_2)=1$ into \eqref{eq:initial-holographic-channels}, we obtain
\begin{equation}\label{eq:line-cell-initial-entropy}
S_A(0)
\approx
\frac c3
\ln\left[
\frac{\beta}{\pi}
\sinh\left(
\frac{2L_{\mathrm{eff};1}}{q\beta}
\arctan\left(e^{-2\theta_1}\right)
\right)
\right].
\end{equation}
In the cell-interior regime of \eqref{eq:AMQ-initial-Renyi-same-cell}, this initial entanglement entropy approaches the vacuum entanglement entropy of an interval of length $L/(2q)$ on a circle of circumference $L/q$~\cite{2004JSMTE..06..002C}. For {$\theta_2=\theta_1$}, the connected candidate in \eqref{eq:ee-matched-entropy} is constant and gives the minimum for {$t\geq0$}; the entanglement entropy {$S_A(t)$} in \eqref{eq:ee-matched-entropy} is therefore constant.

             We consider the {$q$}-M\"obius envelopes {$f_i(x)=1-\tanh(2\theta_i)\cos(2q\pi x/L)$}, {$i=1,2$}, with finite {$\theta_2\geq0$} and the parameter choices in panel~(b). The entanglement entropy {$S_A(t)$} in \eqref{eq:ee-holographic-entropy} for {$A=[L/16,3L/16]$} is then periodic in {$t$} with period {$L_{\mathrm{eff};2}/q$}. To show this, we first establish which candidate gives the minimum in \eqref{eq:ee-holographic-entropy}. We recall from Section~\ref{sec:stress-tensor} that {$\partial_x\Phi_t(x)=f_2(\Phi_t(x))/f_2(x)$}. Using \eqref{eq:stress-characteristic-coordinates} and {$\mathrm{d}x_\xi/\mathrm{d}x=1/f_1(x)$}, we write {$-i(\xi_1-\xi_2)$} as an integral over {$x\in A$}. Bounding {$f_2(\Phi_t(x))/f_1(\Phi_t(x))$} in the integrand by the maximum of {$f_2/f_1$}, we obtain
\begin{equation}
\begin{aligned}
-i(\xi_1-\xi_2)=
\int_{L/16}^{3L/16}
\frac{\dd x}{f_2(x)}
\frac{f_2(\Phi_t(x))}{f_1(\Phi_t(x))}\leq
\left[
\max_{x\in[0,L]}\frac{f_2(x)}{f_1(x)}
\right]
\int_{L/16}^{3L/16}\frac{\dd x}{f_2(x)}.
\end{aligned}
\label{eq:line-cell-separation-bound}
\end{equation}
In the same way, we write {$i(\bar\xi_1-\bar\xi_2)$} as the integral in \eqref{eq:line-cell-separation-bound} with $\Phi_t$ replaced by $\Phi_{-t}$, and we obtain the same bound. Evaluating the integral and the maximum in \eqref{eq:line-cell-separation-bound}, we obtain a {$t$}-independent upper bound on both {$-i(\xi_1-\xi_2)$} and {$i(\bar\xi_1-\bar\xi_2)$} as
\begin{equation}\label{eq:line-cell-gap-bound}
\frac{2P}{\pi}
\arctan \left(e^{-2\theta_2}\right)
\max\left\{
\frac{1-\tanh(2\theta_2)}{1-\tanh(2\theta_1)},
\frac{1+\tanh(2\theta_2)}{1+\tanh(2\theta_1)}
\right\}.
\end{equation}

For the four values of $\cosh(2\theta_2)$ in panel~(b), the bound is
at most $1.274L$, which is smaller than
$(\beta/\pi)\operatorname{arcsinh}(1)\approx5.611L$ and
$L_{\mathrm{eff};1}/2$. Each $\sinh$ factor of $S_A^{\mathrm{con},(0)}(t)$ in
\eqref{eq:ee-holographic-candidates} is therefore smaller than one,
and each $\cosh$ factor of $S_A^{\mathrm{dis}}(t)$ is at least one. We have {$L_{\mathrm{eff};1}+i(\xi_1-\xi_2)>-i(\xi_1-\xi_2)$} and {$L_{\mathrm{eff};1}-i(\bar\xi_1-\bar\xi_2)>i(\bar\xi_1-\bar\xi_2)$}. The candidate {$S_A^{\mathrm{con},(0)}(t)$} gives the minimum in \eqref{eq:ee-holographic-entropy} for all {$t$} for these parameters. Since {$1.274L<\beta=20L$}, we also find that both {$-i(\xi_1-\xi_2)$} and {$i(\bar\xi_1-\bar\xi_2)$} remain smaller than {$\beta$} at all times. The inequalities in the first line of \eqref{eq:line-validity} thus fail at all times, and we cannot use the line tension estimate {$S_A^{\mathrm{line}}(t)$} in \eqref{eq:line-entropy}. We display only {$S_A(t)$} in panel~(b). As in Section~\ref{sec:stress-tensor}, we let the coordinate {$x$} run over the real line. Since both envelopes have period {$L/q$}, we obtain
\begin{equation}\label{eq:line-cell-shift}
\Phi_{\pm(t+P)}(x)
=
\Phi_{\pm t}(x)\pm\frac{L}{q}.
\end{equation}

           We find from \eqref{eq:stress-characteristic-coordinates} and \eqref{eq:line-cell-shift} that {$-i(\xi_1-\xi_2)$}, {$i(\bar\xi_1-\bar\xi_2)$}, and the endpoint Jacobians {$\partial_{X_j}\xi_j/i$} and {$\partial_{X_j}\bar\xi_j/(-i)$} ({$j=1,2$}) are periodic in {$t$} with period {$L_{\mathrm{eff};2}/q$}. The candidate {$S_A^{\mathrm{con},(0)}(t)$} in \eqref{eq:ee-holographic-candidates} depends on {$t$} only through these quantities. Since this candidate gives the minimum in \eqref{eq:ee-holographic-entropy} for all {$t$}, we obtain
\begin{equation}
S_A(t+P)
\approx
S_A(t).
\label{eq:line-cell-revival}
\end{equation}
      To see how much {$S_A(t)$} changes by the half period {$t=L_{\mathrm{eff};2}/(2q)$}, we compute {$S_A(L_{\mathrm{eff};2}/(2q))-S_A(0)$}. At this time, {$-i(\xi_1-\xi_2)$} and {$i(\bar\xi_1-\bar\xi_2)$} are equal, and from \eqref{eq:stress-characteristic-coordinates}, we obtain them as
\begin{equation}
-i(\xi_1-\xi_2)
=
i(\bar\xi_1-\bar\xi_2)
=
\frac{2L_{\mathrm{eff};1}}{q\pi}
\arctan \left(e^{2\theta_1-4\theta_2}\right).
\label{eq:line-cell-half-period-separation}
\end{equation}
   At the same time, from \eqref{eq:stress-characteristic-coordinates}, we obtain the four positive endpoint Jacobians {$\partial_{X_j}\xi_j/i$} and {$\partial_{X_j}\bar\xi_j/(-i)$}, {$j=1,2$}, as {$\cosh(2\theta_1)/\cosh(2\theta_1-4\theta_2)$}. We substitute \eqref{eq:line-cell-half-period-separation} and these endpoint Jacobians into $S_A^{\mathrm{con},(0)}(t)$ in \eqref{eq:ee-holographic-candidates}. Using \eqref{eq:line-cell-initial-entropy} for $S_A(0)$, we obtain
\begin{equation}
\begin{aligned}
\frac{S_A(P/2)-S_A(0)}{c}
\approx{}&
\frac13\ln\Bigg[
\frac{\cosh(2\theta_1-4\theta_2)}
{\cosh(2\theta_1)}
\frac{
\sinh \left[
\frac{2L_{\mathrm{eff};1}}{q\beta}
\arctan(e^{2\theta_1-4\theta_2})
\right]
}{
\sinh \left[
\frac{2L_{\mathrm{eff};1}}{q\beta}
\arctan(e^{-2\theta_1})
\right]
}
\Bigg].
\end{aligned}
\label{eq:line-cell-half-period}
\end{equation}
For $\cosh(2\theta_2)=400$, $800$, $1600$, and $3200$ in panel~(b), the right-hand side evaluates to
approximately $0.00221610$, $0.000130522$, $0$, and $-0.0000081583$,
respectively. The entanglement entropy can therefore increase, remain constant, or decrease by the half period. In particular, when {$\theta_2=\theta_1$}, {$S_A(t)$} is constant, as we stated below \eqref{eq:line-cell-initial-entropy}.

\begingroup\emergencystretch=10em\relax
 We now return to Fig.~\ref{fig:amq-line-comparison}(a) and show why $S_A^{\mathrm{line}}(t)$ can decrease for an interval
centered on a joining point. For finite $\theta_1$ and $\theta_2$ in \eqref{eq:qM-H1} and \eqref{eq:torus-time-envelope} and
$q\geq2$, take $A=[3L/(4q),5L/(4q)]$ and the adjacent interval
$[L/(4q),3L/(4q)]$, as in Fig.~\ref{fig:amq-line-comparison}(a)
and~(b) for $q=4$. Reflection about the center of either interval
preserves both envelopes and interchanges the two characteristics
and the two endpoints. Thus the two differences $-i(\xi_1-\xi_2)$ and $i(\bar\xi_1-\bar\xi_2)$ coincide for
each interval. For $A$ their common value is
$\Delta x_\xi(t)=x_\xi(t,X_1)-x_\xi(t,X_2)$.
The intervals together span one spatial period $L/q$. Since
$\Phi_{\pm t}(x+L/q)=\Phi_{\pm t}(x)+L/q$, the values of {$-i(\xi_1-\xi_2)$} for the two intervals sum to {$L_{\mathrm{eff};1}/q$}, and the same holds for {$i(\bar\xi_1-\bar\xi_2)$}, by \eqref{eq:AMQ-optical-cell-period}.
Following the characteristics continuously on the real line, we obtain {$t_\xi(P,x)=L_{\mathrm{eff};1}/q$} from \eqref{eq:line-cell-shift} and \eqref{eq:AMQ-optical-cell-period}, and {$\partial_t t_\xi>0$} by \eqref{eq:line-characteristics}. Since both {$-i(\xi_1-\xi_2)$} and {$i(\bar\xi_1-\bar\xi_2)$} are positive for the adjacent interval, we have
throughout $P\leq t\leq2P$
\begin{equation}\label{eq:line-join-window}
 0<\Delta x_\xi(t)<\frac{L_{\mathrm{eff};1}}{q}
 <L_{\mathrm{eff};1}-\Delta x_\xi(t),\quad
 2t_\xi(t,X_j)\geq\frac{2L_{\mathrm{eff};1}}{q}.
\end{equation}
The connected contribution for $A$ therefore gives the unique minimum in
\eqref{eq:line-entropy}, with $S_A^{\mathrm{line}}=s_{\mathrm{th}}\Delta x_\xi(t)$.

Since $\Delta x_\xi=-i(\xi_1-\xi_2)$,
 we find from \eqref{eq:ee-general-flow}
\begin{equation}\label{eq:line-joining-rate}
 \frac{1}{s_{\mathrm{th}}}\partial_t S_A^{\mathrm{line}}
 =\frac{f_2(\Phi_t(X_1))}{f_1(\Phi_t(X_1))}
 -\frac{f_2(\Phi_t(X_2))}{f_1(\Phi_t(X_2))}.
\end{equation}
By periodicity and reflection, $u(X_1)=P+u(L/(4q))$ and
$u(X_2)=P-u(L/(4q))$, with $0<u(L/(4q))<P/2$. Both denominators in
\eqref{eq:stress-envelope-ratio} are positive. We bring the fractions in
\eqref{eq:line-joining-rate} to a common denominator. The sign of
the numerator is then the sign of $\sinh(2\theta_1-2\theta_2)$ times
the difference of the cosines. This difference equals
$-2\sin(2\pi t/P)\sin[2\pi u(L/(4q))/P]$. Hence
\begin{equation}\label{eq:line-joining-sign}
 \operatorname{sgn}\big(\partial_t S_A^{\mathrm{line}}\big)
 =\operatorname{sgn}\big[(\theta_2-\theta_1)\sin(2\pi t/P)\big].
\end{equation}
For $\theta_2<\theta_1$, $S_A^{\mathrm{line}}(t)$ decreases from $P$ to $3P/2$ and
increases from $3P/2$ to $2P$. For $\theta_2>\theta_1$ the trends
reverse, and for $\theta_2=\theta_1$, $S_A^{\mathrm{line}}(t)$ is constant. By periodicity, {$-i(\xi_1-\xi_2)$} and {$i(\bar\xi_1-\bar\xi_2)$} for the adjacent interval at {$P$} and {$3P/2$} are given by \eqref{eq:line-cell-initial-separation} and \eqref{eq:line-cell-half-period-separation}, respectively. Their derivation applies for any $q$ since the endpoints in $qx/L$ remain $1/4$ and $3/4$. Subtracting these two values from $L_{\mathrm{eff};1}/q$ gives the two extrema of $\Delta x_\xi(t)$ and hence
\begin{equation}\label{eq:line-joining-half-period}
 \frac{S_A^{\mathrm{line}}(3P/2)-S_A^{\mathrm{line}}(P)}{c}
 =\frac{2L_{\mathrm{eff};1}}{3q\beta}
 \left[\arctan(e^{-2\theta_1})-\arctan(e^{2\theta_1-4\theta_2})\right].
\end{equation}
 We find from \eqref{eq:line-join-window} that all six conditions in \eqref{eq:line-validity} hold throughout the window if $\min\{\Delta x_\xi(P),\Delta x_\xi(3P/2)\}\gg\beta$. For panel~(a), subtracting the upper bound \eqref{eq:line-cell-gap-bound} for the adjacent interval from {$L_{\mathrm{eff};1}/q$} gives a lower bound on {$\Delta x_\xi$} much larger than {$\beta$}. The sign in \eqref{eq:line-joining-sign} determines whether $S_A^{\mathrm{line}}(t)$ grows or decreases. 

  We now compare the changes in {$S_A$} and {$S_A^{\mathrm{line}}$} from {$P$} to {$3P/2$} in Fig.~\ref{fig:amq-line-comparison}(a). The {$k=0$} candidate also minimizes the holographic entanglement entropy before any expansion. Indeed, each factor {$\sinh(\pi\Delta x_\xi/\beta)$} in \eqref{eq:ee-holographic-candidates} is smaller than the magnitude of either complementary factor and smaller than either endpoint factor {$\cosh(2\pi t_\xi(t,X_j)/\beta)$}. To use \eqref{eq:ee-holographic-candidates} for {$S_A(t)$}, we also require the endpoint cutoffs {$F_+'(X_j)$} and {$F_-'(X_j)$} to be small compared with {$\beta$}. Since {$f_2(X_j)=1$}, we use \eqref{eq:crossing-chiral-map} and \eqref{eq:stress-envelope-ratio} to bound {$F_\pm'(X_j)\leq (L_{\mathrm{eff};1}/L_{\mathrm{eff};2})e^{2|\theta_1-\theta_2|}$}. For the parameters in panel~(a), this upper bound on the endpoint cutoffs is much smaller than {$\beta$}. We find from \eqref{eq:line-cell-shift} that the four endpoint Jacobians at these times equal those at {$0$} and {$P/2$}, respectively. Since {$f_1(X_j)=1$}, we have {$F_\pm'(X_j)=1$} at {$t=P$}. The two intervals share the endpoint {$3L/(4q)$}, and their other endpoints differ by {$L/q$}. Since {$F_\pm'(x)$} are periodic in {$x$} with period {$L/q$}, the result following \eqref{eq:line-cell-half-period-separation} gives {$F_\pm'(X_j)=\cosh(2\theta_1)/\cosh(2\theta_1-4\theta_2)$} at {$t=3P/2$}. At both times the {$k=0$} candidate gives the minimum. Using {$\ln\sinh z=z-\ln 2+\ln(1-e^{-2z})$} for {$z>0$} in \eqref{eq:ee-holographic-candidates}, we obtain 
\begin{equation}\tag{\theequation a}\label{eq:line-joining-full-change}
\begin{aligned}
\frac{S_A(3P/2)-S_A(P)}{c}
&=\frac{S_A^{\mathrm{line}}(3P/2)-S_A^{\mathrm{line}}(P)}{c}\\
&\quad-\frac{1}{3}\ln\frac{\cosh(2\theta_1)}{\cosh(2\theta_1-4\theta_2)}
+\frac{1}{3}\ln\frac{1-e^{-2\pi\Delta x_\xi(3P/2)/\beta}}{1-e^{-2\pi\Delta x_\xi(P)/\beta}}.
\end{aligned}
\end{equation}
 The last term is exponentially small in the regime of \eqref{eq:line-validity}. For {$0<\theta_2<\theta_1$}, the endpoint Jacobians are larger at {$3P/2$} than at {$P$}. The second term therefore adds to the decrease in \eqref{eq:line-joining-half-period}. For {$\theta_2>\theta_1>0$}, the Jacobians are smaller at {$3P/2$} and the second term adds to the increase. When {$\theta_1=\theta_2$}, all three terms vanish. For {$\theta_2\ne\theta_1$} in Fig.~\ref{fig:amq-line-comparison}(a), the second term accounts for most of the change in {$S_A$}. This explains why the oscillations are more pronounced in the solid curves.

 For comparison, consider the joining of two thermal half-lines. For the semi-infinite interval $[b,\infty)$ with $b>0$, the disconnected surface gives $s_{\mathrm{th}}t$ for $t>b$ in the scaling limit of Eq.~ (4.14) of \cite{Mezei:2019zyt}. In panel~(a) the connected branch determines the time dependence of $S_A^{\mathrm{line}}(t)$ throughout $P<t<2P$.

\endgroup
\begin{figure}[tb]
\centering
\includegraphics[width=\linewidth]{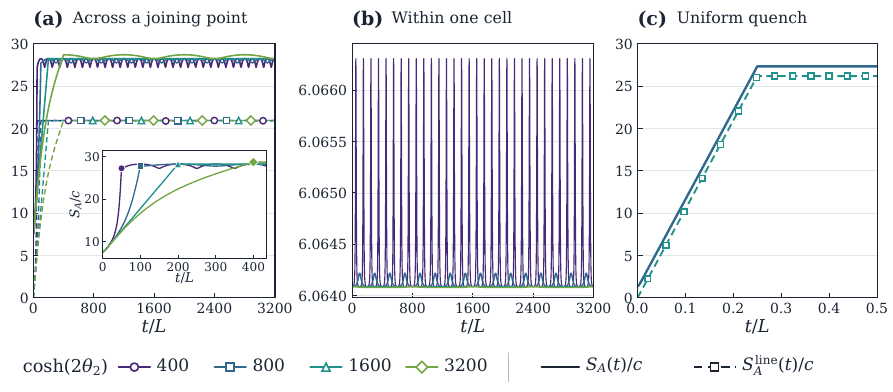}
\caption[Entanglement entropy and $S_A^{\mathrm{line}}(t)$ for a single interval]{
   The entanglement entropy $S_A(t)$ in \eqref{eq:ee-holographic-entropy} and the line tension estimate $S_A^{\mathrm{line}}(t)$ in \eqref{eq:line-entropy} for a single interval in the tensionless-brane geometry with vanishing boundary entropy. We divide both quantities by $c$ in the figure. In~(a) and~(b), we consider the time evolution in Sections~\ref{sec:entanglement-time-evolution} and~\ref{sec:comparison-local-joining} with $L=10^9$ in cutoff units, $q=4$, $\beta/L=20$, and $\cosh(2\theta_1)=1600$. In these panels, the colors denote $\cosh(2\theta_2)=400,800,1600,3200$ with $\theta_2\geq0$. In~(a), $A=[3L/16,5L/16]$ contains the joining point at $x=L/4$; solid and dashed curves show $S_A(t)$ and $S_A^{\mathrm{line}}(t)$, respectively. We put hollow markers on the dashed curves. Their shape differs for each value of $\theta_2$. The inset shows $S_A(t)$ at early times, with colored markers at the first time at which the candidate that gives the minimum in \eqref{eq:ee-holographic-entropy} changes. We obtain these times numerically by solving $S_A^{\mathrm{dis}}(t)=\min\{S_A^{\mathrm{con},(0)}(t),S_A^{\mathrm{con},(-1)}(t)\}$. In order of increasing $\cosh(2\theta_2)$, these times are $t/L\simeq49.96$, $99.96$, $199.96$, and $399.96$. In~(b), $A=[L/16,3L/16]$ lies within one cell, and only $S_A(t)$ is shown, with an enlarged vertical scale. At this scale the curves for $\cosh(2\theta_2)=1600$ and $3200$ nearly coincide. In~(c), we consider the uniform global quench ($\theta_1=\theta_2=0$) with $L=10^4$, $\beta/L=0.02$, and $A=[L/4,3L/4]$. The inequalities in the last line of \eqref{eq:line-validity} fail at early times. We also show the dashed curves there to display their difference from $S_A(t)$. In (c), $[S_A(t)-S_A^{\mathrm{line}}(t)]/c$ is approximately $1.38453$ at $t=0$ and $1.15348$ on the plateau, where $S_A/c\simeq27.33342$ and $S_A^{\mathrm{line}}/c\simeq26.17994$. The time ranges are $0\leq t/L\leq3200$ in (a) and (b), and $0\leq t/L\leq0.5$ in (c). Over the displayed time ranges, the UV cutoffs $\sqrt{\partial_{X_j}\xi_j \partial_{X_j}\bar\xi_j}$ at the endpoints in the uniformized coordinates $(\xi,\bar\xi)$ are small compared with $\beta$. As in Sections~\ref{sec:entanglement-time-evolution} and~\ref{sec:comparison-local-joining}, we let the coordinate $x$ run over the real line when we compute $\xi_j(t)$ and $\bar\xi_j(t)$.
In~(a), the change $[S_A^{\mathrm{line}}(3P/2)-S_A^{\mathrm{line}}(P)]/c$ is approximately $-0.0625$, $-0.0125$, $0$ and $0.003125$ in order of increasing $\cosh(2\theta_2)$. In the same order, the endpoint Jacobians contribute approximately $-0.924189$, $-0.462098$, $0$, and $0.462098$ to $[S_A(3P/2)-S_A(P)]/c$ in \eqref{eq:line-joining-full-change}. The corresponding changes in $S_A/c$ are $-0.986689$, $-0.474598$, $0$, and $0.465223$ to six decimal places. At $t=P$, all four pairs of curves have the same difference $[S_A(P)-S_A^{\mathrm{line}}(P)]/c\simeq7.29371$.
}
\label{fig:amq-line-comparison}
\end{figure}

\par\endgroup \section{Gravity Duals}\label{sec:gravity-duals}

For finite $\theta_1\neq\theta_2$, the energy density at the joining points and at the cell midpoints changes in opposite directions over each half of one period, as shown in Section~\ref{sec:stress-tensor}. In three-dimensional Einstein gravity with a negative cosmological constant, the one-point functions of $T$ and $\bar T$ determine the local bulk metric, which is called the Ba\~nados metric~\cite{1999AIPC..484..147B}. We use this metric to investigate how the black hole interior grows during the time evolution with $H_2$.

\subsection{Holographic Duals as Parameterized BTZ Black Holes}\label{sec:gravity-exterior}

In the coordinates $(\tau_\xi,x_\xi)$, the annulus associated with \eqref{eq:Initial-State} has the partition function $Z_{BB}$ of Section~\ref{sec:stress-tensor}. Doubling the annulus \eqref{eq:app-annulus-domain} gives a torus with the periods in \eqref{eq:app-double-periods}. We use the classical nonrotating BTZ saddle for this torus for $\beta\ll L_{\mathrm{eff};1}$. The two circles with boundary condition $B$ anchor a tensionless end-of-the-world brane $Q$ with vanishing extrinsic curvature~\cite{Takayanagi:2011zk}. The bulk dual of the annulus is the half of the Euclidean black hole bounded by $Q$. Upon Lorentzian continuation, the pure state $|\Psi_0\rangle$ is dual to the half of the two-sided BTZ black hole with one asymptotic boundary and the brane $Q$~\cite{Hartman:2013qma}. Near the Euclidean horizon, the angular coordinate $r_H\tau_\xi$ in the Euclidean continuation of \eqref{eq:gravity-exterior} has period $2\pi$ by regularity. Using the classical contribution to \eqref{eq:stress-onepoint-BB}, we obtain
\begin{equation}\label{eq:gravity-horizon-radius}
 \langle T(\xi)\rangle_{BB}=\langle\bar T(\bar\xi)\rangle_{BB}
 \approx\frac{c\pi^2}{6\beta^2}=\frac{c r_H^2}{24},
 \quad r_H=\frac{2\pi}{\beta}.
\end{equation}
Since the uniformized spatial coordinate $x_\xi$ has period $L_{\mathrm{eff};1}$, the proper horizon circumference is {$R_{\mathrm{AdS}}r_H L_{\mathrm{eff};1}$}.

The one-point functions $\langle T_u\rangle$ and $\langle\bar T_u\rangle$ in \eqref{eq:stress-optical-final} determine the Ba\~nados metric in Fefferman-Graham gauge~\cite{1999AIPC..484..147B,Roberts_2012},
\begin{equation}\label{eq:gravity-banados}
\frac{\dd s^2}{R_{\mathrm{AdS}}^2}=\frac{1}{z^2}\left\{\dd z^2+
 \left[\dd(u+t)+\frac{6z^2}{c}\langle\bar T_u\rangle\dd(u-t)\right]
 \left[\dd(u-t)+\frac{6z^2}{c}\langle T_u\rangle\dd(u+t)\right]\right\}.
\end{equation}
To express these components in terms of $t_\xi$ and $x_\xi$, we combine \eqref{eq:line-real-preparation-coordinates} and \eqref{eq:stress-characteristic-coordinates} with \eqref{eq:crossing-chiral-map}. We follow the two characteristics {$\Phi_{\pm t}(x)$} continuously from $x$ at $t=0$, without reducing their positions modulo $L$. We then find
\begin{equation}\label{eq:gravity-characteristics}
 x_\xi(t,x)\pm t_\xi(t,x)=F_\pm(x),\quad
 \partial_x(x_\xi\pm t_\xi)=F_\pm'(x)>0.
\end{equation}
Each combination $x_\xi\pm t_\xi$ depends only on $u\pm t$ since $u(\Phi_{\pm t}(x))=u(x)\pm t$. Applying \eqref{eq:stress-flow-pullback} with $x$ replaced by $u$, inserting \eqref{eq:gravity-horizon-radius}, and using the Schwarzian chain rule for the exponential, we obtain $\langle T_u\rangle$ and $\langle\bar T_u\rangle$ as
\begin{equation}\label{eq:gravity-bdata}
 \frac{6}{c}\langle T_u\rangle\approx-\frac12\{e^{r_H(x_\xi+t_\xi)},u\},\quad
 \frac{6}{c}\langle\bar T_u\rangle\approx-\frac12\{e^{r_H(x_\xi-t_\xi)},u\}.
\end{equation}
By \eqref{eq:stress-optical-final}, we relate these components to the one-point functions in the spatial coordinate $x$, including the anomaly term. Taking $z\to0$ in {$z^2\dd s^2/R_{\mathrm{AdS}}^2$} in \eqref{eq:gravity-banados} gives the flat boundary metric $\dd u^2-\dd t^2$. Since $\dd u=\dd x/f_2(x)$, the conformal factor {$z^2 f_2(x)^2/R_{\mathrm{AdS}}^2$} gives the boundary metric $\dd x^2-f_2(x)^2\dd t^2$~\cite{deBoer:2023lrd,Erdmenger2026}.

Alternatively, we can start with the BTZ exterior~\cite{Bai:2024azk},
\begin{equation}\label{eq:gravity-exterior}
\frac{\dd s^2}{R_{\mathrm{AdS}}^2}=\frac{\dd r^2}{r^2-r_H^2}-(r^2-r_H^2)\dd t_\xi^2
 +r^2\dd x_\xi^2,\quad r>r_H,\quad x_\xi\sim x_\xi+L_{\mathrm{eff};1},
\end{equation}
and substitute \eqref{eq:gravity-characteristics} at every $r$. Using \eqref{eq:line-characteristics}, we obtain the boundary metric from {$\dd s^2/(R_{\mathrm{AdS}}^2r^2)$} as $r\to\infty$,
\begin{equation}
 \dd x_\xi^2-\dd t_\xi^2=
 F_+'(x)F_-'(x)
 \left[\dd x^2-f_2(x)^2\dd t^2\right].
\end{equation}
The conformal factor {$1/[R_{\mathrm{AdS}}^2r^2F_+'(x)F_-'(x)]$} therefore gives the same boundary metric as in \eqref{eq:gravity-banados}. To relate \eqref{eq:gravity-banados} and \eqref{eq:gravity-exterior} at finite radius, we write both in Poincar\'e coordinates with the metric {$\dd s^2/R_{\mathrm{AdS}}^2=(\dd Z^2+\dd W_+\dd W_-)/Z^2$}. For the BTZ exterior \eqref{eq:gravity-exterior}, these coordinates are~\cite{Bai:2024azk}
\begin{equation}\label{eq:gravity-poincare-btz}
W_\pm=e^{r_H(x_\xi\pm t_\xi)}\sqrt{1-r_H^2/r^2},\quad
Z=\frac{r_H}{r}e^{r_Hx_\xi}.
\end{equation}
In particular, $Z^2+W_+W_-=e^{2r_Hx_\xi}$. Since $W_\pm>0$ for $r>r_H$, we obtain the inverse of \eqref{eq:gravity-poincare-btz} as
\begin{equation}\label{eq:gravity-poincare-btz-inverse}
r=\frac{r_H\sqrt{Z^2+W_+W_-}}{Z},\quad
x_\xi=\frac{\ln(Z^2+W_+W_-)}{2r_H},\quad
t_\xi=\frac{1}{2r_H}\ln\frac{W_+}{W_-}.
\end{equation}
Matching the $r\to\infty$ limit of \eqref{eq:gravity-poincare-btz} to the boundary at $z=0$ in \eqref{eq:gravity-banados} fixes $Z(0)=0$ and $W_\pm(0)=e^{r_H(x_\xi\pm t_\xi)}$. Primes on $W_\pm$ denote derivatives with respect to $u$ at fixed $t$. In Fefferman-Graham gauge, the Poincar\'e coordinates at $z>0$ are~\cite{Roberts_2012}
\begin{equation}\label{eq:gravity-develop}
 \begin{aligned}
 \frac{z\sqrt{W_+'(0)W_-'(0)}}{Z}
 &=1+\frac{z^2}{4}\frac{W_+''(0)W_-''(0)}{W_+'(0)W_-'(0)},\\
 \frac{W_\pm(z)-W_\pm(0)}{Z}
 &=-\frac{z}{2}\sqrt{\frac{W_\pm'(0)}{W_\mp'(0)}}
 \frac{W_\mp''(0)}{W_\mp'(0)}.
 \end{aligned}
\end{equation}
We substitute \eqref{eq:gravity-develop} into the Poincar\'e metric on the nonsingular coordinate patch connected to $z=0$ with $Z>0$. We then find that in {$\dd s^2/R_{\mathrm{AdS}}^2$} the coefficient of $\dd z^2$ is $1/z^2$ and that there are no terms proportional to $\dd z \dd u$ or $\dd z \dd t$. The coefficients of $[\dd(u+t)]^2$ and $[\dd(u-t)]^2$ are $-\{W_+(0),u\}/2$ and $-\{W_-(0),u\}/2$, respectively, which are the right-hand sides of \eqref{eq:gravity-bdata}. The coefficient of $\dd(u+t) \dd(u-t)$ is $\frac{1}{z^2}+\frac{z^2}{4}\{W_+(0),u\}\{W_-(0),u\}.$ These coefficients reproduce \eqref{eq:gravity-banados}.

Composing \eqref{eq:gravity-poincare-btz-inverse} with \eqref{eq:gravity-develop}, we obtain the change of coordinates from $(z,u,t)$ to $(r,x_\xi,t_\xi)$ at finite radius, in the region covered by both sets of coordinates. Near the asymptotic boundary $z\to0$, we find $[r\sqrt{F_+'(x)F_-'(x)}]^{-1}\sim zf_2(x)$, in agreement with the two conformal factors above. For example, for $\theta_2=\theta_1$, we have $x_\xi\pm t_\xi=u\pm t$ at the boundary, and the relation between $r$ and $z$ in this change of coordinates reduces to $r=1/z+r_H^2z/4$. Finally, we consider the identification $x\sim x+L$ of the spatial circle. Under $x\to x+L$, each of $x_\xi\pm t_\xi$ increases by $L_{\mathrm{eff};1}$. For both \eqref{eq:gravity-banados} and \eqref{eq:gravity-exterior}, we therefore identify the point $(W_+,W_-,Z)$ with the point $e^{r_HL_{\mathrm{eff};1}}(W_+,W_-,Z)$.

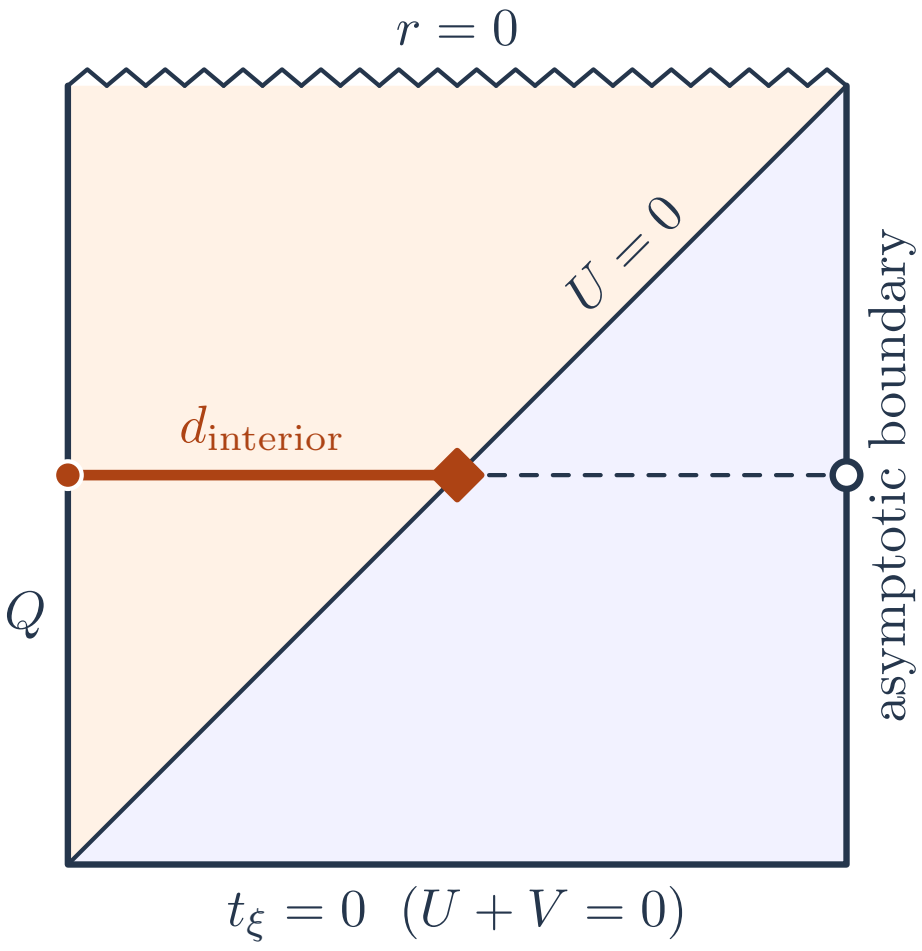
\begin{figure}[!tbp]
\centering
\input{Revision_Figures/mjq_penrose_quench.tex}
\caption{Penrose diagram of the Lorentzian part of the quench at fixed $x_\xi$. Time increases upward from the initial slice $U+V=0$. The left edge is the tensionless brane $Q$, the right edge is the asymptotic boundary, and the serrated edge is the future singularity. The future horizon $U=0$ runs from the bifurcation circle on $Q$ to the upper right corner. It separates the exterior (blue) from the interior (orange). The horizontal line is the geodesic in Section~\ref{sec:gravity-interior} with $\tau_{\mathrm P}=\pi/4$, where $\tau_{\mathrm P}$ is defined in \eqref{eq:gravity-normals}. Its endpoint on the asymptotic boundary (open circle) has $r_H t_\xi=\operatorname{arcsinh}(1)$. From this endpoint, the geodesic crosses the exterior along the dashed line and reaches the future horizon (diamond). The thick segment runs from the horizon to the endpoint on $Q$ (filled circle), where the geodesic meets $Q$ orthogonally. Its proper length is $d_{\mathrm{interior}}$ in \eqref{eq:gravity-length}.}
\label{fig:gravity-penrose}
\end{figure}

The coordinates $(r,t_\xi)$ in \eqref{eq:gravity-exterior} cover only the exterior $r>r_H$. To follow a geodesic through the horizon in Section~\ref{sec:gravity-interior}, we pass to the Kruskal coordinates given by $U=-e^{-r_H t_\xi}\sqrt{(r-r_H)/(r+r_H)}$ and $V=e^{r_H t_\xi}\sqrt{(r-r_H)/(r+r_H)}$. From their product $UV=-(r-r_H)/(r+r_H)$, we obtain $r/r_H=(1-UV)/(1+UV)$, and we can write \eqref{eq:gravity-exterior} as
\begin{equation}\label{eq:gravity-kruskal}
\frac{\dd s^2}{R_{\mathrm{AdS}}^2}=\frac{-4\dd U\dd V+r_H^2(1-UV)^2\dd x_\xi^2}{(1+UV)^2}.
\end{equation}
The right exterior $r>r_H$ corresponds to $U<0<V$ and $-1<UV<0$. The metric \eqref{eq:gravity-kruskal} is regular across $U=0$ and $V=0$ at $r=r_H$. Its extension gives the two-sided BTZ black hole, with asymptotic boundaries at $UV=-1$ and singularities at $UV=1$ ($r=0$). The metric \eqref{eq:gravity-kruskal} does not change under the exchange of $U$ and $V$. This exchange maps each point of the surface $U=V$ to itself and interchanges the two sides $V>U$ and $V<U$ of this surface. The surface $U=V$ is timelike and has vanishing extrinsic curvature. It is the tensionless brane $Q$ in the first paragraph. The gravity dual of $|\Psi_0\rangle$ in the first paragraph is the half $V\ge U$ of this black hole. It ends on $Q$ and contains the exterior $U<0<V$ and a single asymptotic boundary. In this half, the future horizon is $U=0$ with $V\ge0$, and the past horizon is $V=0$ with $U\le0$. They meet on $Q$ at $U=V=0$, which we call the bifurcation circle, as shown in Fig.~\ref{fig:gravity-penrose}. At $t=0$, we find from \eqref{eq:gravity-characteristics} $t_\xi=0$, so the initial slice is $U+V=0$. Figure~\ref{fig:gravity-penrose} shows the region $U+V\ge0$.

\subsection{Interior Growth and Flowery Horizon}\label{sec:gravity-interior}

We first consider the case $\theta_2=\theta_1$. Here, $u=x_\xi$ on the initial slice, so we find $x_\xi(t,x)=x_\xi(x)$ and $t_\xi(t,x)=t$ from \eqref{eq:gravity-characteristics}. As we found in Section~\ref{sec:stress-tensor}, the one-point functions of $T_u$ and $\bar T_u$ then do not depend on $t$ or $u$ and equal the constant value in \eqref{eq:stress-onepoint-BB}. For $\theta_2=\theta_1\neq0$, the one-point functions in \eqref{eq:stress-original-lapse} do not depend on $t$ but vary with $x$. For $\theta_1=\theta_2=0$, we obtain the uniform global quench, and the condition {$\beta\ll L_{\mathrm{eff};1}$} in Section~\ref{sec:gravity-exterior} becomes $\beta\ll L$. To see how the constant value in \eqref{eq:stress-onepoint-BB} determines the growth of the black hole interior, we consider a spacelike geodesic from the point $(t,x)$ on the asymptotic boundary to $Q$. We take the coordinate $x_\xi$ in \eqref{eq:gravity-kruskal} to be constant along this geodesic. We do not fix the endpoint of the geodesic on $Q$. As we show in Appendix~\ref{app:gravity-interior-length}, the geodesic then meets $Q$ orthogonally~\cite{Hartman:2013qma}. To measure the growth of the black hole interior, we use the proper length of the part of this geodesic between the future horizon and $Q$. This part is the thick segment in Fig.~\ref{fig:gravity-penrose}, and we denote its proper length by $d_{\mathrm{interior}}(t,x)$. To locate the point at which this geodesic crosses the future horizon and its endpoint on $Q$, we introduce the coordinates {$\tau_{\mathrm P}$} and {$\sigma_{\mathrm P}$} of the Penrose diagram in Fig.~\ref{fig:gravity-penrose} as
\begin{equation}\label{eq:gravity-normals}
 \tau_{\mathrm P}=\arctan V+\arctan U,\quad
 \sigma_{\mathrm P}=\arctan V-\arctan U.
\end{equation}

Substituting \eqref{eq:gravity-normals} into \eqref{eq:gravity-kruskal} and into $r/r_H=(1-UV)/(1+UV)$ in Section~\ref{sec:gravity-exterior}, we obtain
\begin{equation}\label{eq:gravity-normal-metric}
\frac{\dd s^2}{R_{\mathrm{AdS}}^2}=\frac{(-\dd\tau_{\mathrm P}^2+\dd\sigma_{\mathrm P}^2)
 +r_H^2\cos^2\tau_{\mathrm P} \dd x_\xi^2}{\cos^2\sigma_{\mathrm P}},
 \quad \frac{r}{r_H}=\frac{\cos\tau_{\mathrm P}}{\cos\sigma_{\mathrm P}},
\end{equation}
 where the asymptotic boundary lies at $\sigma_{\mathrm P}=\pi/2$ as $r\to\infty$. Similarly, the singularities, where $r=0$, are at $\tau_{\mathrm P}=\pm\pi/2$. The brane $Q$, where $U=V$, is at $\sigma_{\mathrm P}=0$. In the half {$V\ge U$}, we thus have $0\le\sigma_{\mathrm P}<\pi/2$ and $-\pi/2<\tau_{\mathrm P}<\pi/2$. Since $\arctan$ is odd, we find {$\tau_{\mathrm P}=\arctan V-\arctan(-U)$} from \eqref{eq:gravity-normals}. Since {$\arctan x$} increases with $x$, the region $U+V\ge0$ shown in Fig.~\ref{fig:gravity-penrose} is thus $\tau_{\mathrm P}\ge0$. Since the metric in \eqref{eq:gravity-normal-metric} is diagonal, a curve with fixed $\tau_{\mathrm P}$ and $x_\xi$ meets $Q$ orthogonally. It is a geodesic because, in addition, $g_{\sigma_{\mathrm P}\sigma_{\mathrm P}}$ depends only on $\sigma_{\mathrm P}$. Since a geodesic is determined by a point on it and its tangent vector at that point, every geodesic that meets $Q$ orthogonally is a curve of this kind. The geodesic from $(t,x)$ is thus the curve of this kind that ends at $(t,x)$. At $(t,x)$, $r\to\infty$ and $t_\xi$ takes the value $t_\xi(t,x)$ in \eqref{eq:gravity-characteristics}, so that the Kruskal coordinates in Section~\ref{sec:gravity-exterior} are $U=-e^{-r_Ht_\xi}$ and $V=e^{r_Ht_\xi}$. We then find $\tan\tau_{\mathrm P}=\sinh(r_Ht_\xi)$ from \eqref{eq:gravity-normals}. For $t\ge0$, we have $\Phi_{-t}(x)\le x\le\Phi_t(x)$ since $f_2>0$. Since $x_\xi(x)$ in \eqref{eq:preparation-real-coordinates} increases with $x$, we then find $t_\xi(t,x)\ge0$ from \eqref{eq:crossing-chiral-map} and \eqref{eq:gravity-characteristics}, and thus {$\tau_{\mathrm P}\ge0$}. The geodesic then crosses the future horizon $U=0$, which is $\sigma_{\mathrm P}=\tau_{\mathrm P}$ by \eqref{eq:gravity-normals}. From \eqref{eq:gravity-normal-metric} and {$\tan\tau_{\mathrm P}=\sinh(r_Ht_\xi)$}, we obtain $d_{\mathrm{interior}}$ and the value $r_Q$ of $r$ at the endpoint on $Q$ as
\begin{equation}\label{eq:gravity-length}
\frac{d_{\mathrm{interior}}(t,x)}{R_{\mathrm{AdS}}}
 =\int_0^{\tau_{\mathrm P}}\frac{\dd\sigma_{\mathrm P}}{\cos\sigma_{\mathrm P}}
 =\operatorname{arcsinh}(\tan\tau_{\mathrm P})=r_H t_\xi(t,x),\quad
r_Q=\frac{r_H}{\cosh(d_{\mathrm{interior}}/R_{\mathrm{AdS}})}.
\end{equation}
In Appendix~\ref{app:gravity-interior-length}, we derive the same $d_{\mathrm{interior}}$ in another way. There, we apply the doubling trick to join the geodesic to its image at $Q$ under the exchange of $U$ and $V$. The joined geodesic crosses $U=0$ and $V=0$, and $d_{\mathrm{interior}}$ is half of the proper length between these two points. We have not used $\theta_2=\theta_1$ in deriving \eqref{eq:gravity-length}, so that \eqref{eq:gravity-length} also holds for $\theta_2\neq\theta_1$. For $\theta_2=\theta_1$, where $t_\xi(t,x)=t$, we find {$d_{\mathrm{interior}}(t,x)=R_{\mathrm{AdS}}r_Ht$} from \eqref{eq:gravity-length} at every $x$. We find that the slope of this linear growth is {$\partial_t d_{\mathrm{interior}}=R_{\mathrm{AdS}}r_H=2\pi R_{\mathrm{AdS}}/\beta\approx R_{\mathrm{AdS}}\sqrt{24\langle T(\xi)\rangle_{BB}/c}$} from \eqref{eq:gravity-horizon-radius}. The constant value of the stress tensor in $(\xi,\bar{\xi})$ coordinates in \eqref{eq:stress-onepoint-BB} thus determines the slope. In particular, for the uniform global quench, we obtain $\varepsilon=\langle T(\xi)\rangle_{BB}/\pi$ from \eqref{eq:stress-original-lapse} and \eqref{eq:stress-energy-density}, so that this energy density determines the slope.

 We next consider the case $\theta_2\neq\theta_1$. To see how $d_{\mathrm{interior}}(t,x)$ grows, we differentiate \eqref{eq:gravity-length} with respect to $t$. We have $2t_\xi(t,x)=x_\xi(\Phi_t(x))-x_\xi(\Phi_{-t}(x))$ from \eqref{eq:crossing-chiral-map} and \eqref{eq:gravity-characteristics}. Differentiating {$u(\Phi_{\pm t}(x))=u(x)\pm t$} in Section~\ref{sec:stress-tensor} with respect to $t$ and $x$, we find {$\partial_t\Phi_{\pm t}(x)=\pm f_2(\Phi_{\pm t}(x))$} and {$\partial_x\Phi_{\pm t}(x)=f_2(\Phi_{\pm t}(x))/f_2(x)$}. By the chain rule, these give {$\partial_t[x_\xi(\Phi_{\pm t}(x))]=\pm f_2(x) \partial_x[x_\xi(\Phi_{\pm t}(x))]$}. With {$x_\xi(\Phi_{\pm t}(x))=F_\pm(x)=x_\xi\pm t_\xi$} in \eqref{eq:crossing-chiral-map} and \eqref{eq:gravity-characteristics}, we therefore obtain the growth rate $\partial_td_{\mathrm{interior}}$ as
\begin{equation}\label{eq:gravity-growth-rate}
\partial_t d_{\mathrm{interior}}(t,x)=\frac{R_{\mathrm{AdS}} r_H f_2(x)}{2}
 \big[F_+'(x)+F_-'(x)\big].
\end{equation}
We now write the growth rate in terms of the one-point functions in \eqref{eq:stress-original-lapse}. We see from \eqref{eq:crossing-chiral-map} and \eqref{eq:gravity-characteristics} that the factors squared in \eqref{eq:stress-original-lapse} are $\partial_x(x_\xi+t_\xi)$ and $\partial_x(x_\xi-t_\xi)$, respectively. Since $F_\pm'>0$, we take the positive square roots when solving \eqref{eq:stress-original-lapse} for $F_\pm'$. Since $t_\xi(0,x)=0$ by \eqref{eq:gravity-characteristics}, we find $d_{\mathrm{interior}}(0,x)=0$ from \eqref{eq:gravity-length}. Substituting the square roots into \eqref{eq:gravity-growth-rate}, using \eqref{eq:gravity-horizon-radius}, and integrating over $t$ from $0$, we obtain
\begin{equation}\label{eq:gravity-length-stress}
\begin{aligned}
d_{\mathrm{interior}}(t,x)
 &\approx\frac{R_{\mathrm{AdS}} f_2(x)}{\sqrt{1+(\beta q/L_{\mathrm{eff};1})^2}}
 \int_0^t\dd t'\Bigg[
 \sqrt{\frac6c\langle T(t',x)\rangle+\frac{\pi^2q^2}{L^2}}
 \\ 
 &\hspace{125pt}+\sqrt{\frac6c\langle\bar T(t',x)\rangle+\frac{\pi^2q^2}{L^2}}
 \Bigg],
 \end{aligned}
\end{equation}
 where the two square roots depend separately on the two chiral one-point functions of stress-tensor. 

We now address the question raised at the beginning of Section~\ref{sec:gravity-duals}, namely, how the periodic redistribution of energy appears in the black hole interior. There, this redistribution refers to the changes with $t$ of the energy density $\varepsilon(t,x)$ in \eqref{eq:stress-energy-density} at the joining points $x_m=mL/q$ and at the midpoints $(x_m+x_{m+1})/2$ of the cells. We therefore compare the growth rate with $\varepsilon(t,x)$ at these points. As we found from \eqref{eq:stress-original-lapse} and \eqref{eq:stress-envelope-ratio}, {$\langle T\rangle=\langle\bar T\rangle$} at these points. From \eqref{eq:stress-energy-density}, we thus have {$\langle T\rangle=\langle\bar T\rangle=\pi\varepsilon(t,x)$} there. The two square roots in \eqref{eq:gravity-length-stress} therefore coincide, so the local energy density determines the growth rate there for the given Hamiltonian and initial state. To see how the growth rate changes with $t$ at these points, we divide the growth rate in \eqref{eq:gravity-growth-rate} by its value at $t=0$. Using \eqref{eq:stress-original-lapse} and \eqref{eq:stress-envelope-ratio}, we then obtain
\begin{equation}\label{eq:gravity-symmetric}
 \begin{aligned}
 \frac{\partial_t d_{\mathrm{interior}}(t,x)}{\partial_t d_{\mathrm{interior}}(0,x)}
 &=\sqrt{\frac{\varepsilon(t,x)+c\pi q^2/(6L^2)}{\varepsilon(0,x)+c\pi q^2/(6L^2)}}\\
 &=\begin{cases}
 [\cos^2(\pi t/P)+e^{4(\theta_1-\theta_2)}\sin^2(\pi t/P)]^{-1},&x=x_m,\\
 [\cos^2(\pi t/P)+e^{4(\theta_2-\theta_1)}\sin^2(\pi t/P)]^{-1},&x=\frac{x_m+x_{m+1}}{2},
 \end{cases}
 \end{aligned}
\end{equation}
 where $P=L_{\mathrm{eff};2}/q$ is the period in $t$ of the one-point functions in \eqref{eq:stress-original-lapse}, as we found in Section~\ref{sec:stress-tensor}. Here, the shift $c\pi q^2/(6L^2)$ in the first line of \eqref{eq:gravity-symmetric} comes from the last term $-c\pi^2q^2/(6L^2)$ in \eqref{eq:stress-original-lapse}. As we found in Section~\ref{sec:stress-tensor}, the coefficient of the squared factors in \eqref{eq:stress-original-lapse} is positive. The argument of the square root in \eqref{eq:gravity-symmetric} is thus positive even when $\varepsilon(t,x)$ is negative, as it is at the midpoint $x=L/8$ in Fig.~\ref{fig:amq-stress-time}(b). We call a decrease of $\varepsilon(t,x)$ with $t$ at fixed $x$ local cooling, and an increase local heating. As we found in Section~\ref{sec:stress-tensor}, for $\theta_1>\theta_2$, the joining points cool locally and the midpoints heat locally over $0<t<P/2$. We find that the growth rate then decreases with $t$ at the joining points and increases with $t$ at the midpoints. For $\theta_2>\theta_1$, the joining points heat locally and the midpoints cool locally over the same time interval. The second line of \eqref{eq:gravity-symmetric} depends on $t$ only through {$\cos^2(\pi t/P)$} and {$\sin^2(\pi t/P)$}, which do not change when we replace $t$ by $P-t$. From the first line of \eqref{eq:gravity-symmetric}, we thus have $\varepsilon(P-t,x)=\varepsilon(t,x)$ at these points. Hence, in both cases, if one of these points cools locally over $0<t<P/2$, it heats locally over $P/2<t<P$, and vice versa. This local heating and cooling redistributes energy on the circle while {$\langle H_2\rangle$} is conserved. We see from the first line of \eqref{eq:gravity-symmetric} that this redistribution appears in the black hole interior as follows. At the joining points and the midpoints, the growth rate decreases with $t$ during local cooling and increases with $t$ during local heating. Even during local cooling, $d_{\mathrm{interior}}(t,x)$ increases with $t$ because both square roots in \eqref{eq:gravity-length-stress} are positive. At $t=P/2$, the ratio in \eqref{eq:gravity-symmetric} is $e^{4(\theta_2-\theta_1)}$ at the joining points and $e^{4(\theta_1-\theta_2)}$ at the midpoints. From the first line of \eqref{eq:gravity-symmetric}, the squares of these values are the ratios in \eqref{eq:stress-half-period-ratio}.     

We next consider whether the growth rate and $d_{\mathrm{interior}}(t,x)$ are periodic in $t$, as the redistribution of energy is. At every $x$, the growth rate is a periodic function of $t$ with period $P$, since the one-point functions in \eqref{eq:gravity-length-stress} are. In contrast, $d_{\mathrm{interior}}(t,x)$ is not periodic in $t$, since it is the integral of the positive growth rate in \eqref{eq:gravity-length-stress}. Increasing $t$ by $P$ shifts $x_\xi\pm t_\xi$ by $\pm L_{\mathrm{eff};1}/q$ according to \eqref{eq:AMQ-optical-cell-period}, \eqref{eq:line-cell-shift} and \eqref{eq:gravity-characteristics}, such that {$d_{\mathrm{interior}}(t+P,x)-d_{\mathrm{interior}}(t,x)=R_{\mathrm{AdS}}r_HL_{\mathrm{eff};1}/q$}.

To compare the growth of the black hole interior with the future horizon, we introduce a radial coordinate $R$ in place of $r$ in \eqref{eq:gravity-exterior}. In Section~\ref{sec:gravity-exterior}, we obtained the boundary metric {$\dd x^2-f_2(x)^2\dd t^2$} from \eqref{eq:gravity-exterior} with the factor $1/[R_{\mathrm{AdS}}^2r^2F_+'(x)F_-'(x)]$ instead of $1/(R_{\mathrm{AdS}}^2r^2)$. We define $R$ so that this factor is $1/(R_{\mathrm{AdS}}^2R^2)$, that is, $R=r\sqrt{F_+'(x)F_-'(x)}$. At every point of the geodesic from the point $(t,x)$ on the asymptotic boundary to $Q$ in the first paragraph, we use the value of the square root at $(t,x)$. We denote by $R_H(t,x)$ and $R_Q(t,x)$ the values of $R$ at the point at which this geodesic crosses the future horizon and at its endpoint on $Q$, respectively. On the future horizon, $r=r_H$, and at the endpoint on $Q$, $r=r_Q$ in \eqref{eq:gravity-length}. Using the expressions for {$F_\pm'(x)=\partial_x(x_\xi\pm t_\xi)$} obtained from \eqref{eq:stress-original-lapse} and \eqref{eq:gravity-horizon-radius} in the derivation of \eqref{eq:gravity-length-stress}, we then obtain $R_H$ and $R_Q$ as
\begin{equation}\label{eq:gravity-radii}
\begin{aligned}
R_H&=r_H\sqrt{F_+'(x)F_-'(x)}\\
 &\approx\frac{2}{\sqrt{1+(\beta q/L_{\mathrm{eff};1})^2}}
 \left[\left(\frac{6}{c}\langle T\rangle+\frac{\pi^2q^2}{L^2}\right)
    \left(\frac{6}{c}\langle\bar T\rangle+\frac{\pi^2q^2}{L^2}\right)\right]^{1/4},
 \\ R_Q&=\frac{R_H}{\cosh(d_{\mathrm{interior}}/R_{\mathrm{AdS}})}.
 \end{aligned}
\end{equation}

We now compare the growth rate in \eqref{eq:gravity-growth-rate} with $R_H$. We relate $d_{\mathrm{interior}}$ and $R_H$ to the entanglement cost in \eqref{eq:gravity-directional-cost}. The characteristic equations derived from \eqref{eq:line-characteristics} and \eqref{eq:gravity-characteristics}, {$\partial_t F_\pm=\pm f_2 F_\pm'$}, and $2t_\xi=F_+-F_-$ give {$(\partial_t\pm f_2\partial_x)t_\xi=f_2F_\pm'$}. Using \eqref{eq:gravity-length} and $r_H/s_{\mathrm{th}}=6/c$, we find
\begin{equation}\label{eq:gravity-directional-growth}
(\partial_t\pm f_2(x)\partial_x)d_{\mathrm{interior}}(t,x)
 =\frac{6R_{\mathrm{AdS}}}{c}\mathcal T_\pm(t,x).
\end{equation}
Taking the sum and product of these equations and using
\eqref{eq:gravity-radii}, we obtain
\begin{equation}\label{eq:gravity-cost-means}
\begin{aligned}
 \partial_t d_{\mathrm{interior}}
 &=\frac{6R_{\mathrm{AdS}}}{c}\frac{\mathcal T_++\mathcal T_-}{2},\\
 R_{\mathrm{AdS}}f_2(x)R_H&=\frac{6R_{\mathrm{AdS}}}{c}\sqrt{\mathcal T_+\mathcal T_-}
 =\sqrt{(\partial_t d_{\mathrm{interior}})^2-
 f_2(x)^2(\partial_x d_{\mathrm{interior}})^2}.
\end{aligned}
\end{equation}
Thus {$\partial_t d_{\mathrm{interior}}$} and {$R_{\mathrm{AdS}} f_2 R_H$} are {$6R_{\mathrm{AdS}}/c$} times the arithmetic and geometric means of {$\mathcal T_+$} and {$\mathcal T_-$}, respectively.

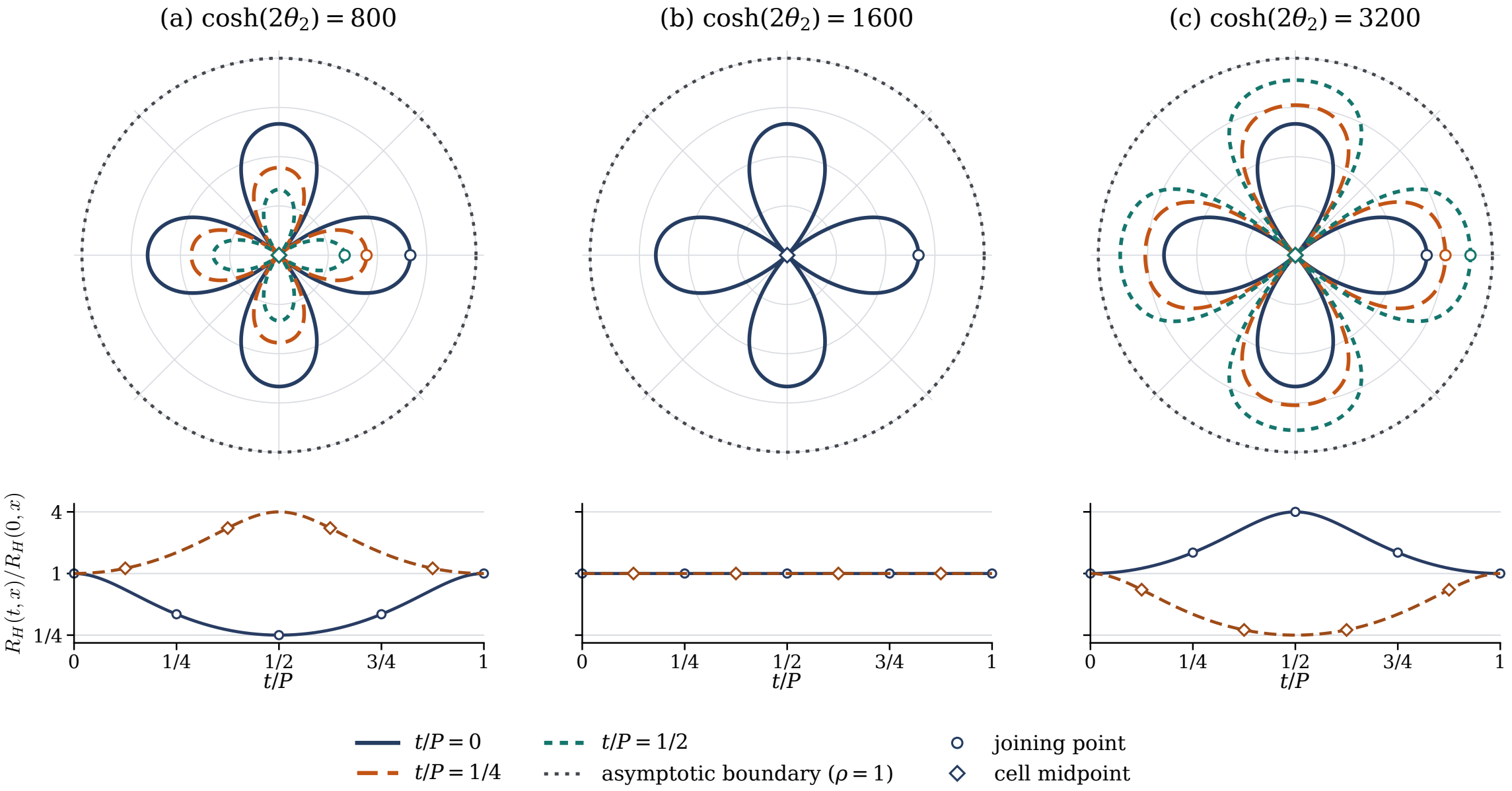
\begin{figure}[!tbp]
\centering
\input{Revision_Figures/mjq_horizon_axes.tex}
\caption[Flowery horizon]{ Flowery horizon for $q=4$, $L=10^9$,
$\beta/L=20$, $\cosh(2\theta_1)=1600$, and positive $\theta_2$ with
$\cosh(2\theta_2)=800,1600,3200$ in (a), (b), and (c). The upper panels
show the profiles at $t/P=0,1/4,1/2$ as functions of the polar angle $2\pi x_\xi(t,x)/L_{\mathrm{eff};1}$.
We measure the angle counterclockwise from the positive horizontal axis, which corresponds to $x=0$. At a fixed angle, different curves can represent different values of the spatial coordinate $x$. The compact radial coordinate is $\rho=R/[R+r_H\cosh^2(2\theta_1)]$.
The inner rings mark $\rho=1/4,1/2,3/4$, and the dotted circle at
$\rho=1$ marks the asymptotic boundary $R=\infty$. The three profiles
coincide in (b). The circle and diamond mark the joining point $x_0$ and
the cell midpoint $\frac{x_0+x_1}{2}$, respectively. At the cell midpoint, $0<R_H\ll r_H\cosh^2(2\theta_1)$, so the diamonds appear to lie at the origin. The lower panels show $R_H(t,x)/R_H(0,x)$ over one period and share the same logarithmic vertical scale. At these two
points, the same curves give {$\partial_t d_{\mathrm{interior}}$} relative to its initial value.}
\label{fig:gravity-flowery-horizon}
\end{figure}

\begingroup\setlength{\emergencystretch}{5em} Applying the inequality between the arithmetic and geometric means to the two positive quantities {$\mathcal T_+$} and {$\mathcal T_-$} in \eqref{eq:gravity-cost-means}, we obtain {$\partial_t d_{\mathrm{interior}}(t,x)\ge R_{\mathrm{AdS}}f_2(x)R_H(t,x)$}. Equality holds if and only if $\mathcal T_+=\mathcal T_-$, which is equivalent to $\langle T\rangle=\langle\bar T\rangle$ by \eqref{eq:gravity-cost-stress}. As we found from \eqref{eq:stress-original-lapse} and \eqref{eq:stress-envelope-ratio}, this is the case at the joining points and the midpoints. At these points, the ratio in \eqref{eq:gravity-symmetric} thus equals $R_H(t,x)/R_H(0,x)$. The lower panels of Fig.~\ref{fig:gravity-flowery-horizon} show $R_H(t,x)/R_H(0,x)$ at the joining point $x=0$ and the midpoint $x=L/(2q)$, and they therefore also give the ratio in \eqref{eq:gravity-symmetric}. In the upper panels of Fig.~\ref{fig:gravity-flowery-horizon}, we show $R_H(t,x)$ at fixed $t$ in polar coordinates with the polar angle {$2\pi x_\xi(t,x)/L_{\mathrm{eff};1}$}. This angle increases with $x$ at fixed $t$ by \eqref{eq:gravity-characteristics}. The curves in the upper panels thus give the values of $R$ on a closed curve on the future horizon $U=0$. This closed curve consists of the points at which the geodesics from the points $(t,x)$ at fixed $t$ cross the future horizon. Since $f_1$ and $f_2$ have period $L/q$ and hence $\Phi_{\pm t}(x+L/q)=\Phi_{\pm t}(x)+L/q$, this translation leaves $R_H$ unchanged and advances the polar angle by $2\pi/q$, as follows from \eqref{eq:AMQ-optical-cell-period}, \eqref{eq:gravity-characteristics} and \eqref{eq:gravity-radii}. Each curve in the upper panels thus repeats the same shape $q$ times around the center, like a flower with $q$ petals. Following~\cite{Das:2024lra}, we call the future horizon drawn in this way a flowery horizon. Since $\dd U=0$ along this closed curve, we find {$\dd s^2=R_{\mathrm{AdS}}^2r_H^2\dd x_\xi^2$} from \eqref{eq:gravity-kruskal}. Under $x\to x+L$, $x_\xi(t,x)$ increases by $L_{\mathrm{eff};1}$, as we found in Section~\ref{sec:gravity-exterior}. The proper length of this closed curve is thus {$R_{\mathrm{AdS}}r_HL_{\mathrm{eff};1}$} at every $t$. For $\theta_2=\theta_1$, where $f_2=f_1$, we find $F_\pm'(x)=1/f_1(x)$ from \eqref{eq:gravity-characteristics}, so that $R_H=r_H/f_1(x)$ does not depend on $t$. For the uniform global quench ($\theta_1=\theta_2=0$), where $f_1=1$, we have $R_H=r_H$ at every $x$, so that the future horizon drawn in this way is a circle. We can separate the growth of the interior geodesic length from the periodic change of the horizon profile by comparing $R_Q$ with $R_H$. Their ratio in \eqref{eq:gravity-radii} cancels the common radial rescaling. The ratio $R_Q/R_H$ decreases as $d_{\mathrm{interior}}$ increases, irrespective of the time dependence of $R_H$. At $t=0$ the endpoint on $Q$ lies on the bifurcation circle, so $R_Q=R_H$. At fixed $x$, $R_H$ repeats after $P$, while $R_Q$ is multiplied by {$\cosh[d_{\mathrm{interior}}(t,x)/R_{\mathrm{AdS}}]/\cosh[d_{\mathrm{interior}}(t,x)/R_{\mathrm{AdS}}+r_HL_{\mathrm{eff};1}/q]$} when $t$ increases by $P$. Within each time interval of length $P$, $R_Q$ increases with $t$ precisely when {$R_{\mathrm{AdS}}\partial_t\ln R_H>\tanh(d_{\mathrm{interior}}/R_{\mathrm{AdS}}) \partial_t d_{\mathrm{interior}}$}, by \eqref{eq:gravity-radii}. At the two marked points the ratio in \eqref{eq:gravity-symmetric} does not change when we replace $t$ by $P-t$. At each of these points, we therefore find that $d_{\mathrm{interior}}$ increases from $t=0$ to $t=P/2$ by half of its increase over one period, even though the two rates have opposite trends for $\theta_2\neq\theta_1$. For the parameters of Fig.~\ref{fig:gravity-flowery-horizon}, which obey \eqref{eq:AMQ-controlled-window}, {$d_{\mathrm{interior}}(P/2,x)=R_{\mathrm{AdS}}r_HL_{\mathrm{eff};1}/(2q)=20\pi R_{\mathrm{AdS}}$} at both points. There, we find that the ratio of $R_Q(P/2,x)$ to $R_Q(0,x)$ is $1/\cosh(20\pi)$ times the ratio of $R_H(P/2,x)$ to $R_H(0,x)$.
\par\endgroup

At fixed $x$, we integrate the first equation in \eqref{eq:gravity-cost-means} with $d_{\mathrm{interior}}(0,x)=0$. For $t\ge0$, this gives
\begin{equation}\label{eq:gravity-fixed-cut}
d_{\mathrm{interior}}(t,x)=\frac{3R_{\mathrm{AdS}}}{c}\int_0^t\dd t' 
 \big[\mathcal T_+(t',x)+\mathcal T_-(t',x)\big].
\end{equation}

For $\theta_1=\theta_2$, $F_\pm'=1/f_2(x)$, so {$\mathcal T_+=\mathcal T_-=s_{\mathrm{th}}$} and we recover $d_{\mathrm{interior}}={}$$R_{\mathrm{AdS}}$$r_Ht$. To relate the disconnected contribution in \eqref{eq:line-entropy} to interior growth, we extend \eqref{eq:gravity-fixed-cut} to a curve with varying $x$. Along a future-directed causal curve with {$v=\dd x/\dd t$} and {$|v|\leq f_2(x)$}, the absolute values in \eqref{eq:line-lab-stress} reduce to {$[f_2(x)+v]\dd t$} and {$[f_2(x)-v]\dd t$}, respectively. Using \eqref{eq:gravity-directional-growth}, we obtain
\begin{equation}\label{eq:gravity-causal-cost}
\begin{aligned}
 \frac{6R_{\mathrm{AdS}}}{c}\frac{\dd S_{\mathrm{line}}}{\dd t}
 &=\frac{3R_{\mathrm{AdS}}}{c}\left[\left(1+\frac{v}{f_2(x)}\right)\mathcal T_+(t,x)
 +\left(1-\frac{v}{f_2(x)}\right)\mathcal T_-(t,x)\right]\\
 &=(\partial_t+v\partial_x)d_{\mathrm{interior}}(t,x).
\end{aligned}
\end{equation}
The right-hand side is a total derivative along the curve $\gamma$. Since $d_{\mathrm{interior}}$ vanishes initially, every such curve from the initial slice to $(t,x)$ gives {$S_{\mathrm{line}}[\gamma]=c d_{\mathrm{interior}}(t,x)/(6R_{\mathrm{AdS}})$}. In particular, a curve at fixed $x$ and one at fixed $x_\xi$ give the same value for a given endpoint even when they follow different paths. Indeed, at fixed $x_\xi$ we have $v=-f_2(x)(F_+'-F_-')/(F_+'+F_-')$ by the characteristic equations \eqref{eq:line-characteristics} together with \eqref{eq:gravity-characteristics}, so $|v|<f_2(x)$ since $F_\pm'>0$. In the bulk, each geodesic normal to $Q$ has constant $x_\xi$, whereas geodesics anchored at the same $x$ at different times can have different $x_\xi$.
For the two endpoints $X_1$ and $X_2$, the sum $\frac{c}{6R_{\mathrm{AdS}}}\sum_{j=1}^{2}d_{\mathrm{interior}}(t,X_j)$ gives the disconnected contribution in \eqref{eq:line-entropy}.

To interpret the two connected contributions in \eqref{eq:line-entropy}, we
fix $t$ and consider the geodesic anchored at $(t,x)$ and normal to $Q$. This geodesic intersects the future horizon $U=0$ at the uniformized spatial coordinate $x_\xi(t,x)$, as shown in \eqref{eq:app-interior-crossings}. The intersection points for {$x\in A$} and {$x\in\overline A$} form two complementary portions of a spatial cross section of the horizon. We denote their proper lengths by {$\mathcal L_H(A)$} and {$\mathcal L_H(\overline A)$}, respectively. Along the horizon $\dd U=0$, so we find {$\dd s=R_{\mathrm{AdS}}r_H\dd x_\xi$} from \eqref{eq:gravity-kruskal} in the direction of increasing $x$. Since
$2x_\xi=F_++F_-$, we use \eqref{eq:gravity-growth-rate} and \eqref{eq:gravity-cost-means} to obtain
\begin{equation}\label{eq:gravity-horizon-arc}
\begin{aligned}
 \frac{\dd s}{\dd x}&=R_{\mathrm{AdS}}r_H\partial_x x_\xi
 =\frac{\partial_t d_{\mathrm{interior}}}{f_2(x)}
 =\frac{3R_{\mathrm{AdS}}}{c f_2(x)}\big(\mathcal T_++\mathcal T_-\big),\\
 \mathcal L_H(A)&=R_{\mathrm{AdS}}r_H[x_\xi(t,X_1)-x_\xi(t,X_2)],\\
 \mathcal L_H(\overline A)&=R_{\mathrm{AdS}}r_H L_{\mathrm{eff};1}-\mathcal L_H(A).
\end{aligned}
\end{equation}
The proper length per unit $x$ along the horizon equals {$R_{\mathrm{AdS}} R_H$} where $\mathcal T_+=\mathcal T_-$ and exceeds {$R_{\mathrm{AdS}} R_H$} elsewhere. Integrating {$\dd s/\dd x$} from the chosen origin also gives the polar angle $2\pi x_\xi/L_{\mathrm{eff};1}$ in Fig.~\ref{fig:gravity-flowery-horizon} after multiplication by {$2\pi/(R_{\mathrm{AdS}}r_H L_{\mathrm{eff};1})$}. At the joining points and the
cell midpoints, we use \eqref{eq:gravity-cost-means} to identify the ratio in
\eqref{eq:gravity-symmetric} with
{$[\mathcal T_+(t,x)+\mathcal T_-(t,x)]/[\mathcal T_+(0,x)+\mathcal T_-(0,x)]$}.

In the first entry of \eqref{eq:line-entropy}, the two endpoint
times cancel in the sum $-i(\xi_1-\xi_2)+i(\bar\xi_1-\bar\xi_2)$. This sum is
 {$2\mathcal L_H(A)/(R_{\mathrm{AdS}}r_H)$}. The corresponding sum in the second entry is
 {$2\mathcal L_H(\overline A)/(R_{\mathrm{AdS}}r_H)$}. In the third entry,
$-i(\xi_j+\bar\xi_j)=2t_\xi(t,X_j)$ for $j=1,2$. Hence
\begin{equation}\label{eq:gravity-line-minimum}
\frac{6R_{\mathrm{AdS}}}{c} S_A^{\mathrm{line}}(t)=
 \min\left\{\mathcal L_H(A), \mathcal L_H(\overline A), 
 \sum_{j=1}^2d_{\mathrm{interior}}(t,X_j)\right\}.
\end{equation}
The lengths {$\mathcal L_H(A)$} and {$\mathcal L_H(\overline A)$} thus give the two connected contributions to {$6R_{\mathrm{AdS}}S_A^{\mathrm{line}}(t)/c$} for $t\ge0$. The difference between the solid and dashed curves in Fig.~\ref{fig:amq-line-comparison}(a) and (c) also has a geometric interpretation, as $R_H(t,X_j)=r_H\sqrt{F_+'(X_j)F_-'(X_j)}$ from \eqref{eq:gravity-radii}. Substituting this relation and $r_H=2\pi/\beta$ into \eqref{eq:line-endpoint-difference} and using \eqref{eq:gravity-cost-means}, we find
\begin{equation}\tag{\theequation a}\label{eq:gravity-entropy-endpoints}
\begin{aligned}
\frac{S_A(t)-S_A^{\mathrm{line}}(t)}{c}
&=-\frac{1}{6}\sum_{j=1}^2\ln R_H(t,X_j)
+O \left(e^{-2\pi\Delta_{\min}/\beta}\right)\\
&=-\frac{1}{6}\sum_{j=1}^2
\ln \left[\frac{6\sqrt{\mathcal T_+(t,X_j)\mathcal T_-(t,X_j)}}
                 {c f_2(X_j)}\right]
+O \left(e^{-2\pi\Delta_{\min}/\beta}\right).
\end{aligned}
\end{equation}
In the regime of \eqref{eq:line-validity}, the difference in Fig.~\ref{fig:amq-line-comparison}(a) decreases as the product of the Weyl-rescaled horizon radii at the two endpoints increases, up to the indicated exponential corrections. The entanglement costs {$\mathcal T_\pm$} enter $S_A(t)$ in two ways. Integrating \eqref{eq:line-lab-stress} along each admissible configuration $\gamma$ and minimizing gives \eqref{eq:gravity-line-minimum}. The geometric mean of {$\mathcal T_+$} and {$\mathcal T_-$} at each endpoint fixes the additional term in \eqref{eq:gravity-entropy-endpoints}. The stress-tensor one-point functions determine both contributions for the given Hamiltonians and initial state through \eqref{eq:gravity-cost-stress}. In Appendix~\ref{app:gravity-interior-length}, we derive \eqref{eq:app-horizon-minimum} from the three geodesic lengths. The characteristic equations \eqref{eq:line-characteristics}, together with \eqref{eq:gravity-characteristics} and \eqref{eq:gravity-length}, give
$R_{\mathrm{AdS}}$$r_H\partial_t x_\xi=f_2(x)\partial_x d_{\mathrm{interior}}$.
Evaluating this relation at the two endpoints of $A$ and using \eqref{eq:gravity-directional-growth}, we obtain
\begin{equation}\label{eq:gravity-arc-rate}
\begin{aligned}
 &\partial_t\mathcal L_H(A)
 =-\partial_t\mathcal L_H(\overline A)
 =\frac{3R_{\mathrm{AdS}}}{c}\sum_{j=1}^{2}(-1)^{j+1}
 \big[\mathcal T_+(t,X_j)-\mathcal T_-(t,X_j)\big],\\
& \partial_t\sum_{j=1}^2 d_{\mathrm{interior}}(t,X_j)
 =\frac{3R_{\mathrm{AdS}}}{c}\sum_{j=1}^2\big[\mathcal T_+(t,X_j)+\mathcal T_-(t,X_j)\big]>0.
 \end{aligned}
\end{equation}

The interior geodesic length increases at both endpoints. As {$\mathcal L_H(A)$} changes, {$\mathcal L_H(\overline A)$} changes by the opposite amount, keeping the horizon circumference fixed. The difference of the endpoint values of $\mathcal T_+-\mathcal T_-$ can have either sign. In Fig.~\ref{fig:amq-line-comparison}(a),
$\mathcal L_H(A)$ gives the minimum throughout $P\leq t\leq 2P$.
 For $\theta_2<\theta_1$ $\mathcal L_H(A)$ shortens
during the first half of this period even as both interior segments
grow, as follows from \eqref{eq:line-joining-sign}. For $\theta_2>\theta_1$ it shortens during the second half. At a change of branch we take the one-sided derivatives of the minimum. For $\theta_2=\theta_1$, both {$\mathcal L_H(A)$} and {$\mathcal L_H(\overline A)$} are constant. The minimum then saturates when {$2R_{\mathrm{AdS}}r_Ht$} reaches {$\min\{\mathcal L_H(A),\mathcal L_H(\overline A)\}$}. For the given envelopes and preparation state, we use \eqref{eq:gravity-cost-stress} and \eqref{eq:stress-original-lapse} to relate the two chiral one-point functions of stress-tensor to the entanglement cost {$\mathcal T_\pm(t,x)$}. We see from \eqref{eq:gravity-directional-growth} and \eqref{eq:gravity-cost-means} that either pair fixes $R_H$ and both derivatives of $d_{\mathrm{interior}}$ at $(t,x)$. At fixed $x$, we use \eqref{eq:gravity-fixed-cut} to determine $d_{\mathrm{interior}}$ from the time dependence of {$\mathcal T_++\mathcal T_-$}. Repeating the integration at neighboring points gives $\partial_x d_{\mathrm{interior}}$ and hence $R_H$ by \eqref{eq:gravity-cost-means}.

Alternatively, we can reconstruct $d_{\mathrm{interior}}$ from {$\mathcal T_\pm$} over one cell at a known time $t$ measured from the initial slice. We use
\begin{equation}\label{eq:gravity-cell-reconstruction}
\begin{aligned}
 f_2(x)\partial_x d_{\mathrm{interior}}
 &=\frac{3R_{\mathrm{AdS}}}{c}(\mathcal T_+-\mathcal T_-),\\ \int_0^{L/q}\frac{\dd x}{f_2(x)} d_{\mathrm{interior}}(t,x)
 &=\frac{R_{\mathrm{AdS}}r_H L_{\mathrm{eff};1}}{q} t.
 \end{aligned}
\end{equation}
The first relation follows by subtracting the two equations in \eqref{eq:gravity-directional-growth}. The second fixes the integration constant in the first.
 We see from \eqref{eq:gravity-horizon-arc} that the time derivative of the integral equals the proper length along the horizon for one cell. This length is {$R_{\mathrm{AdS}}r_H L_{\mathrm{eff};1}/q$} by \eqref{eq:AMQ-optical-cell-period} and \eqref{eq:gravity-characteristics}, and the integral vanishes initially. Once we know $d_{\mathrm{interior}}$, we also obtain $R_Q$ through
\eqref{eq:gravity-radii}. After one period $P$, {$\mathcal T_\pm$} return to their initial values and $d_{\mathrm{interior}}$ increases by {$R_{\mathrm{AdS}}r_H L_{\mathrm{eff};1}/q$}. To obtain the exterior geometry from {$\mathcal T_\pm$}, we use
\eqref{eq:gravity-directional-cost} and the characteristic equations \eqref{eq:line-characteristics}, expressed in terms of $F_\pm$ using \eqref{eq:gravity-characteristics}.
Taking differentials and equating mixed derivatives, we obtain
\begin{equation}\label{eq:gravity-cost-coordinates}
 \dd(x_\xi\pm t_\xi)
 =\frac{\mathcal T_\pm}{s_{\mathrm{th}}f_2(x)}
    [\dd x\pm f_2(x)\dd t],\quad
 \partial_t\left(\frac{\mathcal T_\pm}{f_2(x)}\right)
 =\pm\partial_x\mathcal T_\pm.
\end{equation}
The second relation ensures local integrability for each sign. Each differential
must integrate to $L_{\mathrm{eff};1}$ around the spatial circle at fixed $t$.
At $t=0$ the maps have $F_\pm'(x)=1/f_1(x)$ and $F_\pm(0)=0$ by \eqref{eq:app-interior-anchor}. The half-sum and half-difference of the two forms give $\dd x_\xi$ and $\dd t_\xi$
in \eqref{eq:gravity-exterior}. Equivalently, transforming the
recovered stress tensor by \eqref{eq:stress-optical-final}, including
the anomaly, gives the data for \eqref{eq:gravity-banados}.

\section{Discussion and Future Direction}
\label{sec:discussion}
In this section, we will discuss our findings in this paper and comment on the future direction.

\begin{itemize}
    \item \textbf{ Other Multi-joining Quenches.}
In this paper, we prepared the $q$ cells by Euclidean time evolution
on a single circle. It would also be interesting to generalize the joining local quenches
of \cite{Calabrese:2007mtj,Caputa:2019avh} by preparing $q$ independent
copies of the same CFT, each in its ground state on an interval of
length $L/q$ with open boundary conditions. At $t=0$, we join all
$q$ intervals end to end to form a circle. In this case, the
entanglement entropy of an entire cell vanishes before the quench.
Evolving both initial states with the same $H_2$, we could compare
how the entanglement between one cell and the rest of the circle
grows as the excitations from the two joining points approach the
cell midpoint.
    \item \textbf{ Line Tension Picture and the Black Hole Interior.}
 We see from \eqref{eq:gravity-causal-cost} that every future-directed causal curve
from the initial slice to $(t,x)$ has the same entanglement cost,
 {$c d_{\mathrm{interior}}(t,x)/(6R_{\mathrm{AdS}})$}. The cost of a single curve continues
to grow even after the entanglement entropy of a finite interval
saturates. This suggests a way to study the growth of the black hole
interior in a quantum circuit. Consider a one-dimensional random
unitary circuit~\cite{2017PhRvX...7c1016N} in which the rate of
applying gates varies slowly in space with period $L/q$. Following
\cite{2018arXiv180300089J}, we could estimate the local line tension
from the operator entanglement of the time evolution operator.
    It would be interesting to compute the entanglement cost from the local line tension and determine under what conditions the accumulated cost is independent of the path and continues to grow after saturation.
\item \textbf{Quantum Error Correction and Bulk Reconstruction.}
How much of the boundary can we erase while retaining access to a
local operator behind the horizon? Consider a code subspace describing
small perturbations of the one-sided BTZ black hole. After erasing
$\overline A$, we can reconstruct the operator on $A$ if its support
lies in the entanglement wedge of $A$ for every state in the code
subspace~\cite{Almheiri:2014lwa,Dong:2016eik}. For a fixed bulk operator, we
could use the three geodesic configurations in
\eqref{eq:ee-holographic-entropy} to find the smallest interval
that satisfies this condition at time $t$. How does its length
evolve when we center the interval at a joining point or at a cell
midpoint?
\end{itemize}

\appendix
\section{Doubling Trick on the Euclidean Cylinder}
\label{app:doubling-trick}

We detail the doubling trick construction for the initial state $\ket{\Psi_0}$. In this appendix and the next we allow general boundary entropy. For comparison with the main-text geodesic formulas we set $g_B=1$. We assume a bosonic unitary CFT with $c_L=c_R=c>0$, a conformal boundary condition $B$, and the absence of boundary operator insertions. The construction uses Virasoro symmetry, imposing no requirement that $B$ preserve an extended chiral algebra. Maintaining a finite parameter $\theta_1$ guarantees a strictly positive envelope, $f_1(x)>0$.

 Using the uniformized spatial coordinate in \eqref{eq:preparation-real-coordinates}, we relate the preparation metric to its flat conformal representative by
\begin{equation}\label{eq:app-preparation-metric}
 \dd s_{\mathrm E}^2
 =f_1(x)^2\dd\tau_1^2+\dd x^2
 =f_1(x)^2\dd\xi \dd\bar\xi.
\end{equation}

For the $q$-M\"obius envelope 
 \eqref{eq:qM-H1}, we split the integral in \eqref{eq:preparation-effective-length} into $q$ equal contributions and obtain
\begin{equation}\label{eq:app-effective-period}
 L_{\mathrm{eff};1}
 =\frac{L}{2\pi}\int_0^{2\pi}\frac{\dd u}{1-\tanh(2\theta_1)\cos u}
 =L\cosh(2\theta_1).
\end{equation}
Here we used $\int_0^{2\pi}du/(1-a\cos u)=2\pi/\sqrt{1-a^2}$ for $\vert{}a\vert{}<1$. Gluing the ket and bra preparation regions along $\tau_\xi=0$ forms the annulus
\begin{equation}\label{eq:app-annulus-domain}
-\frac{\beta}{4}\leq\tau_\xi\leq\frac{\beta}{4},
\quad x_\xi\sim x_\xi+L_{\mathrm{eff};1},
\end{equation}
with boundary condition $B$ imposed on both boundary circles. All subsequent cylinder correlators reference the flat representative established in \eqref{eq:app-preparation-metric}. Their normalization follows
\begin{equation}\label{eq:app-cylinder-normalization}
\begin{aligned}
Z_{BB}=\bra B e^{-\beta H_\xi/2}\ket B,\quad  H_\xi=\int_0^{L_{\mathrm{eff};1}}\frac{dx_\xi}{2\pi}
[T(\xi)+\bar T(\bar\xi)]
=\frac{2\pi}{L_{\mathrm{eff};1}}
\left(L_0+\bar L_0-\frac{c}{12}\right).
\end{aligned}
\end{equation}
The Hamiltonian $H_\xi$ absorbs the cylinder Casimir energy. The formalism posits a finite partition function $Z_{BB}$ for $\beta>0$. At the slice $\tau_\xi=0$, the expectation value evaluates to
\begin{equation}\label{eq:app-normalized-correlator}
\left\langle\prod_{j=1}^K O_j\right\rangle_{BB}
=\frac{\bra B e^{-\beta H_\xi/4}
\left(\prod_{j=1}^K O_j\right)e^{-\beta H_\xi/4}\ket B}{Z_{BB}}.
\end{equation}
Insertions placed at alternate Euclidean times enforce strict ordering along the annulus. For the original preparation, the corresponding normalization factor evaluates to $\mathcal N_1^2$.

The doubling procedure adjoins a copy of the annulus with reversed orientation and identifies the corresponding boundary circles \cite{Schweigert:2000ix}. Reflection across the upper and lower boundaries dictates the transformations
\begin{equation}\label{eq:app-boundary-reflections}
r_+(\xi)=\frac{\beta}{2}-\bar\xi,
\quad r_-(\xi)=-\frac{\beta}{2}-\bar\xi,
\quad r_+\circ r_-(\xi)=\xi+\beta.
\end{equation}
Combined with the spatial identification, this composition generates a torus governed by the periods
\begin{equation}\label{eq:app-double-periods}
\xi\sim\xi+\beta,
\quad\xi\sim\xi+iL_{\mathrm{eff};1}.
\end{equation}
A fundamental rectangle spans the domain $-\beta/4\leq\operatorname{Re}\xi<3\beta/4$ and $0\leq\operatorname{Im}\xi<L_{\mathrm{eff};1}$. The two reflections of $(\xi,\bar\xi)$ differ by the real period $\beta$, so they give the same mirror point on the torus. The representative in \eqref{eq:mirror-coordinate} thus satisfies
\begin{equation}\label{eq:app-mirror-position}
\xi_{\mathrm I}=r_+(\xi)=r_-(\xi)+\beta.
\end{equation}

\begin{figure}[tb]
 \centering
 \includegraphics[width=0.92\textwidth]{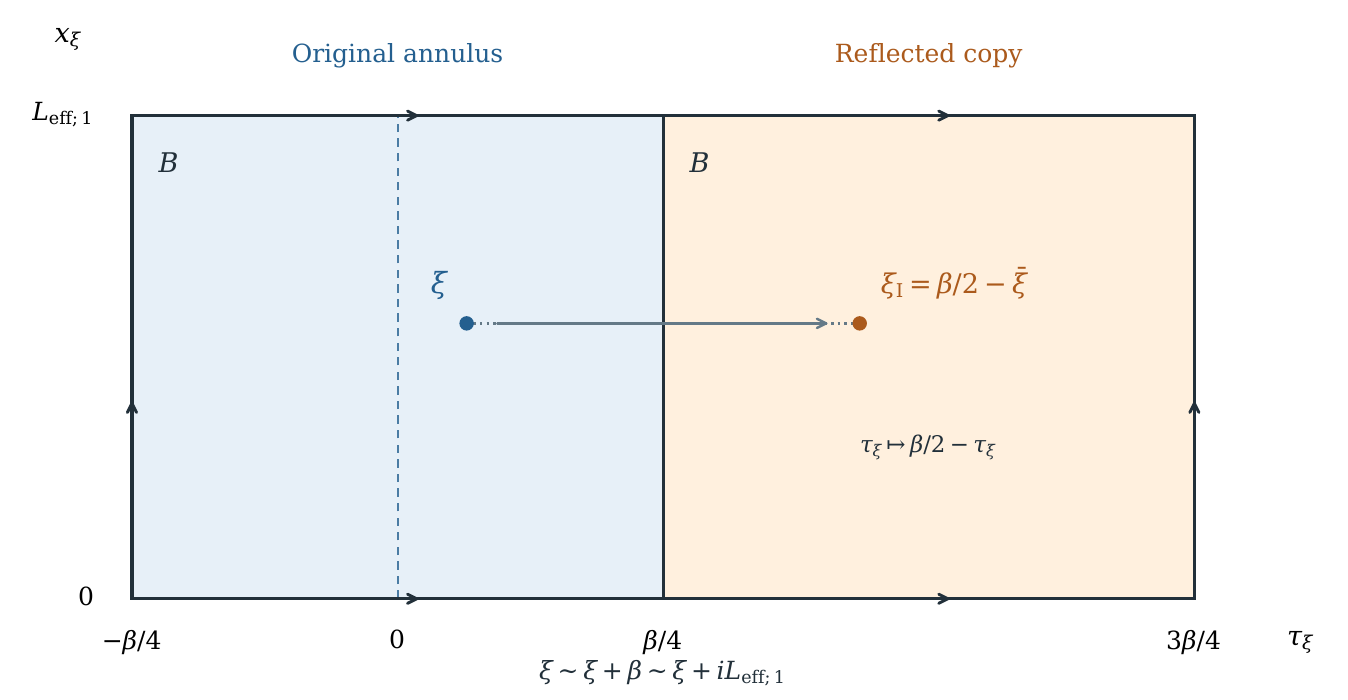}
 \caption{Fundamental rectangle of the doubled cylinder. Blue shading denotes the original annulus; orange shading indicates the reflected copy. The circles at $\tau_\xi=\pm\beta/4$ impose boundary condition $B$ prior to the doubling procedure. Topological identification connects opposite outer edges. The points $\xi$ and {$\xi_{\mathrm I}$} have the same uniformized spatial coordinate $x_\xi$. The dashed line traces the preparation slice $\tau_\xi=0$.}
 \label{fig:app-doubled-cylinder}
\end{figure}

This reflection leaves both boundary circles invariant on the torus. Figure~\ref{fig:app-doubled-cylinder} illustrates these topological identifications.

We examine a local primary $O(\xi,\bar\xi)$ with conformal dimensions $(h,\bar h)$. We construct its mirror $O^{\mathrm I}_{\bar h}(\xi_{\mathrm I})$ as the holomorphic image of the anti-holomorphic component of $O$, situated at the coordinate \eqref{eq:app-mirror-position}, subject to the inherited local coordinate
\begin{equation}\label{eq:app-mirror-local-coordinate}
t_{\mathrm I}(\zeta)=-(\zeta-\xi_{\mathrm I}).
\end{equation}
An anti-holomorphic coordinate $\bar u$ localized on the original annulus satisfies $\bar u=\beta/2-\zeta$ on the reflected copy, yielding the relation $\bar u-\bar\xi=t_{\mathrm I}(\zeta)$. The operator $O_h(\xi)$ designates the holomorphic component of $O$ assigned the local coordinate $\zeta-\xi$. Within conformal blocks, the doubling prescription dictates the mapping
\begin{equation}\label{eq:app-primary-doubling}
O(\xi,\bar\xi)
\longmapsto O_h(\xi)O^{\mathrm I}_{\bar h}(\xi_{\mathrm I}).
\end{equation}
 In \eqref{eq:app-primary-doubling} we introduce two chiral insertions. This mapping imposes no assumption of operator factorization within the original Hilbert space. The local coordinate \eqref{eq:app-mirror-local-coordinate} establishes the reflection convention. Expressing the mirror in the standard local coordinate $\zeta-\xi_{\mathrm I}$ demands the coordinate transformation for a chiral primary of conformal dimension $\bar h$, requiring a fixed branch for noninteger $\bar h$. The present formulation retains the inherited coordinate.

For $K$ non-coincident local primary fields $O_j$ with conformal dimensions $(h_j,\bar h_j)$, the normalized annulus correlator admits the conformal-block decomposition
\begin{equation}\label{eq:app-primary-blocks}
\left\langle
\prod_{j=1}^{K}O_j(\xi_j,\bar\xi_j)
\right\rangle_{BB}
=
\frac{1}{Z_{BB}}
\sum_{\alpha}C^{(K)}_{B,\alpha}
\mathcal F^{(2K)}_{\alpha}
\left(
\{\xi_j,\xi_{\mathrm I,j}\}_{j=1}^{K};
\beta,L_{\mathrm{eff};1}
\right).
\end{equation}
The functions $\mathcal F^{(2K)}_{\alpha}$ represent unnormalized chiral conformal blocks on the torus obtained by doubling the annulus, evaluated within the established local coordinates. The index $\alpha$ encodes the intermediate representations and the associated multiplicities. The CFT operator products and the boundary sewing data determine the coefficients $C^{(K)}_{B,\alpha}$. Spectral integrals supersede discrete sums for continuous spectra. For $K=0$, the numerator reduces to $Z_{BB}$. The boundary condition $B$ dictates the specific linear combination of chiral torus blocks reproducing the annulus correlator.

The stress tensor realizes the vacuum descendant $L_{-2}\ket{0}$. Conformal boundary conditions enforce the gluing relation \cite{cardy2008boundaryconformalfieldtheory}
\begin{equation}\label{eq:app-stress-gluing}
T(\xi)=\bar T(\bar\xi)
\quad\text{at}\quad\tau_\xi=\pm\frac{\beta}{4}.
\end{equation}
Given the derivative $d\bar\xi/d\xi_{\mathrm I}=-1$ and the vanishing Schwarzian derivative of an affine mapping, the reflected stress tensor evaluates to
\begin{equation}\label{eq:app-reflected-stress}
T^{\mathrm I}(\xi_{\mathrm I})
=\left(\frac{d\bar\xi}{d\xi_{\mathrm I}}\right)^2\bar T(\bar\xi)
+\frac{c}{12}\{\bar\xi,\xi_{\mathrm I}\}
=\bar T\left(\frac{\beta}{2}-\xi_{\mathrm I}\right).
\end{equation}
We construct a single chiral stress tensor on the double via the piecewise assignment
\begin{equation}\label{eq:app-doubled-stress}
\widehat T(\zeta)=
\begin{cases}
T(\zeta),&-\beta/4<\operatorname{Re}\zeta<\beta/4,\\
\bar T(\beta/2-\zeta),&\beta/4<\operatorname{Re}\zeta<3\beta/4.
\end{cases}
\end{equation}
The gluing condition \eqref{eq:app-stress-gluing} guarantees the regularity of this extension across both seams, excluding operator insertion loci. An insertion of $T(\xi)$ maps to $\widehat T(\xi)$, and an insertion of $\bar T(\bar\xi)$ maps to $\widehat T(\xi_{\mathrm I})$. The expression $T(\xi)+\bar T(\bar\xi)$ yields the sum of these two components. Each stress tensor introduces one nontrivial chiral insertion.

The local Ward identities validate the mirror assignment and the associated signs. Let $G_K$ denote the normalized correlator defined in \eqref{eq:app-primary-blocks}. Fixing the parameters $\beta$ and $L_{\mathrm{eff};1}$ permits analytic continuation of the individual insertion coordinates. The stress tensor OPE yields
\begin{equation}\label{eq:app-ward-direct}
\left\langle\widehat T(\zeta)\prod_{k=1}^K O_k\right\rangle_{BB}
=\frac{h_jG_K}{(\zeta-\xi_j)^2}
+\frac{\partial_{\xi_j}G_K}{\zeta-\xi_j}+O(1)
\quad\text{as}\quad\zeta\to\xi_j.
\end{equation}
At the image location, the coordinate identity $\bar u-\bar\xi_j=-(\zeta-\xi_{\mathrm I,j})$ produces
\begin{equation}\label{eq:app-ward-mirror}
\left\langle\widehat T(\zeta)\prod_{k=1}^K O_k\right\rangle_{BB}
=\frac{\bar h_jG_K}{(\zeta-\xi_{\mathrm I,j})^2}
-\frac{\partial_{\bar\xi_j}G_K}{\zeta-\xi_{\mathrm I,j}}+O(1)
\quad\text{as}\quad\zeta\to\xi_{\mathrm I,j}.
\end{equation}
The relation $\partial_{\xi_{\mathrm I,j}}=-\partial_{\bar\xi_j}$ identifies the simple-pole coefficient as $\partial_{\xi_{\mathrm I,j}}G_K$. Spatial translation invariance enforces the constraint
\begin{equation}\label{eq:app-ward-residues}
\sum_{j=1}^K
(\partial_{\xi_j}-\partial_{\bar\xi_j})G_K=0,
\end{equation}
matching the requirement of the residue theorem on the torus. Multiple stress insertions satisfy the standard OPE
\begin{equation}\label{eq:app-stress-ope}
\widehat T(\zeta)\widehat T(\eta)
\sim\frac{c/2}{(\zeta-\eta)^4}
+\frac{2\widehat T(\eta)}{(\zeta-\eta)^2}
+\frac{\partial_\eta\widehat T(\eta)}{\zeta-\eta}.
\end{equation}
The local pole terms leave the complete torus Ward identity to be determined. Periodic stress correlators sharing identical principal parts differ by a constant shift in $\zeta$. Variations of the modulus determine this constant. Subsequent derivations extract this constant for the one-point function.

In the absence of other insertions, $\langle\widehat T(\zeta)\rangle_{BB}$ remains holomorphic on the compact torus, rendering it constant. Boundary gluing imposes the equality $\langle T(\xi)\rangle_{BB}=\langle\bar T(\bar\xi)\rangle_{BB}$. Differentiating \eqref{eq:app-cylinder-normalization} at fixed parameters $L_{\mathrm{eff};1}$ and $B$ yields
\begin{equation}\label{eq:app-partition-derivative}
\partial_\beta\ln Z_{BB}
=-\frac12\langle H_\xi\rangle_{BB}
=-\frac{L_{\mathrm{eff};1}}{2\pi}\langle T(\xi)\rangle_{BB}.
\end{equation}
The exact stress one-point function evaluates to
\begin{equation}\label{eq:app-stress-onepoint}
\langle T(\xi)\rangle_{BB}
=\langle\bar T(\bar\xi)\rangle_{BB}
=-\frac{2\pi}{L_{\mathrm{eff};1}}\partial_\beta\ln Z_{BB}.
\end{equation}
 In \eqref{eq:app-stress-onepoint} we use the fixed Casimir convention established in \eqref{eq:app-cylinder-normalization}. Adding a constant $C$ to the Hamiltonian $H_\xi$ shifts the corresponding right-hand side by $\pi C/L_{\mathrm{eff};1}$.

Assuming a discrete spectrum, we expand $\ket B$ in the basis of Ishibashi states and define the corresponding chiral characters via
\begin{equation}\label{eq:app-ishibashi-characters}
\ket B=\sum_a B_a\lvert a\rangle\rangle,
\quad\chi_a(u)=\operatorname{Tr}_{V_a}u^{L_0-c/24}.
\end{equation}
The space $V_a$ represents the chiral Virasoro module within the Ishibashi sector $a$. The index $a$ encodes the permissible paired representations and the associated multiplicities. The two chiral sectors constituting an Ishibashi state possess identical energies. Propagation across the Euclidean time interval $\beta/2$ yields
\begin{equation}\label{eq:app-annulus-channels}
\begin{aligned}
Z_{BB}=\sum_a|B_a|^2\chi_a\left(e^{-2\pi\beta/L_{\mathrm{eff};1}}\right)=\operatorname{Tr}_{\mathcal H_{BB}}
\exp\left[-\frac{2\pi L_{\mathrm{eff};1}}{\beta}
\left(L_0-\frac{c}{24}\right)\right].
\end{aligned}
\end{equation}
The second expression follows from quantizing along $x_\xi$ on an interval of length $\beta/2$. The corresponding Hamiltonian evaluates to $(2\pi/\beta)(L_0-c/24)$, and $\mathcal H_{BB}$ denotes the interval Hilbert space subject to boundary condition $B$ at both endpoints \cite{cardy2008boundaryconformalfieldtheory}. In \eqref{eq:app-annulus-channels} we isolate the boundary dependence of $Z_{BB}$.

To facilitate comparison with vacuum approximations, the formalism posits a unique closed-channel vacuum possessing $g_B=\langle0\vert{}B\rangle\neq0$ and a strictly positive spectral gap. From the first expression in \eqref{eq:app-annulus-channels} we obtain
\begin{equation}\label{eq:app-closed-limit}
\ln Z_{BB}
=2\ln|g_B|+\frac{\pi c\beta}{12L_{\mathrm{eff};1}}+o(1),
\quad\langle T\rangle_{BB}\sim-\frac{\pi^2c}{6L_{\mathrm{eff};1}^2}
\quad\text{as}\quad\frac{\beta}{L_{\mathrm{eff};1}}\to\infty.
\end{equation}
Provided $\mathcal H_{BB}$ admits the identity operator with finite multiplicity $n^0_{BB}$ and a positive gap above chiral conformal dimension zero, the second expression produces
\begin{equation}\label{eq:app-open-limit}
\ln Z_{BB}
=\ln n^0_{BB}+\frac{\pi cL_{\mathrm{eff};1}}{12\beta}+o(1),
\quad\langle T\rangle_{BB}\sim\frac{\pi^2c}{6\beta^2}
\quad\text{as}\quad\frac{\beta}{L_{\mathrm{eff};1}}\to0.
\end{equation}
The positive spectral gaps guarantee strict exponential suppression of the subleading corrections governed by the respective channel lengths. These isolated asymptotic limits preclude the formulation of an exact piecewise function or a universal phase transition at $\beta=L_{\mathrm{eff};1}$. Deriving a sharp large-$c$ transition demands supplementary assumptions regarding the dominant contributions controlling $Z_{BB}$.

 On the preparation slice $\tau_\xi=0$, we evaluate \eqref{eq:qM-uniformizing-jacobian} at $w=ix$ and {$\bar w=-ix$} to obtain
\begin{equation}\label{eq:app-cut-map}
\left.\frac{\dd\xi}{\dd w}\right|_{w=ix}
=\left.\frac{\dd\bar\xi}{\dd \bar w}\right|_{\bar w=-ix}
=\frac{1}{f_1(x)}.
\end{equation}

The logarithm in the $q$-M\"obius map demands continuous analytic continuation along the spatial circle. The coordinates in \eqref{eq:preparation-xi} cover the entire annulus. Using \eqref{eq:app-cut-map} and \eqref{eq:preparation-xi} at $\tau_\xi=0$, we obtain from primary covariance 
\begin{equation}\label{eq:app-primary-cut}
\bra{\Psi_0}\prod_{j=1}^K O_j(ix_j,-ix_j)\ket{\Psi_0}
=\left[\prod_{j=1}^K f_1(x_j)^{-h_j-\bar h_j}\right]
\left\langle\prod_{j=1}^K
O_j(ix_\xi(x_j),-ix_\xi(x_j))\right\rangle_{BB}.
\end{equation}
Inserting \eqref{eq:app-primary-blocks} resolves the remaining annulus correlator. The source-independent Weyl-anomaly factor cancels between the primary amplitude and the corresponding normalization.

The transformation of the chiral stress tensor acquires a Schwarzian term \cite{DiFrancesco:1997nk}:
\begin{equation}\label{eq:app-stress-transformation}
T(w)=\left(\frac{\dd\xi}{\dd w}\right)^2T(\xi)
+\frac{c}{12}\{\xi,w\},
\quad\{\xi,w\}=\frac{\xi'''(w)}{\xi'(w)}
-\frac32\left(\frac{\xi''(w)}{\xi'(w)}\right)^2.
\end{equation}
On the slice $w=ix$, the derivative relation $\dd/\dd w=-i\dd/\dd x$ and \eqref{eq:app-cut-map} yield
\begin{equation}\label{eq:app-schwarzian-cut}
\left.\{\xi,w\}\right|_{w=ix}
=\frac{f_1''(x)}{f_1(x)}
-\frac{[f_1'(x)]^2}{2f_1(x)^2}
=\frac{2\pi^2q^2}{L_{\mathrm{eff};1}^2f_1(x)^2}
-\frac{2\pi^2q^2}{L^2},
\end{equation}
where primes on $f_1$ denote spatial derivatives with respect to $x$. Deriving the final equality requires substituting $f_1(x)$ from \eqref{eq:qM-H1} and applying the hyperbolic identity $1-\tanh^2(2\theta_1)=L^2/L_{\mathrm{eff};1}^2$. Combining \eqref{eq:app-stress-onepoint} and \eqref{eq:app-stress-transformation} produces the expectation value
\begin{equation}\label{eq:app-original-stress}
\bra{\Psi_0}T(ix)\ket{\Psi_0}
=\frac{-\dfrac{2\pi}{L_{\mathrm{eff};1}}\partial_\beta\ln Z_{BB}
+\dfrac{c\pi^2q^2}{6L_{\mathrm{eff};1}^2}}{f_1(x)^2}
-\frac{c\pi^2q^2}{6L^2}.
\end{equation}
The anti-holomorphic one-point function coincides with this expression. Setting $\theta_1=0$ forces the Schwarzian to vanish, reducing \eqref{eq:app-original-stress} to \eqref{eq:app-stress-onepoint} evaluated at $L_{\mathrm{eff};1}=L$. Evaluating $q=1$ in the closed-channel vacuum limit cancels the terms proportional to $f_1(x)^{-2}$, recovering the uniform vacuum value $-c\pi^2/(6L^2)$.

\section{Conformal Block Analysis on the Torus}
\label{app:torus-ope}

We analyze the replicated four-point function derived from the two twist insertions via the doubling prescription of Appendix~\ref{app:doubling-trick}. The doubled coordinate and mirror positions satisfy the relations
\begin{equation}\label{eq:torus-ope-geometry}
\xi\sim\xi+\beta\sim\xi+iL_{\mathrm{eff};1},~
\xi_{\mathrm I,j}=\frac{\beta}{2}-\bar\xi_j.
\end{equation}
The formulation restricts the replica index to integers $n\geq2$. The diagonal replicated stress tensor and the twist dimension evaluate to
\begin{equation}\label{eq:torus-ope-replica-data}
\widehat T^{(n)}=\sum_{a=1}^{n}\widehat T_a,~
h_n=\frac{c}{24}\left(n-\frac1n\right).
\end{equation}
The associated Virasoro algebra possesses central charge $nc$. The formalism posits a unitary CFT featuring a discrete spectrum, a unique vacuum, and convergent OPE and sewing expansions. The hat notation and the mirror frame retain the definitions established in Appendix~\ref{app:doubling-trick}. Coordinate rescaling by $iL_{\mathrm{eff};1}$ establishes the conformal equivalence
\begin{equation}\label{eq:torus-ope-modulus}
\mathbb C/(\beta\mathbb Z+iL_{\mathrm{eff};1}\mathbb Z)
\cong\mathbb C/(\mathbb Z+i\beta\mathbb Z/L_{\mathrm{eff};1}).
\end{equation}

Adopting the endpoint normalization established in the main text, the doubled amplitude admits the torus block decomposition
\begin{equation}\label{eq:torus-ope-amplitude}
\mathcal G_n=
\frac{1}{Z_{BB}^{n}}
\sum_\alpha C^{(2)}_{B^{\otimes n},\alpha}
\mathcal F^{(4)}_\alpha
\left(\xi_1,\xi_2,\xi_{\mathrm I,1},\xi_{\mathrm I,2};
\beta,L_{\mathrm{eff};1}\right),~
Z_{BB}=\langle B|e^{-\beta H_\xi/2}|B\rangle.
\end{equation}
The ordered sequence $\sigma_n,\overline\sigma_n, \sigma_n^{\mathrm I},\overline\sigma_n^{\mathrm I}$ defines the four chiral fields. The index $\alpha$ encodes the internal representations, fusion multiplicities, and handle sectors. The expansion coefficients enforce the boundary condition $B^{\otimes n}$ and the replica monodromies. This targeted selection distinguishes \eqref{eq:torus-ope-amplitude} from an unrestricted thermal trace. The block decomposition relies on the specific channel and local frames, whereas the complete linear combination reconstructs the boundary correlator. We can use \eqref{eq:torus-ope-amplitude} at finite $L_{\mathrm{eff};1}/\beta$ without assuming dominance of the vacuum block or of the BTZ saddle.

\subsection{Local OPE and torus sewing}
For any two chiral primary fields $\phi_a,\phi_b$ of conformal dimension $h_n$ located in a contractible OPE disc lacking other insertions or nontrivial period images, we insert a complete basis of Virasoro descendants in the replicated theory. Imposing unit-normalized primaries and discarding null descendants produces the result
\begin{equation}\label{eq:torus-ope-local}
\begin{split}
\phi_a(\xi_1)\phi_b(\xi_2)
=&\sum_p\sum_{N=0}^{\infty}
(\xi_1-\xi_2)^{h_p-2h_n+N}\\
&\times\sum_{|I|=|J|=N}
\left[\langle p|L_{I'}L_{-J'}|p\rangle\right]^{-1}_{IJ}
\langle p|L_J\phi_a(1)|b\rangle
(L_{-I}\phi_p)(\xi_2).
\end{split}
\end{equation}
The multi-index $I$ defines a sequence of positive integers with total level $\vert{}I\vert{}$, satisfying $L_I=(L_{-I})^\dagger$. The inverse in \eqref{eq:torus-ope-local} applies to the Gram matrix indexed by all non-null descendants $I',J'$ at level $N$, utilizing $\vert{}b\rangle=\phi_b(0)\vert{}0\rangle$. The sum over $p$ encodes all allowed replicated-theory representations and their multiplicities. The three-point coefficients and Virasoro Ward identities determine the descendant coefficients. Neither $\beta$ nor $L_{\mathrm{eff};1}$ modifies these local OPE coefficients. Torus and boundary dependence enters via the expectation values of the exchanged fields and the sewing coefficients. Beyond the OPE disc, the selected blocks require analytic continuation along the specified insertion paths \cite{Chen:2013ShortInterval,Chen:2016TorusRenyi}.

For the diagonal Virasoro vacuum family, the Ward identity dictates the expansion
\begin{equation}\label{eq:torus-ope-vacuum}
\begin{split}
[\sigma_n(\xi_1)\overline\sigma_n(\xi_2)]_{\mathrm{vac}}
=&(\xi_1-\xi_2)^{-2h_n}
\Bigg[1+\frac{2h_n}{nc}(\xi_1-\xi_2)^2\widehat T^{(n)}(\xi_2)+\frac{h_n}{nc}(\xi_1-\xi_2)^3
\partial_{\xi_2}\widehat T^{(n)}(\xi_2)\\
&+\frac{3h_n}{10nc}(\xi_1-\xi_2)^4
\partial_{\xi_2}^2\widehat T^{(n)}(\xi_2)+\frac{2h_n(5h_n+1)}{nc(5nc+22)}(\xi_1-\xi_2)^4\\
&\times\left[(\widehat T^{(n)}\widehat T^{(n)})(\xi_2)
-\frac{3}{10}\partial_{\xi_2}^2\widehat T^{(n)}(\xi_2)\right]+O_{\mathrm{vac}}\left((\xi_1-\xi_2)^5\right)\Bigg].
\end{split}
\end{equation}
Extracting the coefficient of $\widehat T^{(n)}$ relies upon the vacuum relations
\begin{equation}\label{eq:torus-ope-ward-check}
\frac{\langle\widehat T^{(n)}(\xi)\sigma_n(\xi_1)
\overline\sigma_n(\xi_2)\rangle_{\mathbb C}}
{\langle\sigma_n(\xi_1)\overline\sigma_n(\xi_2)\rangle_{\mathbb C}}
=\frac{h_n(\xi_1-\xi_2)^2}
{(\xi-\xi_1)^2(\xi-\xi_2)^2},~
\langle\widehat T^{(n)}(\xi)\widehat T^{(n)}(0)\rangle_{\mathbb C}
=\frac{nc}{2\xi^4}.
\end{equation}
The parentheses bounding the fourth-order term signify local normal ordering. The bracketed series in \eqref{eq:torus-ope-vacuum} isolates the diagonal Virasoro vacuum family. Alternative primaries of the replicated theory, encompassing composite fields spanning distinct replicas, enter the complete OPE. The replicated spectrum and the chosen boundary condition govern these supplementary contributions. The leading identity singularity dominates the collision limit at fixed parameters $c$ and $n$, provided the formulation suppresses all nonidentity exchanges. For the reflected pair, the inherited mirror frame imposes a local coordinate reversal. The mirror relation enforces the identity
\begin{equation}\label{eq:torus-ope-mirror-frame}
-(\xi_{\mathrm I,1}-\xi_{\mathrm I,2})=\bar\xi_1-\bar\xi_2.
\end{equation}

Evaluating \eqref{eq:torus-ope-local} within the four-point block implements the fusion of the initial two insertions. Assuming a channel mediating an intermediate primary $\phi_p$ subject to a nonvanishing primary coupling, the formulation produces the descendant expansion
\begin{equation}\label{eq:torus-ope-sewing}
\begin{split}
\mathcal F^{(4)}_\alpha=&
\sum_{N=0}^{\infty}(\xi_1-\xi_2)^{h_p-2h_n+N}
\sum_{|I|=|J|=N}
\left[\langle p|L_{I'}L_{-J'}|p\rangle\right]^{-1}_{IJ}\\
&\times\frac{\langle p|L_J\sigma_n(1)\overline\sigma_n(0)|0\rangle}
{\langle p|\sigma_n(1)\overline\sigma_n(0)|0\rangle}
\mathcal F^{(3)}_\alpha\left[(L_{-I}\phi_p)(\xi_2),
\sigma_n^{\mathrm I}(\xi_{\mathrm I,1}),
\overline\sigma_n^{\mathrm I}(\xi_{\mathrm I,2})\right].
\end{split}
\end{equation}
The coefficient $C^{(2)}_{B^{\otimes n},\alpha}$ absorbs the primary coupling factored out of \eqref{eq:torus-ope-sewing}. The isolated three-point torus block preserves the residual handle and fusion data. The corresponding OPE governing the mirror pair adopts the inherited mirror frame. This geometric configuration precludes collapsing a finite-modulus torus block into a planar block \cite{Alkalaev:2022TorusBlocks}.

Under replica-diagonal gluing, we can exchange the identity in the pairing $(1,2)(3,4)$ and in the mirror pairing $(1,3)(2,4)$. The crossed pairing $(1,4)(2,3)$ generates the square of the replica cycle, precluding identity exchange for $n>2$. For $n=2$, the crossed permutation is trivial. Even when the replica permutations allow identity exchange, the sewing coefficient {$C^{(2)}_{B^{\otimes n},\alpha}$} of a given block in \eqref{eq:torus-ope-amplitude} may vanish. Its value also depends on the boundary condition and the remaining sewing data. The handle and puncture monodromies satisfy the fundamental-group relation governing the punctured torus, constrained by fixed basepaths and orientations.

\subsection{Large central charge and finite torus modulus}

At fixed $n>1$, the chiral conformal dimension of each twist field grows linearly with $c$, since
\begin{equation}\label{eq:torus-ope-heavy}
\frac{h_n}{nc}=\frac{1-n^{-2}}{24}.
\end{equation}
Assume the relevant torus blocks admit semiclassical exponentiation at fixed modulus,
\begin{equation}\label{eq:torus-ope-classical-block}
\mathcal F^{(4)}_\alpha
=\exp\left[-\frac{nc}{6}f_\alpha+o(c)\right].
\end{equation}
The four insertion positions, the torus modulus $i\beta/L_{\mathrm{eff};1}$, the intermediate chiral conformal dimensions, and the selected continuation path parameterize the functions $f_\alpha$. The corresponding torus monodromy problem dictates these functions; local OPE data leave them underdetermined \cite{Gerbershagen:2021TorusMonodromy}. The coefficients $C^{(2)}_{B^{\otimes n},\alpha}$ and $Z_{BB}$ exhibit exponential $c$-scaling, demanding strict retention during term-by-term comparison.

Postulate that the first derivatives of the $o(c)$ remainder preserve $o(c)$ scaling and that a level-two degenerate probe decouples from the heavy insertions as $c$ tends to infinity. We define $\psi(\xi)$ as the limiting ratio of the probed block at $\xi$ to the unprobed block. The torus Ward identity and the probe null-vector equation dictate the coupled system
\begin{equation}\label{eq:torus-ope-monodromy}
 \begin{split}
 0={}&\Bigg\{\partial_\xi^2+A_\alpha
 +\sum_{j=1}^{2}\Bigg[
 \frac{1-n^{-2}}{4}\wp(\xi-\xi_j)
 -\partial_{\xi_j}f_\alpha~\zeta(\xi-\xi_j)\\
 &+\frac{1-n^{-2}}{4}\wp(\xi-\xi_{\mathrm I,j})
 -\partial_{\xi_{\mathrm I,j}}f_\alpha~\zeta(\xi-\xi_{\mathrm I,j})
 \Bigg]\Bigg\}\psi(\xi),\\
 0={}&\sum_{j=1}^{2}
 \left(\partial_{\xi_j}f_\alpha
 +\partial_{\xi_{\mathrm I,j}}f_\alpha\right).
 \end{split}
\end{equation}
The Weierstrass functions exhibit periods $\beta$ and $iL_{\mathrm{eff};1}$. Differentiating the four independent chiral positions precedes the imposition of the mirror relation. The constant $A_\alpha$ absorbs the modulus derivative; local poles leave this parameter underdetermined. Translation invariance enforces the second constraint in \eqref{eq:torus-ope-monodromy}, rendering the projective connection doubly periodic. Evaluating a separating cycle around an exchanged primary of chiral conformal dimension $h_p$, the local indicial equation extracts the trace of the probe monodromy matrix $M_p$:
\begin{equation}\label{eq:torus-ope-monodromy-trace}
 \operatorname{Tr}M_p
 =-2\cos\left(\pi\sqrt{1-\frac{24h_p}{nc}}\right).
\end{equation}
 In \eqref{eq:torus-ope-monodromy-trace} we use a local plane frame. Isolating the block branch necessitates explicit specification of the handle cycles, local frames, and degeneration behavior. A trace evaluating to $+2$ provides insufficient constraints to reduce a monodromy matrix to the identity.

Within a designated channel, a sufficient condition for the block indexed by $\alpha_0$ to dominate the amplitude requires
\begin{equation}\label{eq:torus-ope-dominance}
 \sum_{\alpha\ne\alpha_0}
 \left|C^{(2)}_{B^{\otimes n},\alpha}\mathcal F^{(4)}_\alpha\right|
 \ll
 \left|C^{(2)}_{B^{\otimes n},\alpha_0}
 \mathcal F^{(4)}_{\alpha_0}\right|.
\end{equation}
The inequality~\eqref{eq:torus-ope-dominance} presumes absolute convergence. Enforcing this constraint strictly bounds the relative error of the reconstructed amplitude.
Extracting the leading fixed-$n$ entropy demands the relaxed condition
\begin{equation}
 \ln\mathcal G_n-\ln\left[
 \frac{C^{(2)}_{B^{\otimes n},\alpha_0}
 \mathcal F^{(4)}_{\alpha_0}}{Z_{BB}^{n}}\right]=o(c).
\end{equation}
The formulation restricts the logarithms to the continued nonvanishing branch and necessitates strict bounds on intermediate cancellations. Evaluating the von Neumann entropy forces the replica derivative of this difference at $n=1$ to maintain $o(c)$ scaling. This constraint imposes an independent postulate governing the spectrum, the boundary coefficients, and the insertion positions. A macroscopic central charge provides insufficient data to establish the required bound. Comparable contributions demand strict retention of their sum. At fixed $n>1$, vacuum-block dominance mandates inclusion of the complete semiclassical vacuum block alongside the associated descendants \cite{Hartman:2013mia,Sully:2020BCFT}. Taking the $n\to1$ limit dictates analytic continuation and exact regulation of the replica derivative applied to the omitted terms.

The local expansion isolates the full vacuum family from the identity term. The uninserted replicated stress tensor satisfies
\begin{equation}\label{eq:torus-ope-stress-mean}
 \langle\widehat T^{(n)}\rangle_{B^{\otimes n}}
 =-\frac{2\pi n}{L_{\mathrm{eff};1}}\partial_\beta\ln Z_{BB}.
\end{equation}
Subject to two vacuum-family OPEs, subtracting the product of one-point contributions within $\ln\mathcal G_n$ extracts the connected term
\begin{equation}\label{eq:torus-ope-stress-connected}
 \left(\frac{2h_n}{nc}\right)^2
 (\xi_1-\xi_2)^2(\xi_{\mathrm I,1}-\xi_{\mathrm I,2})^2
 \langle\widehat T^{(n)}(\xi_2)
 \widehat T^{(n)}(\xi_{\mathrm I,2})\rangle_{\mathrm{conn}}.
\end{equation}

The minus sign from the mirror map cancels in {$(\xi_{\mathrm I,1}-\xi_{\mathrm I,2})^2$}. At fixed $n>1$, the stress-tensor terms persist at order $c$. Even when the two insertions are close, these terms need not be negligible at large $c$. Alternative replicated primaries introduce supplementary corrections, following the logic established after \eqref{eq:torus-ope-vacuum}.

The uninserted annulus has the two channel representations
\begin{equation}\label{eq:torus-ope-annulus-channels}
 Z_{BB}=\sum_a|B_a|^2
 \chi_a\left(e^{-2\pi\beta/L_{\mathrm{eff};1}}\right)
 =\operatorname{Tr}_{\mathcal H_{BB}}
 e^{-\frac{2\pi L_{\mathrm{eff};1}}{\beta}(L_0-c/24)}.
\end{equation}
The first sum uses Ishibashi states normalized to give diagonal character
overlaps and includes sector multiplicities. The coefficients $B_a$ are
the boundary-state expansion coefficients in this basis. Its vacuum
character includes descendants in addition to the vacuum state.
For an elementary boundary condition with one open-channel vacuum and
$g_B=\langle0|B\rangle>0$, the vacuum ground-state terms in the two channels have
\begin{equation}
 \ln Z_{\mathrm{closed}}^{(0)}
 =2\ln g_B+\frac{\pi c\beta}{12L_{\mathrm{eff};1}},~
 \ln Z_{\mathrm{open}}^{(0)}
 =\frac{\pi cL_{\mathrm{eff};1}}{12\beta}.
\end{equation}
Assume that descendants, other sectors and saddle prefactors do not alter
the leading comparison of these two semiclassical saddles. Comparing
their exponents gives the BTZ condition
\begin{equation}\label{eq:torus-ope-btz-condition}
 \frac{L_{\mathrm{eff};1}}{\beta}
 -\frac{\beta}{L_{\mathrm{eff};1}}
 >\frac{24\ln g_B}{\pi c}.
\end{equation}
For $\ln g_B=o(c)$ and fixed $L_{\mathrm{eff};1}/\beta>1$, the
inequality holds at sufficiently large $c$. If $\ln g_B=O(c)$, the
 boundary entropy can shift the transition even as $c$ tends to infinity. Near the
transition, both saddles must be retained unless their full weights,
including subleading prefactors, establish dominance of one saddle. The comparison in~\eqref{eq:torus-ope-btz-condition}
concerns the uninserted normalization. It does not establish dominance of
an inserted or replicated block.

At fixed finite $L_{\mathrm{eff};1}/\beta$, the appropriate general
expression is~\eqref{eq:torus-ope-amplitude}. Relative to the vacuum,
an open-channel state of fixed chiral conformal dimension $h=O(1)$ propagating around the
spatial circle carries a factor $e^{-2\pi hL_{\mathrm{eff};1}/\beta}$.
For an inserted amplitude, the available propagation distance can be
shorter. At fixed $L_{\mathrm{eff};1}/\beta$, large $c$ does not by itself
make this factor vanish or bound the inserted matrix elements. The strip formulas below are therefore stated
under additional assumptions rather than inferred from the BTZ condition.

\subsection{Time evolution under the second $q$-M\"obius Hamiltonian}
\label{app:torus-ope-time}

We take $H_2$ with the same positive integer $q$ and cosine factor $\cos(2q\pi x/L)$ as
$H_1$ and use \eqref{eq:torus-time-envelope} for finite real $\theta_2$.
By \eqref{eq:qM-uniformizing-map}, the uniformized spatial coordinate $x_\xi(x)$ satisfies
\begin{equation}
 \cos\left(\frac{2q\pi x_\xi(x)}{L_{\mathrm{eff};1}}\right)
 =\frac{\cos(2q\pi x/L)-\tanh(2\theta_1)}
 {1-\tanh(2\theta_1)\cos(2q\pi x/L)}.
\end{equation}
Substitution into $f_2/f_1$ yields
\begin{equation}\label{eq:torus-time-optical-speed}
 \frac{f_2(x)}{f_1(x)}=
 \frac{\cosh(2\theta_1)}{\cosh(2\theta_2)}
 \left[\cosh(2\theta_1-2\theta_2)
 +\sinh(2\theta_1-2\theta_2)
 \cos\left(\frac{2q\pi x_\xi(x)}{L_{\mathrm{eff};1}}\right)\right].
\end{equation}
We continue the Euclidean operator conjugation
$e^{\tau_2H_2}Oe^{-\tau_2H_2}$ to $\tau_2=it$. The Ward identity gives
oppositely oriented real-space characteristics with speed $f_2(x)$.
Composing each characteristic with $dx_\xi/dx=1/f_1$ and using
\eqref{eq:torus-time-optical-speed} gives
\begin{equation}\label{eq:torus-time-characteristics}
 \begin{split}
 \partial_t\xi_j(t)
 &=i\frac{\cosh(2\theta_1)}{\cosh(2\theta_2)}
 \left[\cosh(2\theta_1-2\theta_2)
 +\sinh(2\theta_1-2\theta_2)
 \cosh\left(\frac{2q\pi\xi_j(t)}{L_{\mathrm{eff};1}}\right)\right],\\
 \partial_t\bar\xi_j(t)
 &=i\frac{\cosh(2\theta_1)}{\cosh(2\theta_2)}
 \left[\cosh(2\theta_1-2\theta_2)
 +\sinh(2\theta_1-2\theta_2)
 \cosh\left(\frac{2q\pi\bar\xi_j(t)}{L_{\mathrm{eff};1}}\right)\right],
 \end{split}
\end{equation}
with initial conditions and mirror prescription
\begin{equation}\label{eq:torus-time-punctures}
 \xi_j(0)=ix_\xi(X_j),~\bar\xi_j(0)=-ix_\xi(X_j),~
 \xi_{\mathrm I,j}(t)=\frac{\beta}{2}-\bar\xi_j(t).
\end{equation}
The two coordinates are continued independently and are generally not
complex conjugates at real $t$. We follow both coordinates continuously without reducing them modulo the spatial period and transport the mirror local frame. Equivalently, the two flows satisfy
\begin{equation}\label{eq:torus-time-mobius}
 \begin{split}
 \int_{iX_j}^{\xi^{-1}(\xi_j(t))}
 \frac{\dd w}{1-\tanh(2\theta_2)\cosh(2q\pi w/L)}&=it,\\
 \int_{-iX_j}^{\bar\xi^{-1}(\bar\xi_j(t))}
 \frac{\dd \bar w}{1-\tanh(2\theta_2)\cosh(2q\pi\bar w/L)}&=it.
 \end{split}
\end{equation}

We continue the inverse maps and the integration paths from $t=0$
along the endpoint trajectories. Differentiating
\eqref{eq:torus-time-characteristics} with respect to $X_j$ gives
\begin{equation}
 \partial_t\partial_{X_j}\xi_j(t)=
 i\frac{2q\pi\cosh(2\theta_1)}
 {L_{\mathrm{eff};1}\cosh(2\theta_2)}
 \sinh(2\theta_1-2\theta_2)
 \sinh\left(\frac{2q\pi\xi_j(t)}{L_{\mathrm{eff};1}}\right)
 \partial_{X_j}\xi_j(t),
\end{equation}
with the same equation for $\bar\xi_j$. On the physical trajectories,
the coefficient of each endpoint derivative is real. The endpoint
derivatives initially equal $i/f_1(X_j)$ for $\xi_j$ and
$-i/f_1(X_j)$ for $\bar\xi_j$.
For finite $\theta_1,\theta_2$, these linear equations preserve the
signs, giving
\begin{equation}\label{eq:torus-time-jacobians}
 \frac{\partial_{X_j}\xi_j(t)}{i}>0,~
 \frac{\partial_{X_j}\bar\xi_j(t)}{-i}>0.
\end{equation}
The product of the two factors is the primary-field Jacobian at endpoint
$X_j$. Doubling does not add another copy of that Jacobian. Unitarity
leaves $Z_{BB}$ unchanged, and the exact replica formula becomes
\begin{equation}\label{eq:torus-time-exact-replica}
 \begin{split}
 S_A^{(n)}(t)
 &=\frac{1}{1-n}\ln\left[
 \left(\prod_{j=1}^{2}\partial_{X_j}\xi_j(t)
 \partial_{X_j}\bar\xi_j(t)\right)^{h_n}\mathcal G_n(t)\right],\\
 \mathcal G_n(t)
 &=\frac{1}{Z_{BB}^{n}}\sum_\alpha
 C^{(2)}_{B^{\otimes n},\alpha}\mathcal F^{(4)}_\alpha
 \left(\xi_1(t),\xi_2(t),\xi_{\mathrm I,1}(t),\xi_{\mathrm I,2}(t);
 \beta,L_{\mathrm{eff};1}\right).
 \end{split}
\end{equation}
The common nonuniversal twist normalization is suppressed as in the main
text. The torus modulus and boundary coefficients remain fixed in the
transported block basis. Reexpansion in a different basis requires the
corresponding fusion and braiding transformations. Reducing each
insertion independently to a fundamental rectangle loses the transported
winding data. At $t=0$, the exact formula gives
\begin{equation}\label{eq:torus-ope-entropy-normalization}
 S_{A;\mathrm E}^{(n)}(0)=\frac{1}{1-n}\ln\left[
 \prod_{j=1}^{2}f_1(X_j)^{-2h_n}\mathcal G_n(0)\right].
\end{equation}
Indeed,
\begin{equation}\label{eq:torus-time-initial-check}
 \prod_{j=1}^{2}\partial_{X_j}\xi_j(0)
 \partial_{X_j}\bar\xi_j(0)=[f_1(X_1)f_1(X_2)]^{-2},
\end{equation}
which reproduces the initial-state conformal factor.

If a single transported block satisfies the logarithmic dominance
condition above, and the time derivative of the omitted logarithm is
$o(c)$, differentiation at fixed $n>1$ gives
\begin{equation}\label{eq:torus-time-accessory-growth}
 \begin{split}
 \frac{\dd S_A^{(n)}}{\dd t}={}&-\frac{h_n}{n-1}\frac{\dd}{\dd t}
 \ln\left[\prod_{j=1}^{2}\partial_{X_j}\xi_j(t)
 \partial_{X_j}\bar\xi_j(t)\right]+\frac{nc}{6(n-1)}\frac{\dd}{\dd t}f_\alpha
 (\xi_1,\xi_2,\xi_{\mathrm I,1},\xi_{\mathrm I,2})+o(c).
 \end{split}
\end{equation}
The derivative follows the continuous insertion path at fixed modulus.
Near a block transition, the competing terms must be retained.

For $0<X_1-X_2<L$, orientation preservation also gives
\begin{equation}\label{eq:torus-time-spacelike}
 0<-i[\xi_1(t)-\xi_2(t)]<L_{\mathrm{eff};1},~
 0<i[\bar\xi_1(t)-\bar\xi_2(t)]<L_{\mathrm{eff};1}.
\end{equation}
The two endpoint events are spacelike on the circle. Their values of
$t_\xi$ generally differ. If $\theta_2=0$, the flow is uniform in the
spatial coordinate $x$, so
$\xi_j(t)=ix_\xi(X_j+t)$ and
$\bar\xi_j(t)=-ix_\xi(X_j-t)$. If $H_2=H_1$,
\begin{equation}\label{eq:torus-time-matched}
 \xi_j(t)=i[t+x_\xi(X_j)],~
 \bar\xi_j(t)=i[t-x_\xi(X_j)],~
 \partial_{X_j}\xi_j(t)\partial_{X_j}\bar\xi_j(t)=f_1(X_j)^{-2}.
\end{equation}
The finite-$\beta$ state is generally not an eigenstate of $H_1$.
 From \eqref{eq:torus-time-matched} we therefore recover the global-quench
configuration in $(t_\xi,x_\xi)$.

\subsection{Strip channels in the multi-joining quench}
\label{app:torus-ope-time-limits}

We now state the additional conditions under which a torus expression
may be replaced by a strip expression. For a fixed sewing channel, we
follow the insertion coordinates continuously from $t=0$. A sufficient 
condition for a long segment free of insertions is
\begin{equation}\label{eq:torus-time-strip-window}
 L_{\mathrm{eff};1}-\left[
 \max_{j=1,2}\{-i\xi_j(t),i\bar\xi_j(t)\}
 -\min_{j=1,2}\{-i\xi_j(t),i\bar\xi_j(t)\}\right]\gg\beta.
\end{equation}
In addition, we assume that the sum of all excited-state contributions
propagating along this segment is suppressed after including their
inserted matrix elements. The sum includes descendants in the vacuum
module. The geometric condition by itself does not establish the weighted
suppression. The two positive chiral cutoffs at $X_j$ are $\partial_{X_j}\xi_j(t)/i$ and $\partial_{X_j}\bar\xi_j(t)/(-i)$, as in \eqref{eq:torus-time-jacobians}. Their geometric mean gives the endpoint cutoff in \eqref{eq:ee-holographic-candidates}. For the strip approximation, we take each chiral cutoff to be much smaller than $\beta$ and the absolute difference of the two endpoint coordinates for that chirality in the channel under consideration.
For the interval across $x_m$ in Section~\ref{sec:comparison-local-joining},
we fix $t$. For each map $F$ in
\eqref{eq:crossing-chiral-map}, the chiral cutoff is approximately $F'(X_j)$ 
if $F'(x)$ varies little over the UV cutoff length in the coordinate $x$ at $X_j$.
The difference of the mapped endpoint coordinates is
$F(X_1)-F(X_2)=\int_{X_2}^{X_1}F'(y) \dd y$.
For $\ell\sup_A|F''|/\inf_A F'\ll1$, the mean value theorem makes
$F'(y)/F'(x_m)$ uniformly close to one on $A$. Hence the ratio
of the mapped cutoff to $F(X_1)-F(X_2)$ is approximately $1/\ell$, and we approximate the thermal argument by
$\pi\ell F'(x_m)/\beta$ to the same relative accuracy.
Requiring both ratios to be small gives the lower and upper bounds
used in the short-interval expansion. For a uniform Taylor estimate,
take $\ell(\sup_A|F^{(k+1)}|/\inf_A F')^{1/k}\ll1$ for
$k=1,\ldots,4$ and $\pi\ell\sup_A F'/\beta\ll1$ for both maps.
Taylor's theorem applied to $F(X_1)-F(X_2)$, the endpoint Jacobians
and $\ln(\sinh z/z)$ bounds the remainder in
\eqref{eq:crossing-short-chiral-expansion} by a constant times the
fourth power of the largest of these dimensionless ratios. The strip
channel assumptions stated above apply separately.

In the controlled strip limit the exponential map is
\begin{equation}\label{eq:torus-ope-strip-map}
 \xi\longmapsto i e^{2\pi i\xi/\beta},~
 \bar\xi\longmapsto-i e^{-2\pi i\bar\xi/\beta}.
\end{equation}
The finite-circle identification multiplies each image by
$e^{-2\pi L_{\mathrm{eff};1}/\beta}$. Thus
 we cannot use \eqref{eq:torus-ope-strip-map} as a global map from the torus to the
plane. The strip four-point function follows only after the stated sewing
projection. At fixed $n>1$, the weaker condition needed for its entropy to
 agree with the torus result up to $o(c)$ is
\begin{equation}\label{eq:torus-ope-strip-control}
 \ln\mathcal G_n(t)-\ln\mathcal G_n^{\mathrm{strip}}(t)=o(c).
\end{equation}
Taking $n\to1$ additionally requires
$\partial_n[\ln\mathcal G_n(t)-\ln\mathcal G_n^{\mathrm{strip}}(t)]_{n=1}=o(c)$.
These conditions are not implied by the uninserted BTZ condition.

At $t=0$, the two strip cross-channel arguments and their alternative
channel expansions are
\begin{equation}\label{eq:torus-ope-cross-ratio}
 \tanh^2\left[\frac{\pi}{\beta}(x_\xi(X_1)-x_\xi(X_2))\right],~
 \operatorname{sech}^2\left[\frac{\pi}{\beta}(x_\xi(X_1)-x_\xi(X_2))\right].
\end{equation}
\begin{equation}\label{eq:torus-ope-strip-channels}
 \begin{split}
 \mathcal G_n^{\mathrm{strip}}(0)
 &=\left(\frac{\pi}{\beta}\right)^{4h_n}
 \operatorname{sech}^{4h_n}\left[\frac{\pi}{\beta}(x_\xi(X_1)-x_\xi(X_2))\right]\\
 &\times\sum_p a_{p,n}^{B}\mathcal V_{p,n}\left(\tanh^2\left[\frac{\pi}{\beta}(x_\xi(X_1)-x_\xi(X_2))\right]\right)\\
 &=\left(\frac{\pi}{\beta}\right)^{4h_n}
 \operatorname{sech}^{4h_n}\left[\frac{\pi}{\beta}(x_\xi(X_1)-x_\xi(X_2))\right]\\
 &\times\sum_b b_{b,n}^{B}\mathcal V_{b,n}\left(\operatorname{sech}^2\left[\frac{\pi}{\beta}(x_\xi(X_1)-x_\xi(X_2))\right]\right).
 \end{split}
\end{equation}
Here $\mathcal V_{p,n}$ denotes the sphere Virasoro block of central
charge $nc$ and external chiral conformal dimensions $h_n$. For either
cross ratio $x_{\mathrm{cr}}$ in \eqref{eq:torus-ope-cross-ratio}, we use the normalization
{$\mathcal V_{p,n}(x_{\mathrm{cr}})\sim x_{\mathrm{cr}}^{h_p-2h_n}$} as $x_{\mathrm{cr}}\to0$.
The two lines of~\eqref{eq:torus-ope-strip-channels} decompose the same
amplitude. Their coefficients include the boundary OPE data and the
replica and mirror-frame conventions. With the identity normalization
used in the main text,
\begin{equation}\label{eq:torus-ope-identity-coefficients}
 a_{0,n}^{B}=1,~b_{0,n}^{B}=g_B^{2(1-n)}.
\end{equation}
The second coefficient follows from the regulated boundary twist
one-point function \cite{Sully:2020BCFT}.

For fixed $c,n$, a nonzero identity coefficient and a gap above the
identity imply
\begin{equation}\label{eq:torus-ope-collision-limits}
 \begin{split}
 \mathcal G_n^{\mathrm{strip}}(0)
 &\sim\left[\frac{\pi}{\beta\sinh\left(\frac{\pi}{\beta}
 [x_\xi(X_1)-x_\xi(X_2)]\right)}\right]^{4h_n},
 ~([x_\xi(X_1)-x_\xi(X_2)]/\beta\to0),\\
 \mathcal G_n^{\mathrm{strip}}(0)
 &\sim g_B^{2(1-n)}\left(\frac{\pi}{\beta}\right)^{4h_n},
 ~([x_\xi(X_1)-x_\xi(X_2)]/\beta\to\infty).
 \end{split}
\end{equation}
A simultaneous large-$c$ limit needs uniform control of the weighted
remainder. For finite cross ratio, even vacuum-block dominance does not
allow the replacement of the full block by its leading OPE power. To see
this explicitly, the sphere vacuum block obeys
\begin{equation}\label{eq:torus-ope-sphere-vacuum}
 \begin{aligned}
 \mathcal V_{0,n}(x_{\mathrm{cr}})&=x_{\mathrm{cr}}^{-2h_n}
 \left[1+\frac{2h_n^2}{nc}x_{\mathrm{cr}}^2+O(x_{\mathrm{cr}}^3)\right],\\
 \ln\mathcal V_{0,n}(x_{\mathrm{cr}})
 &=-\frac{nc}{6}f_0\left(\frac{h_n}{nc},x_{\mathrm{cr}}\right)+o(c).
 \end{aligned}
\end{equation}

The first expansion is at fixed $c,n$ and small $x_{\mathrm{cr}}$. The second is the
separate fixed-$n$ semiclassical limit. Since $h_n=O(c)$ at fixed
$n>1$, the complete $f_0$ is needed at a generic cross ratio.

For real $t$ in the same controlled strip channel, the two sphere-block
arguments in~\eqref{eq:torus-ope-strip-channels} become, respectively,
\begin{equation}\label{eq:torus-time-cross-ratio}
 \frac{\sin[\pi(\xi_1-\xi_2)/\beta]
 \sin[\pi(\bar\xi_1-\bar\xi_2)/\beta]}
 {\cos[\pi(\xi_1+\bar\xi_2)/\beta]
 \cos[\pi(\xi_2+\bar\xi_1)/\beta]},~
 \frac{\prod_{j=1}^{2}\cos[\pi(\xi_j+\bar\xi_j)/\beta]}
 {\cos[\pi(\xi_1+\bar\xi_2)/\beta]
 \cos[\pi(\xi_2+\bar\xi_1)/\beta]}.
\end{equation}
All coordinates in~\eqref{eq:torus-time-cross-ratio} are evaluated at
$t$. The two ratios sum to one because
\begin{equation}\label{eq:torus-time-kernels}
 \begin{split}
 &\cos\left[\frac{\pi(\xi_1+\bar\xi_2)}{\beta}\right]
 \cos\left[\frac{\pi(\xi_2+\bar\xi_1)}{\beta}\right]\\
 &{}=\sin\left[\frac{\pi(\xi_1-\xi_2)}{\beta}\right]
 \sin\left[\frac{\pi(\bar\xi_1-\bar\xi_2)}{\beta}\right]
 +\prod_{j=1}^{2}\cos\left[\frac{\pi(\xi_j+\bar\xi_j)}{\beta}\right].
 \end{split}
\end{equation}
The inequalities
\eqref{eq:torus-time-spacelike} place both ratios between zero and one
on the continued Euclidean strip branch. The time-dependent strip
amplitude is
\begin{equation}\label{eq:torus-time-strip-blocks}
 \begin{split}
 \mathcal G_n^{\mathrm{strip}}(t)
 & =\left(\frac{\pi}{\beta}\right)^{4h_n}
 \left[\cos\left(\frac{\pi(\xi_1+\bar\xi_2)}{\beta}\right)
 \cos\left(\frac{\pi(\xi_2+\bar\xi_1)}{\beta}\right)
 \right]^{-2h_n}\\
 &\times\sum_p a_{p,n}^{B}\mathcal V_{p,n}\left(
 \frac{\sin[\pi(\xi_1-\xi_2)/\beta]\sin[\pi(\bar\xi_1-\bar\xi_2)/\beta]}
 {\cos[\pi(\xi_1+\bar\xi_2)/\beta]\cos[\pi(\xi_2+\bar\xi_1)/\beta]}\right)\\
 & =\left(\frac{\pi}{\beta}\right)^{4h_n}
 \left[\cos\left(\frac{\pi(\xi_1+\bar\xi_2)}{\beta}\right)
 \cos\left(\frac{\pi(\xi_2+\bar\xi_1)}{\beta}\right)
 \right]^{-2h_n}\\
 &\times\sum_b b_{b,n}^{B}\mathcal V_{b,n}\left(
 \frac{\prod_{j=1}^{2}\cos[\pi(\xi_j+\bar\xi_j)/\beta]}
 {\cos[\pi(\xi_1+\bar\xi_2)/\beta]\cos[\pi(\xi_2+\bar\xi_1)/\beta]}\right).
 \end{split}
\end{equation}
The two lines are alternative expansions with the coefficients in
\eqref{eq:torus-ope-strip-channels}. The strip expression does not remove
the winding data of the finite torus amplitude. At fixed $c,n$, the first
channel has the identity OPE limit
\begin{equation}\label{eq:torus-time-ope-limits}
 \mathcal G_n^{\mathrm{strip}}(t)\sim
 \left[\left(\frac{\beta}{\pi}\right)^2
 \sin\left(\frac{\pi(\xi_1-\xi_2)}{\beta}\right)
 \sin\left(\frac{\pi(\bar\xi_1-\bar\xi_2)}{\beta}\right)\right]^{-2h_n}
\end{equation}
when the first ratio in~\eqref{eq:torus-time-cross-ratio} tends to zero.
When the second ratio tends to zero, the mirror identity gives
\begin{equation}
 \mathcal G_n^{\mathrm{strip}}(t)\sim g_B^{2(1-n)}
 \left[\left(\frac{\beta}{\pi}\right)^2
 \prod_{j=1}^{2}\cos\left(\frac{\pi(\xi_j+\bar\xi_j)}{\beta}\right)
 \right]^{-2h_n}.
\end{equation}
Both limits require the corresponding identity coefficient and a gap
above the identity. Uniform control is again needed in a joint large-$c$
and collision limit.

 To compute the von Neumann entropy up to $o(c)$, we assume \eqref{eq:torus-ope-strip-control} continues smoothly to $n=1$ with control of one replica derivative. To select between the two channels we make a separate large-$c$ assumption \cite{Hartman:2013mia,Sully:2020BCFT}. Let $V_{i,n}$ be the full coefficient-weighted vacuum contribution in channel $i$, including its prefactor in \eqref{eq:torus-time-strip-blocks}. We assume the two $V_{i,n}$ are real and positive near $n=1$ on the continued Euclidean branch. Away from a crossing we require
\begin{equation}
 \left.\partial_n \left[\ln\mathcal G_n^{\mathrm{strip}}-
 \max_{i=1,2}\ln V_{i,n}\right]\right|_{n=1^+}=o(c).
\end{equation}
With the common replica normalization $\mathcal G_1^{\mathrm{strip}}=V_{i,1}=1$, the minus sign in the entropy selects the smaller of the two candidate entropies. At a crossing the continued candidates agree. The same formula holds at the crossing if the limiting entropy divided by $c$ is continuous there. For each of the two fixed cross ratios $x_{\mathrm{cr}}\in(0,1)$, we must also control the error incurred when replacing the finite-$c$ vacuum block by its classical limit in \eqref{eq:torus-ope-sphere-vacuum}. We require
\begin{equation}
 \left.\partial_n \left[\ln \mathcal V_{0,n}(x_{\mathrm{cr}})
 +\frac{nc}{6}f_0 \left(\frac{1-n^{-2}}{24},x_{\mathrm{cr}}\right)\right]\right|_{n=1^+}=o(c).
\end{equation}

In the classical block the normalization $x_{\mathrm{cr}}^{-2h_n}$ gives the term linear in $n-1$. The descendant terms start at second order in $h_n/(nc)$ \cite{Hartman:2013mia}. With the derivative bounds above, the expansion
{$f_0((1-n^{-2})/24,x_{\mathrm{cr}})=(n-1)\ln x_{\mathrm{cr}}+O((n-1)^2)$} gives
\begin{equation}\label{eq:torus-time-von-neumann}
 \begin{split}
 S_A(t)=\min\left\{\begin{aligned}
 &\frac c6\ln\left[
 \frac{\beta^2\sin\left(\frac{\pi(\xi_1-\xi_2)}{\beta}\right)
 \sin\left(\frac{\pi(\bar\xi_1-\bar\xi_2)}{\beta}\right)}
 {\pi^2
 \sqrt{\prod_{j=1}^{2}\partial_{X_j}\xi_j\partial_{X_j}\bar\xi_j}}
 \right],\\
 &\frac c6\ln\left[
 \frac{\beta^2\prod_{j=1}^{2}
 \cos\left(\frac{\pi(\xi_j+\bar\xi_j)}{\beta}\right)}
 {\pi^2
 \sqrt{\prod_{j=1}^{2}\partial_{X_j}\xi_j\partial_{X_j}\bar\xi_j}}
 \right]+2\ln g_B
 \end{aligned}\right\}+o(c).
 \end{split}
\end{equation}
The candidate transition satisfies
\begin{equation}\label{eq:torus-time-transition}
 \frac{\sin[\pi(\xi_1-\xi_2)/\beta]
 \sin[\pi(\bar\xi_1-\bar\xi_2)/\beta]}
 {\prod_{j=1}^{2}\cos[\pi(\xi_j+\bar\xi_j)/\beta]}
 =g_B^{12/c}.
\end{equation}
At fixed $n>1$, the entropy and its possible transitions depend on the full coefficient-weighted blocks. The near-$n=1$ calculation does not determine them. If $\ln g_B=O(1)$, other $O(1)$
contributions are also needed to resolve the transition at that order. On the finite circle, the complementary
connected channel replaces both coordinate differences at once,
\begin{equation}\label{eq:torus-time-complement}
 \begin{split}
 -i(\xi_1-\xi_2)&\longmapsto L_{\mathrm{eff};1}+i(\xi_1-\xi_2),\\
 i(\bar\xi_1-\bar\xi_2)&\longmapsto L_{\mathrm{eff};1}-i(\bar\xi_1-\bar\xi_2).
 \end{split}
\end{equation}
The two replacements describe the same complementary interval and cannot be minimized independently. Each complementary or winding candidate requires its own controlled sewing or saddle description. At finite $L_{\mathrm{eff};1}/\beta$, the candidates in
\eqref{eq:ee-holographic-entropy} follow from analytic continuation of the Euclidean geodesic lengths in the specified BTZ/end-of-the-world-brane saddle of Sections~\ref{sec:entanglement-time-evolution} and~\ref{sec:comparison-local-joining}.

 At $t=0$, we obtain from \eqref{eq:torus-time-von-neumann}
\begin{equation}\label{eq:torus-ope-von-neumann}
 \begin{split}
 S_A(0)=\min\Bigg\{&\frac c3\ln\left[
 \frac{\beta\sqrt{f_1(X_1)f_1(X_2)}}{\pi}
 \sinh\left(\frac{\pi[x_\xi(X_1)-x_\xi(X_2)]}{\beta}\right)
 \right],\\&\frac c3\ln\left[
 \frac{\beta\sqrt{f_1(X_1)f_1(X_2)}}{\pi}
 \right]+2\ln g_B\Bigg\}+o(c).
 \end{split}
\end{equation}
For $H_2=H_1$, the disconnected candidate contains
$(c/3)\ln\cosh(2\pi t/\beta)$ in addition to a constant. For this
choice of endpoint coordinates, we rewrite \eqref{eq:torus-time-strip-window} as
$L_{\mathrm{eff};1}-x_\xi(X_1)+x_\xi(X_2)-2|t|\gg\beta$.
Thus a large initial circumference alone does not control this strip
channel at arbitrarily late times.

For $\beta/L_{\mathrm{eff};1}\to\infty$ at fixed $t$, assume the
regulated inserted matrix elements are controlled and the preparation
state projects onto the $H_1$ ground state. The vacuum-cylinder two-point
function at $t=0$ is
\begin{equation}\label{eq:torus-ope-low-temperature}
 \mathcal G_n(0)\sim
 \left[\frac{\pi}{L_{\mathrm{eff};1}
 \sin\left(\frac{\pi d_\xi}{L_{\mathrm{eff};1}}\right)}
 \right]^{4h_n}.
\end{equation}
We have used the uniformized endpoint distance $d_\xi$ since the sine is unchanged when we exchange $A$ and {$\overline A$}. The factors of $g_B$ cancel against the state normalization. At general
$t$, the vacuum-cylinder two-point function and the endpoint Jacobians give
\begin{equation}\label{eq:torus-time-vacuum-circle}
 S_A^{(n)}(t)\sim\frac{c(n+1)}{12n}\ln\left[
 \frac{L_{\mathrm{eff};1}^2
 \sin\left(\frac{\pi(\xi_1-\xi_2)}{iL_{\mathrm{eff};1}}\right)
 \sin\left(\frac{\pi(\bar\xi_1-\bar\xi_2)}{-iL_{\mathrm{eff};1}}\right)}
 {\pi^2
 \sqrt{\prod_{j=1}^{2}\partial_{X_j}\xi_j\partial_{X_j}\bar\xi_j}}\right].
\end{equation}
 We can take this limit at fixed $c$. For $q=1$ both
Hamiltonians are generated by global conformal transformations and the
projected vacuum is invariant up to a phase. For $q>1$ and
$\theta_2\ne\theta_1$, the transformed evolution contains a nonzero
$L_{-q}$ component, with
$\|L_{-q}|0\rangle\|^2=cq(q^2-1)/12>0$, so the projected state can
evolve. It is stationary when $H_2=H_1$.

 After one period $P$, the positions $\xi_j$ and $\bar\xi_j$ continued from $t=0$ satisfy
\begin{equation}\label{eq:torus-time-winding}
 \xi_j(t+P)
 =\xi_j(t)+\frac{iL_{\mathrm{eff};1}}q,~
 \bar\xi_j(t+P)
 =\bar\xi_j(t)+\frac{iL_{\mathrm{eff};1}}q.
\end{equation}

The mirrors shift by $-iL_{\mathrm{eff};1}/q$. The two chiral endpoint
differences, the endpoint derivatives and the projective M\"obius
transformation are unchanged under {$t\to t+P$}.
 We thus recover the same entropy in \eqref{eq:torus-time-vacuum-circle} after one period
in the strict vacuum projection. At finite $\beta$, the torus blocks
can have nontrivial monodromy, so the full correlator need not recur.

In the finite-time $q$-SSD limit $\theta_2\to+\infty$, for an endpoint in the interior of a cell, the inverse maps $\xi^{-1}$ and $\bar\xi^{-1}$ defined by \eqref{eq:qM-uniformizing-map} give
\begin{equation}\label{eq:torus-time-ssd}
 \begin{split}
 \cot\left[\frac{q\pi}{L}\frac{\xi^{-1}(\xi_j(t))}{i}\right]
 &=\cot\left(\frac{q\pi X_j}{L}\right)-\frac{2q\pi t}{L},\\
 \cot\left[\frac{q\pi}{L}\frac{\bar\xi^{-1}(\bar\xi_j(t))}{-i}\right]
 &=\cot\left(\frac{q\pi X_j}{L}\right)+\frac{2q\pi t}{L}.
 \end{split}
\end{equation}
For $x_m<X_j<x_{m+1}$ the real trajectories stay in $(x_m,x_{m+1})$ at every finite $t$. At each joining point $x_m$, $f_2$ vanishes and the flow fixes $x_m$. The travel time from the cell interior to $x_m$ diverges. The endpoint derivatives there follow from \eqref{eq:ee-general-flow}. Late-time and strip
approximations require separate control in this limit.

At fixed finite $c$, the joining points $x_m$ and $x_{m+1}$ are stationary and their flow derivatives remain one. The positions $\xi_j$ and $\bar\xi_j$, the mirror positions, and the factors in \eqref{eq:torus-time-exact-replica} are time independent. With the same conformal cutoff at both times, $S_{[x_m,x_{m+1})}(t)=S_{[x_m,x_{m+1})}(0)$ holds exactly for finite $\beta$ and $\theta_1$.

For endpoints in cell interiors, we take the continuum limit for entropy differences at each finite $t$ with all physical lengths held fixed before taking $t\to\infty$. We use the same twist normalization at both times. Differentiating \eqref{eq:torus-time-ssd} with respect to $X_j$ and using $x_\xi'(x)=1/f_1(x)$ gives, as $t\to\infty$,
\begin{equation}\label{eq:app-ssd-jacobian-limit}
\lim_{t\to\infty}t^2\frac{\partial_{X_j}\xi_j(t)}{i}
=\lim_{t\to\infty}t^2\frac{\partial_{X_j}\bar\xi_j(t)}{-i}
=\frac{L^2\csc^2(q\pi X_j/L)}{4q^2\pi^2[1-\tanh(2\theta_1)]}.
\end{equation}
For endpoints in one cell ($x_m<X_2<X_1<x_{m+1}$), integrating \eqref{eq:app-ssd-jacobian-limit} over $[X_2,X_1]$ yields
\begin{equation}\label{eq:app-ssd-same-cell-ratio}
\lim_{t\to\infty}
\frac{-i[\xi_1(t)-\xi_2(t)]}
{\sqrt{[\partial_{X_1}\xi_1(t)/i][\partial_{X_2}\xi_2(t)/i]}}
=\lim_{t\to\infty}
\frac{i[\bar\xi_1(t)-\bar\xi_2(t)]}
{\sqrt{[\partial_{X_1}\bar\xi_1(t)/(-i)][\partial_{X_2}\bar\xi_2(t)/(-i)]}}
=\frac{L}{q\pi}\sin\left[\frac{q\pi(X_1-X_2)}{L}\right].
\end{equation}
Assume a convergent local twist OPE with a unique identity, a positive gap, and finite normalized local matrix elements \cite{2004JSMTE..06..002C}. After extracting the identity singularity, also assume that the remaining factor tends to one and that its logarithmic replica derivative tends to zero at $n=1^+$. The local identity OPE in \eqref{eq:torus-ope-vacuum} pairs the two insertions within each chirality. Its product with the Jacobians in \eqref{eq:torus-time-exact-replica} contains the two ratios in \eqref{eq:app-ssd-same-cell-ratio}, each raised to $-2h_n$. Since $h'_1=c/12$ by \eqref{eq:torus-ope-replica-data}, the negative replica derivative gives the vacuum entanglement entropy $(c/3)\ln[(L/(q\pi))\sin(q\pi(X_1-X_2)/L)]$ on a circle of circumference $L/q$, up to a term tending to zero at fixed $c$.

For endpoints in different cells on the circle, assume that the continued normalized torus amplitude $\mathcal G_n(t)$ has a finite nonzero limit for $n$ near one and that $\partial_n\ln\mathcal G_n(t)|_{n=1^+}$ has a finite limit. Its contribution to the entropy is then bounded. The four real chiral Jacobians in \eqref{eq:app-ssd-jacobian-limit} are proportional to $t^{-2}$. The logarithm of their product is $-8\ln(qt/L)+O(1)$. Multiplication by $-h'_1$ gives $S_A(t)-S_A(0)=(2c/3)\ln(qt/L)+O(1)$ at fixed $c$. The bounded contribution depends on the preparation and the endpoints.

For fixed $q\geq2$ and $\theta_1\gg1$, take the regime \eqref{eq:AMQ-parameter-region}
and keep the endpoints a fixed positive fraction of a cell away from the
joining points $x_m$. By \eqref{eq:AMQ-same-cell-distance} and
\eqref{eq:cell-edge-optical-distance}, the uniformized endpoint distance at $t=0$ satisfies
\begin{equation}\label{eq:torus-ope-amq-window}
 d_\xi\ll\beta\quad\text{(same cell)},\quad d_\xi\gg\beta\quad\text{(different cells)}.
\end{equation}
Indeed, for endpoints in the same cell, the interval between them within that cell
has length of order $L/q$ or less in $x_\xi$. For endpoints in different cells,
both $A$ and {$\overline A$} contain at least one joining point, with a neighborhood
of length asymptotic to $L_{\mathrm{eff};1}/q$ in $x_\xi$. For endpoints near a joining point,
we evaluate $d_\xi$ using \eqref{eq:initial-optical-separation}. In all cases, we impose \eqref{eq:AMQ-local-UV-condition} at both endpoints.
The limits in \eqref{eq:torus-ope-amq-window} specify the two OPE regimes.
The BTZ saddle has a separate condition. The spatial period of the torus remains
$L_{\mathrm{eff};1}$, and the OPE limits do not imply exact factorization into $q$ pieces.

\section{Interior geodesic length in the one-sided BTZ black hole}
\label{app:gravity-interior-length}

We compute the interior geodesic length $d_{\mathrm{interior}}(t,x)$ of Section~\ref{sec:gravity-interior} by locating the intersections of the spacelike geodesic with the future horizon and the end-of-the-world brane $Q$. We work in the classical, nonrotating BTZ saddle at large central charge $c$ and $\beta\ll L_{\mathrm{eff};1}$, with the conventions of Section~\ref{sec:gravity-duals}. The horizon lies at $r_H=2\pi/\beta$, where the Euclidean preparation parameter $\beta>0$ equals the inverse Hawking temperature of this saddle. The right exterior has metric
\begin{equation}\label{eq:app-interior-exterior}
\frac{\dd s^2}{R_{\mathrm{AdS}}^2}=-(r^2-r_H^2)\dd t_\xi^2+\frac{\dd r^2}{r^2-r_H^2}+r^2\dd x_\xi^2,
 \quad r>r_H,\quad x_\xi\sim x_\xi+L_{\mathrm{eff};1}.
\end{equation}
One endpoint of the geodesic is a specified event on this boundary and the other can move freely on $Q$. We choose the branch with zero angular winding. We compute $d_{\mathrm{interior}}$ on this branch independently of which geodesic gives the entropy of a particular interval.

The event $(t,x)$ fixes the BTZ boundary anchor $(t_\xi,x_\xi)$. We use the envelopes $f_1$ and $f_2$ in \eqref{eq:qM-H1} and \eqref{eq:torus-time-envelope} with finite $\theta_i$. We follow the two characteristics from the same $x$ to $\Phi_{\pm t}(x)$ on the real line, keeping track of each winding around the circle. By \eqref{eq:gravity-characteristics}, the half-difference of $x_\xi(\Phi_t(x))$ and $x_\xi(\Phi_{-t}(x))$ gives $t_\xi(t,x)$, and their half-sum gives the uniformized spatial coordinate $x_\xi(t,x)$. Substituting \eqref{eq:preparation-real-coordinates}, we obtain
\begin{equation}\label{eq:app-interior-anchor}
 \begin{aligned}
 &\int_x^{\Phi_{\pm t}(x)}\frac{\dd y}{f_2(y)}=\pm t,\\
 &t_\xi(t,x)=\frac12\int_{\Phi_{-t}(x)}^{\Phi_t(x)}\frac{\dd y}{f_1(y)},\\
 &x_\xi(t,x)=\frac12\left[\int_0^{\Phi_t(x)}\frac{\dd y}{f_1(y)}
                   +\int_0^{\Phi_{-t}(x)}\frac{\dd y}{f_1(y)}\right].
 \end{aligned}
\end{equation}

Both envelopes are positive. Thus $\Phi_{-t}(x)\le x\le\Phi_t(x)$ for $t\ge0$, and the anchor has $t_\xi(t,x)\ge0$.

To locate the horizon crossing, we first extend the metric through $r=r_H$. Radial null curves in \eqref{eq:app-interior-exterior} satisfy $\dd t_\xi=\pm\dd r/(r^2-r_H^2)$. The radial primitive vanishing at infinity is $(2r_H)^{-1}\ln[(r-r_H)/(r+r_H)]$. Exponentiating the two null coordinates gives
\begin{equation}\label{eq:app-interior-null}
 U=-e^{-r_Ht_\xi}\sqrt{\frac{r-r_H}{r+r_H}},\quad
 V=e^{r_Ht_\xi}\sqrt{\frac{r-r_H}{r+r_H}},\quad
 \frac{r}{r_H}=\frac{1-UV}{1+UV}.
\end{equation}
The logarithmic differentials are $\dd U/U=-r_H\dd t_\xi+r_H\dd r/(r^2-r_H^2)$ and $\dd V/V=r_H\dd t_\xi+r_H\dd r/(r^2-r_H^2)$. Their product gives the regular metric
\begin{equation}\label{eq:app-interior-kruskal}
\frac{\dd s^2}{R_{\mathrm{AdS}}^2}=\frac{-4\dd U\dd V+r_H^2(1-UV)^2\dd x_\xi^2}{(1+UV)^2}.
\end{equation}
The right exterior has $U<0<V$ and its conformal boundary lies at $UV=-1$. The anchor there has $(U,V)=(-e^{-r_Ht_\xi(t,x)},e^{r_Ht_\xi(t,x)})$. Following an ingoing null ray toward the future at fixed $V>0$ reaches $U=0$. Thus a point on the right future horizon has $U=0$, with $V$ fixing its position along the horizon. The reflected future horizon has $V=0$, $U\ge0$. At a crossing with $V>0$, we find from \eqref{eq:app-interior-null} $e^{2r_Ht_\xi}=-V/U\to\infty$ as $U\to0^-$ from the exterior. Inserting $r=r_H$ at finite static time would give a point on the bifurcation circle $U=V=0$.

In the pure-tension model with zero boundary entropy and no induced gravity on $Q$, the brane is tensionless. The one-sided geometry is the half $V\ge U$ of the doubled black hole bounded by the fixed surface $U=V$ of the reflection $U\leftrightarrow V$~\cite{Hartman:2013qma}. Let $s$ be signed proper length, with $s=0$ on $Q$ and $s$ increasing toward the right boundary. A dot denotes differentiation with respect to $s$. To vary the length, first fix the outer endpoint at a large radial cutoff. Let $X(s)$ be the curve, with $g(\dot X,\dot X)=1$ on the unvaried curve. Varying the square-root length functional and integrating by parts gives
\begin{equation}
 \delta\int_Q^{\mathrm{cutoff}}\sqrt{g(\dot X,\dot X)} \dd s
 =\left.g(\dot X,\delta X)\right|_Q^{\mathrm{cutoff}}
  -\int_Q^{\mathrm{cutoff}}g(\nabla_s\dot X,\delta X) \dd s ,
\end{equation}
where $\nabla_s$ denotes the covariant derivative along the curve. Variations supported away from the endpoints give the geodesic equation $\nabla_s\dot X=0$. At the fixed endpoint $\delta X=0$. At $Q$, $\delta X$ can be any tangent vector to the brane. The remaining boundary term therefore requires the geodesic to meet $Q$ orthogonally. The same condition holds when the fixed endpoint is taken to the conformal boundary. In particular, $\partial_{x_\xi}$ is tangent to $Q$. Its contraction {$R_{\mathrm{AdS}}^2r^2\dot x_\xi$} with the geodesic tangent vanishes at $s=0$ and is conserved because the metric is independent of $x_\xi$. The geodesic therefore has constant $x_\xi$ on its regular branch. We choose the origin of $x_\xi$ so that the geodesic lies at $x_\xi=0$. Reflection reverses its normal at $Q$, so continuing to $s<0$ extends the curve smoothly to the image anchor at the same value of $x_\xi$. The two anchors have the same future-directed boundary time. The static Killing field has opposite time orientations in the two exteriors.

We solve the geodesic equation in the embedding space of the AdS covering geometry. Write $Y=(Y_{-1},Y_0,Y_1,Y_2)$ in $\mathbb R^{2,2}$ with inner product of signature $(-,-,+,+)$. We use dimensionless embedding coordinates with $Y\cdot Y=-1$ and {$\dd s^2=R_{\mathrm{AdS}}^2 \dd Y\cdot\dd Y$}. We use the embedding in App.~B of \cite{Hartman:2013qma} with the orientation of $Y_2$ reversed. The right exterior is parametrized by
\begin{equation}\label{eq:app-interior-embedding}
 \begin{aligned}
 (Y_{-1},Y_2)&=\frac{r}{r_H}
       \big(\cosh(r_Hx_\xi),\sinh(r_Hx_\xi)\big),\\
 (Y_0,Y_1)&=\sqrt{r^2/r_H^2-1}
       \big(\sinh(r_Ht_\xi),\cosh(r_Ht_\xi)\big).
 \end{aligned}
\end{equation}
The two pairs contribute $-r^2/r_H^2$ and $r^2/r_H^2-1$ to $Y\cdot Y$. Differentiating each pair gives
\begin{equation}
 \begin{aligned}
 -\dd Y_{-1}^2+\dd Y_2^2&=-\frac{\dd r^2}{r_H^2}+r^2\dd x_\xi^2,\\
 -\dd Y_0^2+\dd Y_1^2&=
 \frac{r^2\dd r^2}{r_H^2(r^2-r_H^2)}-(r^2-r_H^2)\dd t_\xi^2.
 \end{aligned}
\end{equation}
 Multiplying their sum by $R_{\mathrm{AdS}}^2$, we recover \eqref{eq:app-interior-exterior}. On the slice $x_\xi=0$ one has $Y_2=0$. Dividing $Y_0\mp Y_1$ by $1+Y_{-1}=1+r/r_H$ in \eqref{eq:app-interior-embedding} gives the Kruskal coordinates \eqref{eq:app-interior-null},
\begin{equation}\label{eq:app-interior-embedding-null}
 U=\frac{Y_0-Y_1}{1+Y_{-1}},\quad V=\frac{Y_0+Y_1}{1+Y_{-1}}.
\end{equation}
These relations extend across the horizon. In particular $Y_{-1}=(1-UV)/(1+UV)=r/r_H$ on this slice, as follows from $Y\cdot Y=-1$. Reflection changes the sign of $Y_1$, and its fixed surface $Q$ has $Y_1=0$. The vector $(0,0,1,0)$ is tangent to the hyperboloid at $Q$, has unit norm with respect to the embedding inner product and points toward $V>U$. We thus have {$R_{\mathrm{AdS}}\dot Y(0)=(0,0,1,0)$}.

In \eqref{eq:app-interior-embedding}, $t_\xi$ is the static time coordinate of a bulk point. In the following solution $t_\xi$ denotes the fixed boundary value $t_\xi(t,x)$. Dividing the right exterior embedding by $r/r_H$ at the anchor and taking $r\to\infty$ gives its boundary null ray. Reflection gives the other ray. In the coordinate order fixed above, the two rays have representatives
\begin{equation}
 \big(1,\sinh(r_Ht_\xi), \pm\cosh(r_Ht_\xi),0\big),
\end{equation}
with the plus sign on the physical side. Along a proper-length parametrized spacelike geodesic {$\dot Y\cdot\dot Y=1/R_{\mathrm{AdS}}^2$}, and its ambient acceleration has vanishing projection onto the hyperboloid's tangent space. It is therefore parallel to the normal $Y$. Differentiating $Y\cdot Y=-1$ gives $Y\cdot\dot Y=0$ and then {$Y\cdot\ddot Y=-1/R_{\mathrm{AdS}}^2$}. These identities fix the geodesic equation and its solution with the initial normal at $Q$,
\begin{equation}
R_{\mathrm{AdS}}^2\ddot Y=Y,\quad
 Y(s)=Y(0)\cosh \left(\frac{s}{R_{\mathrm{AdS}}}\right)
 +(0,0,1,0)\sinh \left(\frac{s}{R_{\mathrm{AdS}}}\right).
\end{equation}
Both $Y_{-1}$ and $Y_0$ are proportional to {$\cosh(s/R_{\mathrm{AdS}})$}, so their ratio at $s=0$ equals the ratio $Y_0/Y_{-1}=\sinh(r_Ht_\xi)$ on the right boundary ray. At the brane, $Y_1(0)=Y_2(0)=0$, and the constraint reduces to $Y_{-1}(0)^2+Y_0(0)^2=1$. Taking $Y_{-1}(0)>0$ on the branch connected to the anchor fixes the complete trajectory,
\begin{equation}\label{eq:app-interior-geodesic}
Y(s)=\left(\frac{\cosh(s/R_{\mathrm{AdS}})}{\cosh(r_Ht_\xi)}, 
           \tanh(r_Ht_\xi)\cosh(s/R_{\mathrm{AdS}}), \sinh(s/R_{\mathrm{AdS}}), 0\right).
\end{equation}
Dividing by $Y_{-1}(s)$ and taking $s\to\pm\infty$ reproduces both boundary rays. At $s=0$, we find from \eqref{eq:app-interior-embedding-null} the position and radial coordinate of the brane endpoint,
\begin{equation}\label{eq:app-interior-foot}
 U_Q=V_Q=\frac{\sinh(r_Ht_\xi)}{1+\cosh(r_Ht_\xi)}
        =\tanh \left(\frac{r_Ht_\xi}{2}\right),\quad
 r_Q=\frac{r_H}{\cosh(r_Ht_\xi)}.
\end{equation}
The radius {$r(s)=r_Q\cosh(s/R_{\mathrm{AdS}})$} is positive along the entire geodesic at any finite anchor time.

The intersection with the right future horizon obeys $U=0$, or $Y_0=Y_1$ by \eqref{eq:app-interior-embedding-null}. Substituting \eqref{eq:app-interior-geodesic} gives {$\tanh(s/R_{\mathrm{AdS}})=\tanh(r_Ht_\xi)$}, whose unique solution is {$s=R_{\mathrm{AdS}}r_Ht_\xi\ge0$}. On the image side $V=0$ gives $Y_0=-Y_1$ and {$s=-R_{\mathrm{AdS}}r_Ht_\xi$}. The embedding positions at these two values of $s$ are
\begin{equation}
Y(\pm R_{\mathrm{AdS}}r_Ht_\xi)=\big(1,\sinh(r_Ht_\xi), \pm\sinh(r_Ht_\xi),0\big).
\end{equation}
Both have $r=r_H$. Substitution into \eqref{eq:app-interior-embedding-null} gives their positions along the two future horizons after restoring the anchor coordinate $x_\xi(t,x)$,
\begin{equation}\label{eq:app-interior-crossings}
 \begin{aligned}
 (U,V,x_\xi)_{\mathrm{right}}&=\big(0,\sinh(r_Ht_\xi),x_\xi(t,x)\big),\\
 (U,V,x_\xi)_{\mathrm{image}}&=\big(\sinh(r_Ht_\xi),0,x_\xi(t,x)\big).
 \end{aligned}
\end{equation}
For example, the geodesic drawn in Fig.~\ref{fig:gravity-penrose} has $r_Ht_\xi=\operatorname{arcsinh}(1)$ and crosses the physical future horizon at $(U,V)=(0,1)$.

For $t_\xi>0$, the geodesic segment inside the black hole runs from $s=0$ at $Q$ to {$s=R_{\mathrm{AdS}}r_Ht_\xi$} at the right crossing. On this segment {$r=r_Q\cosh(s/R_{\mathrm{AdS}})$} increases from $r_Q$ to $r_H$. Thus {$R_{\mathrm{AdS}}\dd r/\dd s=r_Q\sinh(s/R_{\mathrm{AdS}})=\sqrt{r^2-r_Q^2}$}, and the interior geodesic length is
\begin{equation}\label{eq:app-interior-radial-integral}
\frac{d_{\mathrm{interior}}}{R_{\mathrm{AdS}}}=\int_{r_Q}^{r_H}\frac{\dd r}{\sqrt{r^2-r_Q^2}}
  =\operatorname{arccosh} \left(\frac{r_H}{r_Q}\right)=r_Ht_\xi.
\end{equation}
The square-root singularity at the lower limit is integrable since $r_Q>0$. The two horizon crossings give a second way to compute $d_{\mathrm{interior}}$. From \eqref{eq:app-interior-geodesic} we obtain {$-Y(s_1)\cdot Y(s_2)=\cosh[(s_1-s_2)/R_{\mathrm{AdS}}]$}, the invariant distance formula for points on a spacelike AdS geodesic~\cite{Maxfield:2014kra}. Reflection exchanges the crossings and fixes their midpoint at $s=0$, so the proper distance between them equals $2d_{\mathrm{interior}}$. Their coordinates then give
\begin{equation}
\begin{aligned}
 \cosh \left(\frac{2d_{\mathrm{interior}}}{R_{\mathrm{AdS}}}\right)
 &=-Y(R_{\mathrm{AdS}}r_Ht_\xi)\cdot Y(-R_{\mathrm{AdS}}r_Ht_\xi)\\
 &=1+2\sinh^2(r_Ht_\xi)=\cosh(2r_Ht_\xi).
\end{aligned}
\end{equation}
At $t_\xi=0$ the two crossings coincide with the brane endpoint at the bifurcation circle $U=V=0$ and $d_{\mathrm{interior}}$ vanishes. In terms of $(t,x)$, the result for $t\ge0$ is
\begin{equation}\label{eq:app-interior-result}
\frac{d_{\mathrm{interior}}(t,x)}{R_{\mathrm{AdS}}}=r_Ht_\xi(t,x)=\frac{2\pi}{\beta} t_\xi(t,x).
\end{equation}
At each finite time both endpoints of this interior segment lie at finite radius, so $d_{\mathrm{interior}}$ requires no boundary subtraction.

We now use the interior geodesic lengths at both endpoints of $A$ to express
the three candidates in \eqref{eq:ee-holographic-candidates}.
We take vanishing boundary entropy. As in Appendix~\ref{app:torus-ope-time-limits},
each chiral cutoff is small compared with $\beta$ and with the absolute difference
of the endpoint positions in $-i\xi$ or $i\bar\xi$, respectively. We choose the same origin
for $x_\xi$ at both anchors and take $X_2<X_1<X_2+L$ on the real line.
For $k=0,-1$, multiplying the signed coordinate differences in
\eqref{eq:ee-holographic-candidates} by $r_H$ gives
\begin{equation}\label{eq:app-horizon-separations}
\begin{aligned}
 r_H\big[F_\pm(X_1)-F_\pm(X_2)+kL_{\mathrm{eff};1}\big]
 &=\frac{\mathcal L_H(A)}{R_{\mathrm{AdS}}}+k r_H L_{\mathrm{eff};1}\\
 &\quad\pm\frac{d_{\mathrm{interior}}(t,X_1)-d_{\mathrm{interior}}(t,X_2)}{R_{\mathrm{AdS}}},
\end{aligned}
\end{equation}
where we used \eqref{eq:app-interior-result} and
\eqref{eq:gravity-horizon-arc}. For $k=0$ the two expressions are
positive by \eqref{eq:torus-time-spacelike}. For $k=-1$ both are
negative. Reversing both signs preserves the product of the two
hyperbolic sines and replaces $\mathcal L_H(A)$ by
$\mathcal L_H(\overline A)$ while interchanging the two signs in front of the
difference of the interior geodesic lengths. Thus both {$\mathcal L_H(A)$} and {$\mathcal L_H(\overline A)$} exceed
{$\lvert d_{\mathrm{interior}}(t,X_1)-d_{\mathrm{interior}}(t,X_2)\rvert$}.

By \eqref{eq:gravity-radii} the common cutoff factor is
\begin{equation}\label{eq:app-horizon-cutoff}
 \sqrt{\prod_{j=1}^2\partial_{X_j}\xi_j\partial_{X_j}\bar\xi_j}
 =\prod_{j=1}^2\sqrt{F_+'(X_j)F_-'(X_j)}
 =\frac{R_H(t,X_1)R_H(t,X_2)}{r_H^2}.
\end{equation}
Since $\beta r_H=2\pi$, the arguments of the two hyperbolic sines
are half the left-hand side of \eqref{eq:app-horizon-separations}.
Using $2\sinh a\sinh b=\cosh(a+b)-\cosh(a-b)$, we obtain
\begin{equation}\label{eq:app-horizon-connected}
\begin{aligned}
 S_A^{\mathrm{con},(k)}(t)
 =\frac c6\ln\Bigg\{&\frac{2}{R_H(t,X_1)R_H(t,X_2)}
 \Bigg[\cosh \left(\frac{\mathcal L_H(A)}{R_{\mathrm{AdS}}}+k r_H L_{\mathrm{eff};1}\right)\\
 &-\cosh \left(\frac{d_{\mathrm{interior}}(t,X_1)-d_{\mathrm{interior}}(t,X_2)}{R_{\mathrm{AdS}}}\right)\Bigg]\Bigg\}.
\end{aligned}
\end{equation}
Since the hyperbolic cosine increases on the positive real axis, the smaller of {$\mathcal L_H(A)$} and {$\mathcal L_H(\overline A)$} gives the smaller connected candidate. For the
disconnected candidate the two arguments are {$2\pi t_\xi(t,X_j)/\beta=d_{\mathrm{interior}}(t,X_j)/R_{\mathrm{AdS}}$}. Using \eqref{eq:gravity-radii} again,
we find
\begin{equation}\label{eq:app-horizon-disconnected}
S_A^{\mathrm{dis}}(t)
 =\frac c6\sum_{j=1}^2
 \ln\frac{2\cosh[d_{\mathrm{interior}}(t,X_j)/R_{\mathrm{AdS}}]}{R_H(t,X_j)}
 =\frac c6\sum_{j=1}^2\ln\frac{2}{R_Q(t,X_j)}.
\end{equation}
These expressions hold in the nonrotating BTZ saddle with the tensionless EoW brane without imposing \eqref{eq:line-validity}.

Let $\Delta_{\min}$ be the smallest of the four differences in $-i\xi$ and $i\bar\xi$
for $A$ and {$\overline A$} and the two values $2t_\xi(t,X_j)$ in
\eqref{eq:line-validity}. For $\Delta_{\min}\gg\beta$, each positive
argument $z$ after the sign reversal is at least $\pi\Delta_{\min}/\beta$.
After subtracting $z-\ln 2$ from $\ln\sinh z$ or $\ln\cosh z$,
the remainder is $\ln(1-e^{-2z})$ or $\ln(1+e^{-2z})$, respectively.
In each candidate the two terms $-\ln 2$ cancel $\ln(\beta^2r_H^2/\pi^2)=\ln 4$.
The sum of the two positive arguments is {$\mathcal L_H(A)/R_{\mathrm{AdS}}$} for $k=0$ and {$\mathcal L_H(\overline A)/R_{\mathrm{AdS}}$} for $k=-1$. For the disconnected candidate 
it is the sum of the two interior geodesic lengths divided by $R_{\mathrm{AdS}}$. Thus the entanglement entropy in this saddle
is
\begin{equation}\label{eq:app-horizon-minimum}
\begin{aligned}
 S_A(t)={}&\frac c6\ln\frac{1}{R_H(t,X_1)R_H(t,X_2)}
 +S_A^{\mathrm{line}}(t)
 +O \left(c e^{-2\pi\Delta_{\min}/\beta}\right),
\end{aligned}
\end{equation}
where we used \eqref{eq:gravity-line-minimum} for $S_A^{\mathrm{line}}(t)$.
The absolute difference between the exact and expanded minima is bounded by the largest absolute error among the three candidates. This estimate also holds at a crossing.
It does not control the derivative or locate the exact crossing time.

\acknowledgments
We would like to thank Bastien Lapierre, Farzad Omidi, Shinsei Ryu, Kotaro Tamaoka, Jia Tian, Masataka Watanabe, and Yu-Xuan Zhang for very helpful discussions. A.M. was supported by JSPS KAKENHI Grant Number JP26KJ0186. M.N. is supported by the Beijing Natural Science Foundation, No.\ IS26022 (2026--2028). This work benefited from the use of Claude, ChatGPT and Gemini to cross-check calculations and improve the clarity of the manuscript. The authors take full responsibility for all mathematical claims and the exposition.

\bibliographystyle{ieeetr}
\bibliography{reference}
\end{document}

%% file: Revision_Figures/mjq_penrose_quench.tex
\begingroup
\definecolor{mjqink}{RGB}{37,54,76}
\definecolor{mjqgeod}{RGB}{173,67,20}
\begin{tikzpicture}[x=5.15cm,y=5.15cm,thick,line cap=round,
  line join=round,font=\small,text=mjqink,draw=mjqink]
\fill[blue!5] (0,0)--(1,0)--(1,1)--cycle;
\fill[orange!10] (0,0)--(0,1)--(1,1)--cycle;
\draw[very thick] (0,1)--(0,0)--(1,0)--(1,1);
\foreach \i in {0,...,19}{
  \draw ({\i/20},1)--({(\i+0.5)/20},1.021)--({(\i+1)/20},1);}
\draw (0,0)--(1,1) node[pos=.75,sloped,above] {$U=0$};
\node[above] at (.5,1.025) {$r=0$};
\node[left] at (0,.32) {$Q$};
\node[rotate=90,below] at (1,.5) {asymptotic boundary};
\node[below] at (.5,0) {$t_\xi=0$ $\;(U+V=0)$};
\draw[dashed] (.5,.5)--(1,.5);
\draw[mjqgeod,line width=2pt] (0,.5)--(.5,.5)
  node[midway,above,text=mjqgeod] {$d_{\mathrm{interior}}$};
\filldraw[fill=mjqgeod,draw=white] (0,.5) circle (2.6pt);
\draw[fill=white,mjqgeod,very thick] (.5,.531)--(.531,.5)--(.5,.469)--(.469,.5)--cycle;
\draw[fill=white,very thick] (1,.5) circle (2.6pt);
\end{tikzpicture}
\endgroup

%% file: Revision_Figures/mjq_horizon_axes.tex
\begingroup
\resizebox{\linewidth}{!}{%
\begin{tikzpicture}[x=1bp,y=-1bp,inner sep=0pt,outer sep=0pt]
\node[anchor=north west] at (0,0) {\includegraphics[trim=15bp 0bp 0bp 0bp,clip]{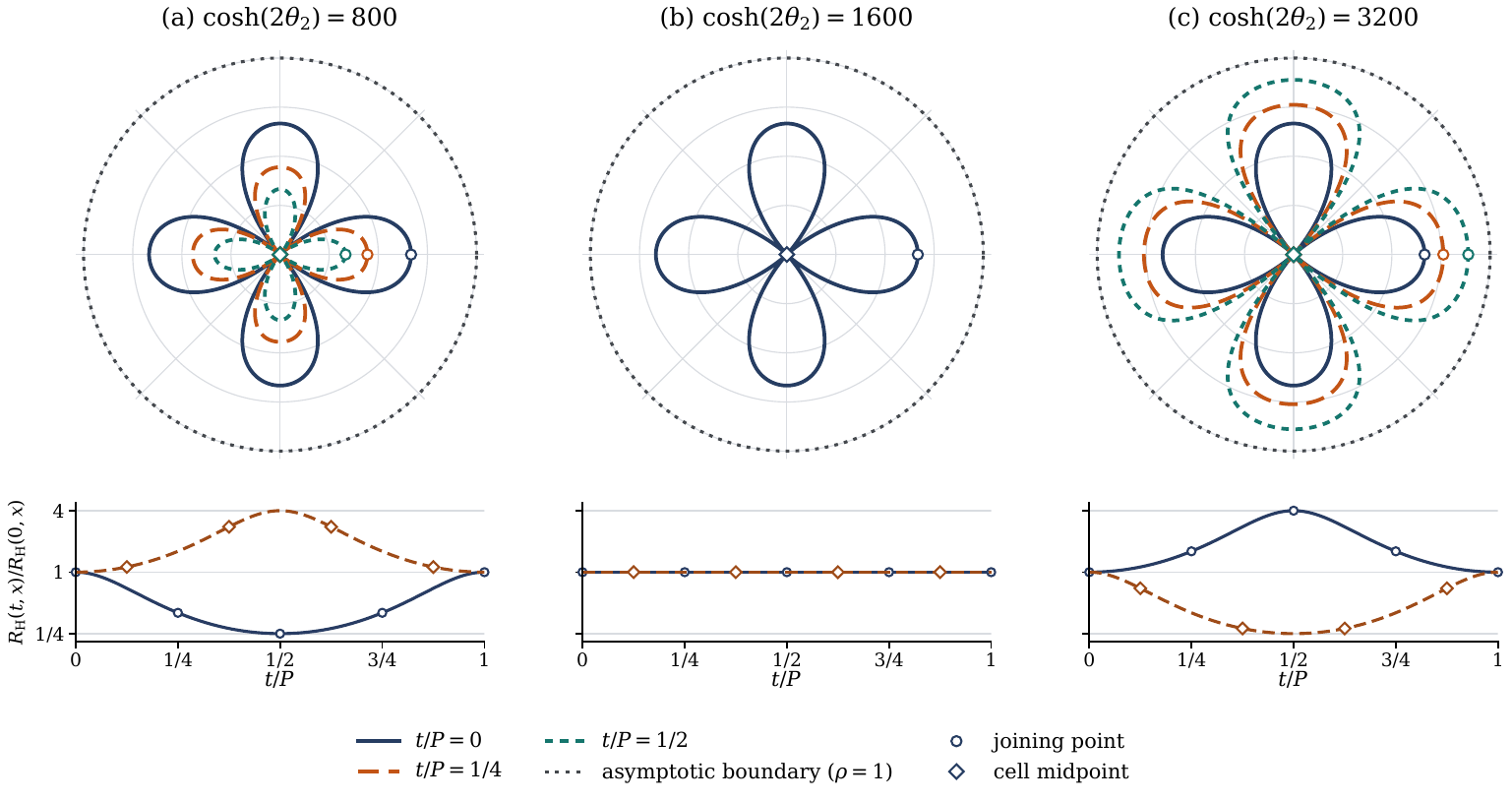}};
\node[rotate=90,font=\small] at (-7,279) {$R_H(t,x)/R_H(0,x)$};
\end{tikzpicture}%
}
\endgroup

%% file: jhep1227.bbl
\newcommand{\prd}{Phys. Rev. D}\newcommand{\nat}{Nature}\newcommand{\pra}{Phys.
  Rev. A}\newcommand{\prb}{Phys. Rev. B}\newcommand{\pre}{Phys. Rev.
  E}\newcommand{\prl}{Phys. Rev. lett.}
\begin{thebibliography}{100}

\bibitem{PhysRevA.43.2046}
J.~M. Deutsch, ``Quantum statistical mechanics in a closed system,'' {\em Phys.
  Rev. A}, vol.~43, pp.~2046--2049, Feb 1991.

\bibitem{PhysRevE.50.888}
M.~Srednicki, ``Chaos and quantum thermalization,'' {\em Phys. Rev. E},
  vol.~50, pp.~888--901, Aug 1994.

\bibitem{2008Natur.452..854R}
M.~{Rigol}, V.~{Dunjko}, and M.~{Olshanii}, ``{Thermalization and its mechanism
  for generic isolated quantum systems},'' {\em \nat}, vol.~452, pp.~854--858,
  Apr. 2008.

\bibitem{2011RvMP...83..863P}
A.~{Polkovnikov}, K.~{Sengupta}, A.~{Silva}, and M.~{Vengalattore},
  ``{Colloquium: Nonequilibrium dynamics of closed interacting quantum
  systems},'' {\em Reviews of Modern Physics}, vol.~83, pp.~863--883, July
  2011.

\bibitem{2016AdPhy..65..239D}
L.~{D'Alessio}, Y.~{Kafri}, A.~{Polkovnikov}, and M.~{Rigol}, ``{From quantum
  chaos and eigenstate thermalization to statistical mechanics and
  thermodynamics},'' {\em Advances in Physics}, vol.~65, pp.~239--362, May
  2016.

\bibitem{2016RPPh...79e6001G}
C.~{Gogolin} and J.~{Eisert}, ``{Equilibration, thermalisation, and the
  emergence of statistical mechanics in closed quantum systems},'' {\em Reports
  on Progress in Physics}, vol.~79, p.~056001, May 2016.

\bibitem{2017PhRvX...7c1016N}
A.~{Nahum}, J.~{Ruhman}, S.~{Vijay}, and J.~{Haah}, ``{Quantum Entanglement
  Growth under Random Unitary Dynamics},'' {\em Physical Review X}, vol.~7,
  p.~031016, July 2017.

\bibitem{2018PhRvX...8b1014N}
A.~{Nahum}, S.~{Vijay}, and J.~{Haah}, ``{Operator Spreading in Random Unitary
  Circuits},'' {\em Physical Review X}, vol.~8, p.~021014, Apr. 2018.

\bibitem{2018PhRvX...8b1013V}
C.~W. {von Keyserlingk}, T.~{Rakovszky}, F.~{Pollmann}, and S.~L. {Sondhi},
  ``{Operator Hydrodynamics, OTOCs, and Entanglement Growth in Systems without
  Conservation Laws},'' {\em Physical Review X}, vol.~8, p.~021013, Apr. 2018.

\bibitem{2018PhRvX...8c1058R}
T.~{Rakovszky}, F.~{Pollmann}, and C.~W. {von Keyserlingk}, ``{Diffusive
  Hydrodynamics of Out-of-Time-Ordered Correlators with Charge Conservation},''
  {\em Physical Review X}, vol.~8, p.~031058, July 2018.

\bibitem{2013NatPh...9..640L}
T.~{Langen}, R.~{Geiger}, M.~{Kuhnert}, B.~{Rauer}, and J.~{Schmiedmayer},
  ``{Local emergence of thermal correlations in an isolated quantum many-body
  system},'' {\em Nature Physics}, vol.~9, pp.~640--643, Oct. 2013.

\bibitem{2014Natur.511..202J}
P.~{Jurcevic}, B.~P. {Lanyon}, P.~{Hauke}, C.~{Hempel}, P.~{Zoller},
  R.~{Blatt}, and C.~F. {Roos}, ``{Quasiparticle engineering and entanglement
  propagation in a quantum many-body system},'' {\em \nat}, vol.~511,
  pp.~202--205, July 2014.

\bibitem{2015ARCMP...6..201L}
T.~{Langen}, R.~{Geiger}, and J.~{Schmiedmayer}, ``{Ultracold Atoms Out of
  Equilibrium},'' {\em Annual Review of Condensed Matter Physics}, vol.~6,
  pp.~201--217, Mar. 2015.

\bibitem{2015Natur.528...77I}
R.~{Islam}, R.~{Ma}, P.~M. {Preiss}, M.~{Eric Tai}, A.~{Lukin}, M.~{Rispoli},
  and M.~{Greiner}, ``{Measuring entanglement entropy in a quantum many-body
  system},'' {\em \nat}, vol.~528, pp.~77--83, Dec. 2015.

\bibitem{Calabrese:2016xau}
P.~Calabrese and J.~Cardy, ``{Quantum quenches in 1 + 1 dimensional conformal
  field theories},'' {\em J. Stat. Mech.}, vol.~1606, no.~6, p.~064003, 2016.

\bibitem{Cardy:1984bb}
J.~L. Cardy, ``{Conformal Invariance and Surface Critical Behavior},'' {\em
  Nucl. Phys. B}, vol.~240, pp.~514--532, 1984.

\bibitem{Calabrese:2005in}
P.~Calabrese and J.~L. Cardy, ``{Evolution of entanglement entropy in
  one-dimensional systems},'' {\em J. Stat. Mech.}, vol.~0504, p.~P04010, 2005.

\bibitem{Calabrese2006PRL}
P.~{Calabrese} and J.~{Cardy}, ``{Time Dependence of Correlation Functions
  Following a Quantum Quench},'' {\em Physical Review Letters}, vol.~96,
  p.~136801, Apr. 2006.

\bibitem{Calabrese2007quench}
P.~{Calabrese} and J.~{Cardy}, ``{Quantum quenches in extended systems},'' {\em
  Journal of Statistical Mechanics: Theory and Experiment}, vol.~2007,
  p.~P06008, June 2007.

\bibitem{2009JPhA...42X4005C}
P.~{Calabrese} and J.~{Cardy}, ``{Entanglement entropy and conformal field
  theory},'' {\em Journal of Physics A: Mathematical and Theoretical}, vol.~42,
  p.~504005, Dec. 2009.

\bibitem{2014PhRvL.112v0401C}
J.~{Cardy}, ``{Thermalization and Revivals after a Quantum Quench in Conformal
  Field Theory},'' {\em Phys. Rev. Lett.}, vol.~112, p.~220401, June 2014.

\bibitem{2017PNAS..114.7947A}
V.~{Alba} and P.~{Calabrese}, ``{Entanglement and thermodynamics after a
  quantum quench in integrable systems},'' {\em Proceedings of the National
  Academy of Sciences}, vol.~114, pp.~7947--7951, July 2017.

\bibitem{2018ScPP....4...17A}
V.~{Alba} and P.~{Calabrese}, ``{Entanglement dynamics after quantum quenches
  in generic integrable systems},'' {\em SciPost Physics}, vol.~4, p.~017, Mar.
  2018.

\bibitem{Asplund_2015}
C.~T. Asplund, A.~Bernamonti, F.~Galli, and T.~Hartman, ``Entanglement
  scrambling in 2d conformal field theory,'' {\em Journal of High Energy
  Physics}, vol.~2015, p.~110, Sep 2015.

\bibitem{Mandal:2016cdw}
G.~Mandal, R.~Sinha, and T.~Ugajin, ``{Finite size effect on dynamical
  entanglement entropy: CFT and holography}.''
  \href{https://arxiv.org/abs/1604.07830}{arXiv:1604.07830 [hep-th]}, Apr.
  2016.

\bibitem{2018arXiv180300089J}
C.~Jonay, D.~A. Huse, and A.~Nahum, ``{Coarse-grained dynamics of operator and
  state entanglement},'' {\em arXiv e-prints}, Feb. 2018.
\newblock arXiv:1803.00089.

\bibitem{Mezei:2018jco}
M.~Mezei, ``{Membrane theory of entanglement dynamics from holography},'' {\em
  Phys. Rev. D}, vol.~98, no.~10, p.~106025, 2018.

\bibitem{Mezei:2019zyt}
M.~Mezei and J.~Virrueta, ``{Exploring the Membrane Theory of Entanglement
  Dynamics},'' {\em JHEP}, vol.~02, p.~013, 2020.

\bibitem{Calabrese:2007mtj}
P.~Calabrese and J.~Cardy, ``{Entanglement and correlation functions following
  a local quench: a conformal field theory approach},'' {\em J. Stat. Mech.},
  vol.~0710, no.~10, p.~P10004, 2007.

\bibitem{Shimaji:2018czt}
T.~Shimaji, T.~Takayanagi, and Z.~Wei, ``{Holographic Quantum Circuits from
  Splitting/Joining Local Quenches},'' {\em JHEP}, vol.~03, p.~165, 2019.

\bibitem{Caputa:2019avh}
P.~Caputa, T.~Numasawa, T.~Shimaji, T.~Takayanagi, and Z.~Wei, ``{Double Local
  Quenches in 2D CFTs and Gravitational Force},'' {\em JHEP}, vol.~09, p.~018,
  2019.

\bibitem{KudlerFlam2024Bridging}
J.~Kudler-Flam, M.~Nozaki, T.~Numasawa, S.~Ryu, and M.~T. Tan, ``{Bridging two
  quantum quench problems --- local joining quantum quench and M\"obius quench
  --- and their holographic dual descriptions},'' {\em JHEP}, vol.~08, p.~213,
  2024.

\bibitem{Nozaki:2013wia}
M.~Nozaki, T.~Numasawa, and T.~Takayanagi, ``{Holographic Local Quenches and
  Entanglement Density},'' {\em JHEP}, vol.~05, p.~080, 2013.

\bibitem{Nozaki:2014hna}
M.~Nozaki, T.~Numasawa, and T.~Takayanagi, ``{Quantum Entanglement of Local
  Operators in Conformal Field Theories},'' {\em Phys. Rev. Lett.}, vol.~112,
  p.~111602, 2014.

\bibitem{Nozaki:2014uaa}
M.~Nozaki, ``{Notes on Quantum Entanglement of Local Operators},'' {\em JHEP},
  vol.~10, p.~147, 2014.

\bibitem{Caputa:2014vaa}
P.~Caputa, M.~Nozaki, and T.~Takayanagi, ``{Entanglement of local operators in
  large-N conformal field theories},'' {\em PTEP}, vol.~2014, p.~093B06, 2014.

\bibitem{He:2014mwa}
S.~He, T.~Numasawa, T.~Takayanagi, and K.~Watanabe, ``{Quantum dimension as
  entanglement entropy in two dimensional conformal field theories},'' {\em
  Phys. Rev. D}, vol.~90, no.~4, p.~041701, 2014.

\bibitem{2015JHEP...02..171A}
C.~T. {Asplund}, A.~{Bernamonti}, F.~{Galli}, and T.~{Hartman}, ``{Holographic
  entanglement entropy from 2d CFT: heavy states and local quenches},'' {\em
  Journal of High Energy Physics}, vol.~2, p.~171, Feb. 2015.

\bibitem{Caputa:2015qbk}
P.~Caputa, M.~Nozaki, and T.~Numasawa, ``{Charged Entanglement Entropy of Local
  Operators},'' {\em Phys. Rev. D}, vol.~93, no.~10, p.~105032, 2016.

\bibitem{Nozaki:2015mca}
M.~Nozaki, T.~Numasawa, and S.~Matsuura, ``{Quantum Entanglement of Fermionic
  Local Operators},'' {\em JHEP}, vol.~02, p.~150, 2016.

\bibitem{Kusuki:2019avm}
Y.~Kusuki and M.~Miyaji, ``{Entanglement Entropy after Double Excitation as an
  Interaction Measure},'' {\em Phys. Rev. Lett.}, vol.~124, no.~6, p.~061601,
  2020.

\bibitem{Mao:2025hkp}
W.~Mao and M.~Nozaki, ``{Time Ordering Effects and Destruction of
  Quasiparticles in Two-dimensional Holographic CFTs},'' {\em JHEP}, vol.~04,
  p.~053, Apr. 2026.

\bibitem{Mao:2025cfl}
W.~Mao, A.~Miyata, M.~Nozaki, and F.~Omidi, ``{Entanglement dynamics by
  nonunitary local operator quenches in a 2D holographic CFT},'' {\em Phys.
  Rev. D}, vol.~114, p.~106018, Nov. 2026.

\bibitem{Mao2024LocalOperator}
W.~Mao, M.~Nozaki, K.~Tamaoka, and M.~T. Tan, ``{Local operator quench induced
  by two-dimensional inhomogeneous and homogeneous CFT Hamiltonians},'' {\em
  JHEP}, vol.~07, p.~200, 2024.

\bibitem{Bai2026ComplexTime}
C.~Bai, W.~Mao, M.~Nozaki, M.~T. Tan, and X.~Wen, ``{Relaxation process during
  complex time evolution in two-dimensional integrable and chaotic CFTs},''
  {\em JHEP}, vol.~08, p.~085, 2026.

\bibitem{Zhao2026RelativeRenyi}
Z.-X. Zhao, S.~He, H.~Ouyang, H.-A. Zeng, and Y.-X. Zhang, ``{Relative
  R{\'e}nyi entropy under local quenches in 2D CFTs},'' {\em JHEP}, vol.~02,
  p.~195, 2026.

\bibitem{2006PhRvL..96r1602R}
S.~{Ryu} and T.~{Takayanagi}, ``{Holographic Derivation of Entanglement Entropy
  from the anti--de Sitter Space/Conformal Field Theory Correspondence},'' {\em
  Physical Review Letters}, vol.~96, p.~181602, May 2006.

\bibitem{2006JHEP...08..045R}
S.~{Ryu} and T.~{Takayanagi}, ``{Aspects of holographic entanglement
  entropy},'' {\em Journal of High Energy Physics}, vol.~8, p.~045, Aug. 2006.

\bibitem{Hubeny2007}
V.~E. Hubeny, M.~Rangamani, and T.~Takayanagi, ``A covariant holographic
  entanglement entropy proposal,'' {\em J. High Energy Phys.}, vol.~2007,
  no.~07, p.~062, 2007.

\bibitem{2014arXiv1409.1231H}
D.~{Harlow}, ``{Jerusalem Lectures on Black Holes and Quantum Information},''
  {\em Rev. Mod. Phys.}, vol.~88, p.~015002, Feb. 2016.

\bibitem{DeJonckheere2018Quenches}
T.~De~Jonckheere and J.~Lindgren, ``{Entanglement entropy in inhomogeneous
  quenches in AdS$_3$/CFT$_2$},'' {\em Phys. Rev. D}, vol.~98, no.~10,
  p.~106006, 2018.

\bibitem{Takayanagi:2011zk}
T.~Takayanagi, ``{Holographic Dual of BCFT},'' {\em Phys. Rev. Lett.},
  vol.~107, p.~101602, 2011.

\bibitem{Fujita:2011fp}
M.~Fujita, T.~Takayanagi, and E.~Tonni, ``{Aspects of AdS/BCFT},'' {\em JHEP},
  vol.~11, p.~043, 2011.

\bibitem{Hartman:2013qma}
T.~Hartman and J.~Maldacena, ``{Time Evolution of Entanglement Entropy from
  Black Hole Interiors},'' {\em JHEP}, vol.~05, p.~014, 2013.

\bibitem{Sully:2020BCFT}
J.~Sully, M.~Van~Raamsdonk, and D.~Wakeham, ``{BCFT entanglement entropy at
  large central charge and the black hole interior},'' {\em JHEP}, vol.~03,
  p.~167, 2021.

\bibitem{2014PhRvL.112a1601L}
H.~{Liu} and S.~J. {Suh}, ``{Entanglement Tsunami: Universal Scaling in
  Holographic Thermalization},'' {\em Physical Review Letters}, vol.~112,
  p.~011601, Jan. 2014.

\bibitem{2014PhRvD..89f6012L}
H.~{Liu} and S.~J. {Suh}, ``{Entanglement growth during thermalization in
  holographic systems},'' {\em \prd}, vol.~89, p.~066012, Mar. 2014.

\bibitem{2015PhRvD..92l6004L}
S.~{Leichenauer} and M.~{Moosa}, ``{Entanglement tsunami in
  (1+1)-dimensions},'' {\em \prd}, vol.~92, p.~126004, Dec. 2015.

\bibitem{2017JHEP...05..064M}
M.~{Mezei}, ``{On entanglement spreading from holography},'' {\em Journal of
  High Energy Physics}, vol.~5, p.~64, May 2017.

\bibitem{2017JHEP...05..065M}
M.~{Mezei} and D.~{Stanford}, ``{On entanglement spreading in chaotic
  systems},'' {\em Journal of High Energy Physics}, vol.~5, p.~65, May 2017.

\bibitem{2007JHEP...09..120H}
P.~{Hayden} and J.~{Preskill}, ``{Black holes as mirrors: quantum information
  in random subsystems},'' {\em Journal of High Energy Physics}, vol.~9,
  p.~120, Sept. 2007.

\bibitem{2008JHEP...10..065S}
Y.~{Sekino} and L.~{Susskind}, ``{Fast scramblers},'' {\em Journal of High
  Energy Physics}, vol.~10, p.~065, Oct. 2008.

\bibitem{2014JHEP...03..067S}
S.~H. {Shenker} and D.~{Stanford}, ``{Black holes and the butterfly effect},''
  {\em Journal of High Energy Physics}, vol.~3, p.~67, Mar. 2014.

\bibitem{2015PhRvL.115m1603R}
D.~A. {Roberts} and D.~{Stanford}, ``{Diagnosing Chaos Using Four-Point
  Functions in Two-Dimensional Conformal Field Theory},'' {\em Physical Review
  Letters}, vol.~115, p.~131603, Sept. 2015.

\bibitem{2016JHEP...08..106M}
J.~{Maldacena}, S.~H. {Shenker}, and D.~{Stanford}, ``{A bound on chaos},''
  {\em Journal of High Energy Physics}, vol.~8, p.~106, Aug. 2016.

\bibitem{Roberts_2012}
M.~M. Roberts, ``Time evolution of entanglement entropy from a pulse,'' {\em
  Journal of High Energy Physics}, vol.~2012, p.~027, Dec 2012.

\bibitem{Ugajin:2013xxa}
T.~Ugajin, ``{Two dimensional quantum quenches and holography}.''
  \href{https://arxiv.org/abs/1311.2562}{arXiv:1311.2562 [hep-th]}, Nov. 2013.

\bibitem{Sotiriadis2008Inhomogeneous}
S.~Sotiriadis and J.~Cardy, ``{Inhomogeneous quantum quenches},'' {\em J. Stat.
  Mech.}, vol.~2008, no.~11, p.~P11003, 2008.

\bibitem{Wen2016Bridging}
X.~Wen, ``{Bridging global and local quantum quenches in conformal field
  theories}.'' \href{https://arxiv.org/abs/1611.00023}{arXiv:1611.00023
  [cond-mat.str-el]}, 2016.

\bibitem{Lin2025Impurities}
Z.-X. Lin, A.~Prem, S.~Ryu, and B.~Lapierre, ``{Local-to-Global Entanglement
  Dynamics by Periodically Driving Impurities}.''
  \href{https://arxiv.org/abs/2510.20908}{arXiv:2510.20908 [quant-ph]}, 2025.

\bibitem{Liu2025Boundaries}
X.~Liu, A.~McDonald, T.~Numasawa, B.~Lian, and S.~Ryu, ``{Inhomogeneous Quantum
  Quenches of Conformal Field Theory with Boundaries},'' {\em Phys. Rev.
  Lett.}, vol.~134, no.~22, p.~220404, 2025.

\bibitem{Bernamonti2024Mobius}
A.~Bernamonti, F.~Galli, and D.~Ge, ``{Boundary-induced transitions in
  M{\"o}bius quenches of holographic BCFT},'' {\em JHEP}, vol.~06, p.~184,
  2024.

\bibitem{Fang2025Quasiperiodic}
J.~Fang, Q.~Zhou, and X.~Wen, ``{Phase transitions in quasiperiodically driven
  quantum critical systems: Analytical results},'' {\em Phys. Rev. B},
  vol.~111, no.~9, p.~094304, 2025.

\bibitem{Lapierre2025Nonunitary}
B.~Lapierre, P.~Pelliconi, S.~Ryu, and J.~Sonner, ``{Driven nonunitary dynamics
  of quantum critical systems},'' {\em Phys. Rev. B}, vol.~112, no.~10,
  p.~104322, 2025.

\bibitem{Lapierre2026Geometry}
B.~Lapierre, P.~Moosavi, and B.~Oblak, ``{Nonequilibrium probes of quantum
  geometry in gapless systems},'' {\em Phys. Rev. Research}, vol.~8, no.~4,
  p.~043177, 2026.

\bibitem{2009PThPh.122..953G}
A.~{Gendiar}, R.~{Krcmar}, and T.~{Nishino}, ``{Spherical Deformation for
  One-Dimensional Quantum Systems},'' {\em Progress of Theoretical Physics},
  vol.~122, pp.~953--967, Oct. 2009.

\bibitem{PhysRevB.83.060414}
T.~Hikihara and T.~Nishino, ``Connecting distant ends of one-dimensional
  critical systems by a sine-square deformation,'' {\em Phys. Rev. B}, vol.~83,
  p.~060414, Feb 2011.

\bibitem{2011PhRvA..83e2118G}
A.~{Gendiar}, M.~{Dani{\v{s}}ka}, Y.~{Lee}, and T.~{Nishino}, ``{Suppression of
  finite-size effects in one-dimensional correlated systems},'' {\em \pra},
  vol.~83, p.~052118, May 2011.

\bibitem{2011PhRvB..84k5116S}
N.~{Shibata} and C.~{Hotta}, ``{Boundary effects in the density-matrix
  renormalization group calculation},'' {\em \prb}, vol.~84, p.~115116, Sept.
  2011.

\bibitem{2011JPhA...44y2001K}
H.~{Katsura}, ``{Exact ground state of the sine-square deformed XY spin
  chain},'' {\em Journal of Physics A: Mathematical and Theoretical}, vol.~44,
  p.~252001, June 2011.

\bibitem{PhysRevB.84.165132}
I.~Maruyama, H.~Katsura, and T.~Hikihara, ``Sine-square deformation of free
  fermion systems in one and higher dimensions,'' {\em Phys. Rev. B}, vol.~84,
  p.~165132, Oct 2011.

\bibitem{2012JPhA...45k5003K}
H.~{Katsura}, ``{Sine-square deformation of solvable spin chains and conformal
  field theories},'' {\em J. Phys. A: Math. Theor.}, vol.~45, p.~115003, Mar.
  2012.

\bibitem{Tada:2014kza}
T.~Tada, ``{Sine-Square Deformation and its Relevance to String Theory},'' {\em
  Mod. Phys. Lett. A}, vol.~30, no.~19, p.~1550092, 2015.

\bibitem{2015JPhA...48E5402I}
N.~{Ishibashi} and T.~{Tada}, ``{Infinite circumference limit of conformal
  field theory},'' {\em Journal of Physics A: Mathematical and Theoretical},
  vol.~48, p.~315402, Aug. 2015.

\bibitem{2016IJMPA..3150170I}
N.~{Ishibashi} and T.~{Tada}, ``{Dipolar quantization and the infinite
  circumference limit of two-dimensional conformal field theories},'' {\em
  International Journal of Modern Physics A}, vol.~31, p.~1650170, Nov. 2016.

\bibitem{2016arXiv160309543O}
K.~Okunishi, ``Sine-square deformation and {M\"obius} quantization of {2D}
  conformal field theory,'' {\em Prog. Theor. Exp. Phys.}, vol.~2016, no.~6,
  p.~063A02, 2016.

\bibitem{PhysRevB.93.235119}
X.~Wen, S.~Ryu, and A.~W.~W. Ludwig, ``Evolution operators in conformal field
  theories and conformal mappings: Entanglement {Hamiltonian}, the sine-square
  deformation, and others,'' {\em Phys. Rev. B}, vol.~93, p.~235119, Jun 2016.

\bibitem{2018PTEP.2018f1B01T}
T.~{Tada}, ``{Conformal quantum mechanics and sine-square deformation},'' {\em
  Progress of Theoretical and Experimental Physics}, vol.~2018, p.~061B01, June
  2018.

\bibitem{Dubail2017LightCones}
J.~Dubail, J.-M. St{\'e}phan, and P.~Calabrese, ``{Emergence of curved
  light-cones in a class of inhomogeneous Luttinger liquids},'' {\em SciPost
  Phys.}, vol.~3, no.~3, p.~019, 2017.

\bibitem{Rhyno2026Curved}
B.~Rhyno, B.~Lapierre, S.~Vishveshwara, K.~Najafi, and R.~Chitra, ``{Observing
  quantum many-body dynamics in emergent curved spacetime using programmable
  quantum processors}.''
  \href{https://arxiv.org/abs/2602.15524}{arXiv:2602.15524 [quant-ph]}, 2026.

\bibitem{Mo2026ConformalFloquet}
L.-H. Mo, B.~Lapierre, and Q.~Miao, ``{Observing Conformal Floquet Dynamics on
  a Digital Quantum Processor}.''
  \href{https://arxiv.org/abs/2605.27530}{arXiv:2605.27530 [quant-ph]}, 2026.

\bibitem{2016arXiv161104591Z}
M.~P. {Zaletel}, A.~{Kaufman}, D.~M. {Stamper-Kurn}, and N.~Y. {Yao},
  ``{Preparation of Low Entropy Correlated Many-Body States via Conformal
  Cooling Quenches},'' {\em Phys. Rev. Lett.}, vol.~126, p.~103401, Mar. 2021.

\bibitem{Wen_2018}
X.~Wen and J.-Q. Wu, ``Quantum dynamics in sine-square deformed conformal field
  theory: Quench from uniform to nonuniform conformal field theory,'' {\em
  Physical Review B}, vol.~97, p.~184309, May 2018.

\bibitem{2018arXiv180500031W}
X.~{Wen} and J.-Q. {Wu}, ``{Floquet conformal field theory},'' {\em arXiv
  e-prints}, p.~arXiv:1805.00031, Apr. 2018.

\bibitem{2019PhRvB..99j4308M}
P.~{Mitra}, M.~{Ippoliti}, R.~N. {Bhatt}, S.~L. {Sondhi}, and K.~{Agarwal},
  ``{Cooling arbitrary near-critical systems using hyperbolic quenches},'' {\em
  \prb}, vol.~99, p.~104308, Mar. 2019.

\bibitem{2020PhRvX..10c1036F}
R.~{Fan}, Y.~{Gu}, A.~{Vishwanath}, and X.~{Wen}, ``{Emergent Spatial Structure
  and Entanglement Localization in Floquet Conformal Field Theory},'' {\em
  Physical Review X}, vol.~10, p.~031036, July 2020.

\bibitem{2020PhRvB.102t5125H}
B.~{Han} and X.~{Wen}, ``{Classification of SL$_{2}$ deformed Floquet conformal
  field theories},'' {\em \prb}, vol.~102, p.~205125, Nov. 2020.

\bibitem{2021PhRvR...3b3044W}
X.~{Wen}, R.~{Fan}, A.~{Vishwanath}, and Y.~{Gu}, ``{Periodically,
  quasiperiodically, and randomly driven conformal field theories},'' {\em
  Physical Review Research}, vol.~3, p.~023044, Apr. 2021.

\bibitem{Fan2021}
R.~Fan, Y.~Gu, A.~Vishwanath, and X.~Wen, ``Floquet conformal field theories
  with generally deformed {Hamiltonians},'' {\em SciPost Phys.}, vol.~10,
  p.~049, 2021.

\bibitem{2021arXiv210910923W}
X.~{Wen}, Y.~{Gu}, A.~{Vishwanath}, and R.~{Fan}, ``{Periodically,
  Quasi-periodically, and Randomly Driven Conformal Field Theories (II):
  Furstenberg's Theorem and Exceptions to Heating Phases},'' {\em SciPost
  Phys.}, vol.~13, p.~082, Oct. 2022.

\bibitem{2022JHEP...08..221D}
S.~{Das}, B.~{Ezhuthachan}, A.~{Kundu}, S.~{Porey}, B.~{Roy}, and
  K.~{Sengupta}, ``{Out-of-Time-Order correlators in driven conformal field
  theories},'' {\em Journal of High Energy Physics}, vol.~2022, p.~221, Aug.
  2022.

\bibitem{2022arXiv221100040W}
X.~{Wen}, R.~{Fan}, and A.~{Vishwanath}, ``{Floquet's Refrigerator: Conformal
  Cooling in Driven Quantum Critical Systems},'' {\em arXiv e-prints},
  p.~arXiv:2211.00040, Oct. 2022.

\bibitem{Goto:2023wai}
K.~Goto, M.~Nozaki, S.~Ryu, K.~Tamaoka, and M.~T. Tan, ``{Scrambling and
  recovery of quantum information in inhomogeneous quenches in two-dimensional
  conformal field theories},'' {\em Phys. Rev. Res.}, vol.~6, no.~2, p.~023001,
  2024.

\bibitem{Goto:2023yxb}
K.~Goto, T.~Guo, T.~Nosaka, M.~Nozaki, S.~Ryu, and K.~Tamaoka, ``{Spatial
  deformation of many-body quantum chaotic systems and quantum information
  scrambling},'' {\em Phys. Rev. B}, vol.~109, no.~5, p.~054301, 2024.

\bibitem{Nozaki:2023fkx}
M.~Nozaki, K.~Tamaoka, and M.~T. Tan, ``{Inhomogeneous quenches as state
  preparation in two-dimensional conformal field theories},'' {\em Phys. Rev.
  D}, vol.~109, no.~12, p.~126014, 2024.

\bibitem{Moosavi2024}
P.~Moosavi, ``Inhomogeneous conformal field theory out of equilibrium,'' {\em
  Ann. Henri Poincar\'e}, vol.~25, p.~1083, 2024.

\bibitem{Bai:2024azk}
C.~Bai, A.~Miyata, and M.~Nozaki, ``{Entanglement dynamics in 2d HCFTs on the
  curved background: the case of q-M\"obius Hamiltonian},'' {\em JHEP},
  vol.~12, p.~208, 2024.

\bibitem{Das:2025wjo}
D.~Das, S.~R. Das, A.~Kundu, and K.~Sengupta, ``{Dynamical Phases of Higher
  Dimensional Floquet CFTs},'' {\em SciPost Phys.}, vol.~20, p.~045, Feb. 2026.

\bibitem{Bai2026}
C.~Bai, M.~T. Tan, B.~Lapierre, and S.~Ryu, ``Spatially structured entanglement
  from nonequilibrium thermal pure states,'' {\em Phys. Rev. B}, vol.~113,
  p.~064311, 2026.

\bibitem{Lapierre2020Emergent}
B.~Lapierre, K.~Choo, C.~Tauber, A.~Tiwari, T.~Neupert, and R.~Chitra,
  ``{Emergent black hole dynamics in critical Floquet systems},'' {\em Phys.
  Rev. Research}, vol.~2, no.~2, p.~023085, 2020.

\bibitem{Lapierre2021Geometric}
B.~Lapierre and P.~Moosavi, ``{Geometric approach to inhomogeneous Floquet
  systems},'' {\em Phys. Rev. B}, vol.~103, no.~22, p.~224303, 2021.

\bibitem{Lapierre2025Chaos}
B.~Lapierre, T.~Numasawa, T.~Neupert, and S.~Ryu, ``{Floquet engineered
  inhomogeneous quantum chaos in critical systems},'' {\em Phys. Rev. B},
  vol.~112, no.~10, p.~104317, 2025.

\bibitem{Dubail2017Fermi}
J.~Dubail, J.-M. St{\'e}phan, J.~Viti, and P.~Calabrese, ``{Conformal field
  theory for inhomogeneous one-dimensional quantum systems: the example of
  non-interacting Fermi gases},'' {\em SciPost Phys.}, vol.~2, no.~1, p.~002,
  2017.

\bibitem{Caputa2021Geometry}
P.~Caputa and I.~MacCormack, ``{Geometry and complexity of path integrals in
  inhomogeneous CFTs},'' {\em JHEP}, vol.~01, p.~027, 2021.

\bibitem{Miyata2024Curved}
A.~Miyata, M.~Nozaki, K.~Tamaoka, and M.~Watanabe, ``{Hawking-Page and
  entanglement phase transition in 2d CFT on curved backgrounds},'' {\em JHEP},
  vol.~08, p.~190, 2024.

\bibitem{2019JPhA...52X5401M}
I.~{MacCormack}, A.~{Liu}, M.~{Nozaki}, and S.~{Ryu}, ``{Holographic duals of
  inhomogeneous systems: the rainbow chain and the sine-square deformation
  model},'' {\em Journal of Physics A: Mathematical and Theoretical}, vol.~52,
  p.~505401, Dec. 2019.

\bibitem{deBoer:2023lrd}
J.~de~Boer, V.~Godet, J.~Kastikainen, and E.~Keski-Vakkuri, ``{Quantum
  information geometry of driven CFTs},'' {\em JHEP}, vol.~09, p.~087, 2023.

\bibitem{Goto2025}
K.~Goto, M.~Nozaki, S.~Ryu, K.~Tamaoka, and M.~T. Tan, ``Non-equilibrating a
  black hole with inhomogeneous quantum quench,'' {\em J. High Energy Phys.},
  vol.~2025, no.~08, p.~186, 2025.

\bibitem{Jiang:2024hgt}
H.~Jiang and M.~Mezei, ``{New horizons for inhomogeneous quenches and Floquet
  CFT},'' {\em JHEP}, vol.~04, p.~025, 2025.

\bibitem{Li:2025rzl}
Z.~Li, Z.~Li, and J.~Tian, ``{The holography of the 2D inhomogeneously deformed
  CFT},'' {\em JHEP}, vol.~05, p.~161, 2025.

\bibitem{Das:2024lra}
J.~Das and A.~Kundu, ``{Flowery horizons {\&} bulk observers:
  sl$^{(q)}$(2,{\,}{\ensuremath{\mathbb{R}}}), drive in 2d holographic CFT},''
  {\em JHEP}, vol.~05, p.~035, 2025.

\bibitem{Erdmenger2026}
J.~Erdmenger, J.~Kastikainen, and T.~Schuhmann, ``Driven inhomogeneous {CFT} as
  a theory in curved space-time,'' {\em J. High Energy Phys.}, vol.~2026,
  no.~02, p.~255, 2026.

\bibitem{Porey2026Holographic}
S.~Porey, B.~Roy, R.~Roy, and B.~Ezhuthachan, ``{Holographic Duals of
  $SL^{(q)}(2, \mathbb{R})$ Deformed CFTs}.''
  \href{https://arxiv.org/abs/2611.25240}{arXiv:2611.25240 [hep-th]}, 2026.

\bibitem{Miyata2026Smooth}
A.~Miyata, M.~Nozaki, and Y.-X. Zhang, ``{Non-equilibrium dynamics in exactly
  solvable smooth Floquet-driven CFTs}.''
  \href{https://arxiv.org/abs/2612.12873}{arXiv:2612.12873 [hep-th]}, 2026.

\bibitem{LS2}
L.~{Susskind}, ``{Computational Complexity and Black Hole Horizons},'' {\em
  Fortschr. Phys.}, vol.~64, pp.~24--43, Jan. 2016.

\bibitem{LS1}
D.~{Stanford} and L.~{Susskind}, ``{Complexity and shock wave geometries},''
  {\em \prd}, vol.~90, p.~126007, Dec. 2014.

\bibitem{LS3}
A.~R. {Brown}, D.~A. {Roberts}, L.~{Susskind}, B.~{Swingle}, and Y.~{Zhao},
  ``{Holographic Complexity Equals Bulk Action?},'' {\em Phys. Rev. Lett.},
  vol.~116, p.~191301, May 2016.

\bibitem{LS4}
A.~R. {Brown}, D.~A. {Roberts}, L.~{Susskind}, B.~{Swingle}, and Y.~{Zhao},
  ``{Complexity, action, and black holes},'' {\em \prd}, vol.~93, p.~086006,
  Apr. 2016.

\bibitem{1999AIPC..484..147B}
M.~{Ba{\~n}ados}, ``{Three-dimensional quantum geometry and black holes},'' in
  {\em Trends in Theoretical Physics II} (H.~{Falomir}, R.~E. {Gamboa Saravi},
  and F.~A. {Schaposnik}, eds.), vol.~484 of {\em American Institute of Physics
  Conference Series}, pp.~147--169, July 1999.

\bibitem{Goto:2021gve}
K.~Goto, A.~Mollabashi, M.~Nozaki, K.~Tamaoka, and M.~T. Tan, ``{Information
  Scrambling Versus Quantum Revival Through the Lens of Operator
  Entanglement},'' {\em JHEP}, vol.~06, p.~100, June 2022.

\bibitem{cardy2008boundaryconformalfieldtheory}
J.~Cardy, ``Boundary conformal field theory.''
  \href{https://arxiv.org/abs/hep-th/0411189v2}{arXiv:hep-th/0411189v2}, 2008.

\bibitem{Cardy:2007mb}
J.~L. Cardy, O.~A. Castro-Alvaredo, and B.~Doyon, ``{Form factors of
  branch-point twist fields in quantum integrable models and entanglement
  entropy},'' {\em J. Statist. Phys.}, vol.~130, pp.~129--168, 2008.

\bibitem{2004JSMTE..06..002C}
P.~{Calabrese} and J.~{Cardy}, ``{Entanglement entropy and quantum field
  theory},'' {\em Journal of Statistical Mechanics: Theory and Experiment},
  vol.~2004, p.~P06002, June 2004.

\bibitem{Polchinski:1998rq}
J.~Polchinski, {\em {String theory. Vol. 1: An introduction to the bosonic
  string}}.
\newblock Cambridge Monographs on Mathematical Physics, Cambridge University
  Press, 1998.

\bibitem{Bhattacharya2013EntanglementThermodynamics}
J.~Bhattacharya, M.~Nozaki, T.~Takayanagi, and T.~Ugajin, ``{Thermodynamical
  Property of Entanglement Entropy for Excited States},'' {\em Phys. Rev.
  Lett.}, vol.~110, p.~091602, 2013.

\bibitem{Almheiri:2014lwa}
A.~Almheiri, X.~Dong, and D.~Harlow, ``{Bulk locality and quantum error
  correction in AdS/CFT},'' {\em JHEP}, vol.~04, p.~163, 2015.

\bibitem{Dong:2016eik}
X.~Dong, D.~Harlow, and A.~C. Wall, ``{Reconstruction of Bulk Operators within
  the Entanglement Wedge in Gauge-Gravity Duality},'' {\em Phys. Rev. Lett.},
  vol.~117, p.~021601, 2016.

\bibitem{Schweigert:2000ix}
C.~Schweigert, J.~Fuchs, and J.~Walcher, ``{Conformal field theory, boundary
  conditions and applications to string theory},'' in {\em {Non-Perturbative
  QFT Methods and Their Applications}} (Z.~Horv{\'a}th and L.~Palla, eds.),
  pp.~37--93, World Scientific, 2001.

\bibitem{DiFrancesco:1997nk}
P.~Di~Francesco, P.~Mathieu, and D.~S{\'e}n{\'e}chal, {\em {Conformal Field
  Theory}}.
\newblock Graduate Texts in Contemporary Physics, New York: Springer-Verlag,
  1997.

\bibitem{Chen:2013ShortInterval}
B.~Chen and J.-j. Zhang, ``On short interval expansion of {R\'enyi} entropy,''
  {\em JHEP}, vol.~11, p.~164, 2013.

\bibitem{Chen:2016TorusRenyi}
B.~Chen, J.-B. Wu, and J.-j. Zhang, ``Short interval expansion of {R\'enyi}
  entropy on torus,'' {\em JHEP}, vol.~08, p.~130, 2016.

\bibitem{Alkalaev:2022TorusBlocks}
K.~Alkalaev, S.~Mandrygin, and M.~Pavlov, ``Torus conformal blocks and
  {Casimir} equations in the necklace channel,'' {\em JHEP}, vol.~10, p.~091,
  2022.

\bibitem{Gerbershagen:2021TorusMonodromy}
M.~Gerbershagen, ``Monodromy methods for torus conformal blocks and
  entanglement entropy at large central charge,'' {\em JHEP}, vol.~08, p.~143,
  2021.

\bibitem{Hartman:2013mia}
T.~Hartman, ``{Entanglement Entropy at Large Central Charge}.''
  \href{https://arxiv.org/abs/1303.6955}{arXiv:1303.6955 [hep-th]}, Mar. 2013.

\bibitem{Maxfield:2014kra}
H.~Maxfield, ``{Entanglement entropy in three dimensional gravity},'' {\em
  JHEP}, vol.~04, p.~031, 2015.

\end{thebibliography}
